\pdfoutput=1
\documentclass[twocolumn]{aastex631}

\usepackage{amsmath,amssymb,mathtools}
\usepackage{array}
\usepackage{bm}
\usepackage{graphicx}
\let\savedtablenum\tablenum
\let\tablenum\relax
\usepackage{siunitx}
\let\tablenum\savedtablenum
\graphicspath{{./}}

\newcommand{\JointFWERbooleUB}{0.05}
\newcommand{\RtwoIsoThinExact}{1.7337}
\newcommand{\RtwoIsoMinNum}{1.5578}
\newcommand{\RtwoDipThinExact}{1.7629}
\newcommand{\RtwoDipMinNum}{1.3947}

\newcommand{\PolarMirPlinThirtyFivePct}{16.4}
\newcommand{\PolarMirPlinSixtyPct}{47.5}
\newcommand{\PolarMirPlinNinetyPct}{75.2}
\newcommand{\CSablRba}{1.295}

\newcommand{\CSablDwc}{0.357}
\newcommand{\LeibnizCosineSim}{-0.874}
\newcommand{\SlabUnifRba}{0.9741}
\newcommand{\SlabNoHaResUnifRba}{1.2700}
\newcommand{\SlabUnifRpa}{0.7650}
\newcommand{\SlabNoHaResUnifRpa}{0.9974}

\newcommand{\SlabJradRba}{0.9709}
\newcommand{\SlabJradRpa}{0.7795}
\newcommand{\SlabOuterRba}{0.9794}
\newcommand{\SlabOuterRpa}{0.7417}
\newcommand{\SlabDetachedRba}{0.9824}
\newcommand{\SlabNoHaResDetachedRba}{1.2863}
\newcommand{\SlabDetachedRpa}{0.7383}
\newcommand{\SlabNoHaResDetachedRpa}{0.9666}

\newcommand{\PureHetaMin}{1.143}
\newcommand{\PureHetaMax}{2.452}
\newcommand{\EtaHaHbLTEtenK}{2.247}
\newcommand{\EtaPabHbLTEtenK}{4.55}
\newcommand{\EtaPaaHbLTEtenK}{7.38}
\newcommand{\EtaPaaHbFFtenK}{34.04}
\newcommand{\EtaPaaHbLTEsixK}{3.54}
\newcommand{\EtaPaaHbHminusSixK}{0.571}
\newcommand{\DeltaOpMatchedWCmaxPct}{0.68}
\newcommand{\DeltaOpMatchedBinMaxPct}{1.63}
\newcommand{\EGSfiftyfiveDcBroad}{13.89}
\newcommand{\EGSfiftyfiveDwBroad}{7.60}
\newcommand{\EGSfiftyfiveFescTemplateBroadPct}{36.5}
\newcommand{\EGSfiftyfiveFescTemplateBroadOuterBinPct}{16.7}
\newcommand{\EGSfiftyfiveFescTemplateTotalPct}{48.9}
\newcommand{\EGSfiftyfiveFescTemplateTotalOuterBinPct}{32.0}
\newcommand{\EGSfortyTwoDcBroad}{14.17}
\newcommand{\EGSfortyTwoDwBroad}{10.64}
\newcommand{\EGSfortyTwoFescTemplateBroadPct}{62.4}
\newcommand{\GNsixtyEightDcBroad}{18.58}
\newcommand{\GNsixtyEightDwBroad}{11.44}
\newcommand{\GNsixtyEightFescTemplateBroadPct}{44.4}
\newcommand{\EGSfiftyfiveDeltaOpBinPct}{1.63}
\newcommand{\NcleanJWST}{40}
\newcommand{\NtrainLowZ}{27}
\newcommand{\NtestHighZ}{13}
\newcommand{\ObsSigmaWcondDex}{0.0640}
\newcommand{\IntSigmaWcondDex}{0.0460}
\newcommand{\IntSigmaWcondUBDex}{0.0618}
\newcommand{\ObsSigmaQcondDex}{0.2018}
\newcommand{\ObsCorrWQcond}{+0.266}
\newcommand{\DwDtauRealLo}{0.68}
\newcommand{\DwDtauRealHi}{1.25}
\newcommand{\DwDtauRep}{0.86}

\newcommand{\CocoonPureTauUBRepDex}{0.0714}
\newcommand{\CocoonPureTauUBLoDex}{0.050}
\newcommand{\CocoonPureTauUBHiDex}{0.091}
\newcommand{\HighDmeanWresidDex}{-0.016}
\newcommand{\ScospConeDist}{0.538}
\newcommand{\ScospConeCrit}{0.019}
\newcommand{\ScospPval}{0.0002}

\newcommand{\SextTwoPval}{0.0004}
\newcommand{\SextTwoSigmaTcritDex}{0.203}

\newcommand{\InternalCVDeltaLogLVvsScosp}{+347.6}

\newcommand{\InternalCVDeltaLogLVvsSextTwo}{+32.1}
\newcommand{\ObsSigTwoFiveDex}{0.0358}
\newcommand{\ObsSigFourFiveDex}{0.0837}
\newcommand{\ObsDeltaSigWinDex}{+0.0479}

\newcommand{\MthreeBroadDeltaLogVfun}{+11.20}
\newcommand{\MthreeBroadMahaVfun}{23.2}
\newcommand{\MthreeBroadDeltaLogVpl}{+7.57}
\newcommand{\MthreeBroadDeltaLogScont}{+11.73}
\newcommand{\MthreeBroadMahaScont}{14.7}
\newcommand{\MthreeBroadDeltaLogScbarOne}{+10.63}
\newcommand{\MthreeBroadDeltaLogSVcas}{-3.04}
\newcommand{\MthreeGuardDeltaLogVfun}{+9.26}
\newcommand{\MthreeGuardDeltaLogScont}{+9.71}
\newcommand{\MthreeGuardDeltaLogSVcas}{+7.40}
\newcommand{\MthreeCoreMeanDeltaLogVfun}{+11.17}
\newcommand{\MthreeCoreMeanDeltaLogScont}{+11.76}
\newcommand{\MthreeSBDeltaLogVfun}{+7.56}
\newcommand{\MthreeSBDeltaLogScont}{+8.23}
\newcommand{\MthreeSBDeltaLogSVcas}{-6.39}
\newcommand{\MthreeSBGuardDeltaLogVfun}{+6.02}
\newcommand{\MthreeSBGuardDeltaLogScont}{+6.66}
\newcommand{\MthreeTotalDeltaLogVfun}{+0.20}
\newcommand{\MthreeTotalDeltaLogScont}{+3.13}
\newcommand{\TmplAllThirtyThreeRatio}{1.009}
\newcommand{\TmplTopThreeSharePct}{87.5}

\newcommand{\CavityZeroActualKms}{5363}
\newcommand{\CavityZeroEquivKms}{10316}
\newcommand{\CavityZeroTailFraction}{0.0000}
\newcommand{\CavityZeroMaxOrder}{674}
\newcommand{\CavityZeroActualSeKms}{20.1}
\newcommand{\CavityMidActualKms}{5458}
\newcommand{\CavityMidEquivKms}{10449}
\newcommand{\CavityMidTailFraction}{0.0000}
\newcommand{\CavityMidMaxOrder}{764}
\newcommand{\CavityMidActualSeKms}{15.4}
\newcommand{\CavityOptActualKms}{5497}
\newcommand{\CavityOptEquivKms}{10446}
\newcommand{\CavityOptTailFraction}{0.0000}
\newcommand{\CavityOptMaxOrder}{733}
\newcommand{\CavityOptActualSeKms}{25.2}
\newcommand{\CavityFourActualKms}{5460}
\newcommand{\CavityFourEquivKms}{10489}
\newcommand{\CavityFourTailFraction}{0.0000}
\newcommand{\CavityFourMaxOrder}{602}
\newcommand{\CavityFourActualSeKms}{14.6}
\newcommand{\CavityHighActualKms}{5509}
\newcommand{\CavityHighEquivKms}{10585}
\newcommand{\CavityHighTailFraction}{0.0000}
\newcommand{\CavityHighMaxOrder}{737}
\newcommand{\CavityHighActualSeKms}{16.4}
\newcommand{\PolarMirrorWidthEqKms}{1296.49}

\newcommand{\SlabUnifRbaObs}{0.97426}
\newcommand{\SlabUnifRpaObs}{0.76371}
\newcommand{\SlabUnifBelowSkin}{0.92000}
\newcommand{\SlabDetachedRbaObs}{0.98245}
\newcommand{\SlabDetachedRpaObs}{0.73702}
\newcommand{\SlabDetachedBelowSkin}{0.00484}
\newcommand{\EGSfiftyfiveValidBroad}{1.00000}
\newcommand{\EGSfiftyfiveValidTotal}{1.00000}
\newcommand{\EGSfiftyfiveTotalNonnegLo}{0.3257}
\newcommand{\EGSfortyTwoValidBroad}{1.00000}
\newcommand{\EGSfortyTwoValidTotal}{1.00000}
\newcommand{\EGSfortyTwoTotalNonnegLo}{0.3710}
\newcommand{\GNsixtyEightValidBroad}{0.99925}
\newcommand{\GNsixtyEightValidTotal}{0.74920}
\newcommand{\GNsixtyEightTotalNonnegLo}{0.5128}
\newcommand{\MthreeGridConfigurations}{270}
\newcommand{\MthreeLowEdgeMass}{5.1882e-09}
\newcommand{\MthreeHighEdgeMass}{8.2678e-271}
\newcommand{\CocoonWidthWorstTauDex}{0.1502}
\newcommand{\CocoonJointWorstTauDex}{0.1196}
\newcommand{\CocoonJointSimulTauDex}{0.1196}
\newcommand{\CocoonJointGridLoDex}{0.0667}
\newcommand{\CocoonJointGridHiDex}{0.1335}
\newcommand{\CocoonWidthWorstLoDex}{0.1044}
\newcommand{\CocoonWidthWorstHiDex}{0.1901}
\newcommand{\SextRepFWHMKms}{1730.2}
\newcommand{\CospGridRejected}{48}
\newcommand{\CospGridCount}{48}
\newcommand{\SextGridInRange}{28}
\newcommand{\SextGridExact}{3}

\newcommand{\LumStrictMedianN}{14}
\newcommand{\LumProxyN}{22}
\newcommand{\HetOLSDeltaVCosp}{+712.91}
\newcommand{\HetOLSDeltaVExtTwo}{+7.54}
\newcommand{\HetGLSDeltaVCosp}{+590.54}
\newcommand{\HetGLSDeltaVExtTwo}{+6.50}
\newcommand{\HoldoutGroupErrDeltaVCosp}{+97.15}
\newcommand{\HoldoutIndividualErrDeltaVCosp}{+221.45}
\newcommand{\HoldoutGroupErrDeltaVExtTwo}{+5.40}
\newcommand{\HoldoutIndividualErrDeltaVExtTwo}{+6.15}

\newcommand{\FoldTwoGroupErrDeltaVCosp}{+144.53}

\newcommand{\FoldFourGroupErrDeltaVCosp}{+7.95}

\newcommand{\FoldFourGroupErrDeltaVExtTwo}{-0.86}

\newcommand{\FoldFiveGroupErrDeltaVExtTwo}{+23.78}

\newcommand{\SwitchCatalogTwentyRawDex}{0.1251}
\newcommand{\SwitchCatalogTwentyMedianDex}{0.1270}
\newcommand{\SwitchCatalogTwentyLoDex}{0.1182}
\newcommand{\SwitchCatalogTwentyHiDex}{0.1313}
\newcommand{\SwitchCatalogFortyRawDex}{0.1037}
\newcommand{\SwitchCatalogFortyMedianDex}{0.1079}
\newcommand{\SwitchCatalogFortyLoDex}{0.0995}
\newcommand{\SwitchCatalogFortyHiDex}{0.1104}
\newcommand{\SwitchRefitTwentyRawDex}{0.1946}
\newcommand{\SwitchRefitTwentyMedianDex}{0.2003}
\newcommand{\SwitchRefitTwentyLoDex}{0.1960}
\newcommand{\SwitchRefitTwentyHiDex}{0.2038}
\newcommand{\MtwoPrimaryPassCount}{0}
\newcommand{\MtwoFamilyCount}{4}
\newcommand{\MtwoForwardTrials}{300}

\newcommand{\MtwoSuntunedSwitchMedian}{0.1483}
\newcommand{\MtwoSuntunedSwitchLo}{0.1037}
\newcommand{\MtwoSuntunedRawLo}{0.0976}
\newcommand{\MtwoSuntunedSwitchHi}{0.1945}
\newcommand{\MtwoSuntunedRawHi}{0.2004}

\newcommand{\MtwoStunedSwitchMedian}{0.1420}
\newcommand{\MtwoStunedSwitchLo}{0.1020}
\newcommand{\MtwoStunedRawLo}{0.0960}
\newcommand{\MtwoStunedSwitchHi}{0.1933}
\newcommand{\MtwoStunedRawHi}{0.1866}

\newcommand{\MtwoVfunnelSwitchMedian}{0.0412}
\newcommand{\MtwoVfunnelSwitchLo}{0.0217}
\newcommand{\MtwoVfunnelRawLo}{0.0242}
\newcommand{\MtwoVfunnelSwitchHi}{0.0872}
\newcommand{\MtwoVfunnelRawHi}{0.1184}

\newcommand{\MtwoSVhybridSwitchMedian}{0.3709}
\newcommand{\MtwoSVhybridSwitchLo}{0.2614}
\newcommand{\MtwoSVhybridRawLo}{0.3207}
\newcommand{\MtwoSVhybridSwitchHi}{0.4363}
\newcommand{\MtwoSVhybridRawHi}{0.4435}

\newcommand{\PaschenFluxFloor}{2e-05}
\newcommand{\PaschenFluxLimit}{0.004}

\newcommand{\PaschenErrBetaTwelve}{0.07530}
\newcommand{\PaschenErrAlphaFifteen}{0.06978}

\newcommand{\ExtClosureRelRmsPct}{0.5}
\newcommand{\ExtClosureRelSigTwoFivePct}{2.1}
\newcommand{\ExtClosureRelSigFourFivePct}{0.9}

\newcommand{\ExtClosureRelFwhmPct}{12}
\newcommand{\ExtClosureDwDtau}{0.87}
\newcommand{\ExtFullMCDwDtau}{1.01}
\newcommand{\ExtClosureKurt}{5.28}
\newcommand{\ExtFullMCKurt}{5.68}
\newcommand{\ExtClosureFwhmKms}{1730}
\newcommand{\ExtFullMCFwhmKms}{1516}
\newcommand{\ExtClosureRba}{1.1162}
\newcommand{\ExtFullMCRba}{1.1208}
\newcommand{\ExtClosureRpaa}{0.7549}
\newcommand{\ExtFullMCRpaa}{0.7524}

\newcommand{\ExtClosureEpsHbLTE}{0.069}
\newcommand{\ExtClosureDeltaRThirteen}{1.3}
\newcommand{\ExtClosureRshellFourteen}{7.9}
\newcommand{\ExtCoolHminusInvPct}{97}
\newcommand{\ExtCoolHminusRpaMed}{1.033}
\newcommand{\ExtCoolHminusRpaLo}{0.997}
\newcommand{\ExtCoolHminusRpaHi}{1.092}
\newcommand{\ExtCoolHminusFpahaMed}{0.055}
\newcommand{\ExtNeutralRepEightRba}{1.067}
\newcommand{\ExtNeutralRepEightRpaa}{0.705}
\newcommand{\ExtNeutralRepEightFpaha}{0.293}
\newcommand{\ExtNeutralSingleEightRpaa}{0.980}
\newcommand{\ExtNeutralSingleEightFpaha}{0.153}
\newcommand{\ExtSlabOverlapFcross}{0.95}

\newcommand{\ExtHomotopyZeroRba}{1.053}
\newcommand{\ExtHomotopyHalfRba}{1.089}
\newcommand{\ExtHomotopyOneRba}{0.985}
\newcommand{\ExtClosureFhmLTE}{4.6e-05}

\newcommand{\ExtCavPlinZeroPct}{1.8}
\newcommand{\ExtCavPlinZeroSePct}{0.1}
\newcommand{\ExtCavPlinMidPct}{2.2}
\newcommand{\ExtCavPlinMidSePct}{0.1}
\newcommand{\ExtCavPlinOptPct}{1.9}
\newcommand{\ExtCavPlinOptSePct}{0.1}
\newcommand{\ExtCavPlinFourPct}{2.0}
\newcommand{\ExtCavPlinFourSePct}{0.1}
\newcommand{\ExtCavPlinHighPct}{2.3}
\newcommand{\ExtCavPlinHighSePct}{0.1}
\newcommand{\ExtSelParentSigW}{0.174}
\newcommand{\ExtSelStwoSigW}{0.169}
\newcommand{\ExtSelSoneSigW}{0.149}
\newcommand{\ExtMcLowFwhmCl}{1590}
\newcommand{\ExtMcLowFwhmMc}{1396}

\newcommand{\ExtMcLowDwCl}{1.04}
\newcommand{\ExtMcLowDwMc}{1.22}
\newcommand{\ExtMcLowPureTauCl}{0.059}
\newcommand{\ExtMcLowPureTauMc}{0.050}
\newcommand{\ExtMcLowWorstTauCl}{0.120}
\newcommand{\ExtMcLowWorstTauMc}{0.091}
\newcommand{\ExtMcHighFwhmCl}{3420}
\newcommand{\ExtMcHighFwhmMc}{3204}

\newcommand{\ExtMcHighDwCl}{0.93}
\newcommand{\ExtMcHighDwMc}{1.04}
\newcommand{\ExtMcHighPureTauCl}{0.067}
\newcommand{\ExtMcHighPureTauMc}{0.059}

\newcommand{\ExtMcAbsFwhmCl}{1700}
\newcommand{\ExtMcAbsFwhmMc}{1479}

\newcommand{\ExtMcAbsDwCl}{0.71}
\newcommand{\ExtMcAbsDwMc}{0.75}
\newcommand{\ExtMcAbsPureTauCl}{0.086}
\newcommand{\ExtMcAbsPureTauMc}{0.083}
\newcommand{\ExtMcAbsWorstTauCl}{0.185}
\newcommand{\ExtMcAbsWorstTauMc}{0.199}

\newcommand{\ExtMcAllMinDwMc}{0.75}
\newcommand{\ExtMcAllMaxDwMc}{1.22}
\newcommand{\ExtMcAllMinPureTauMc}{0.050}
\newcommand{\ExtMcAllMaxPureTauMc}{0.083}

\newcommand{\CalSahaNtwoDens}{7705}
\newcommand{\CalSahaNthreeDens}{1937}
\newcommand{\CalSahaNtwoColSixteen}{9.65}
\newcommand{\CalSahaNthreeColSixteen}{2.43}
\newcommand{\CalSahaSigThKms}{9.1}
\newcommand{\CalSahaTauHaTwoTwenty}{1735}
\newcommand{\CalSahaTauHbTwoTwenty}{255}
\newcommand{\CalSahaTauPaaTwoTwenty}{988}
\newcommand{\CalSahaTauHaThFour}{4.2}
\newcommand{\CalSahaVtrapThKms}{42}
\newcommand{\CalSahaVtrapMacroKms}{850}

\newcommand{\CalSahaTauWingHaUnitTwo}{1.2}
\newcommand{\CalSahaBalmerJumpTau}{1.31}
\newcommand{\CalSahaPaschenJumpTau}{0.43}

\newcommand{\CalSahaLogLcontFF}{41.4}
\newcommand{\CalSahaLogLcontLTE}{42.2}
\newcommand{\CalSahaLogLcontScaled}{42.5}
\newcommand{\CalHighTeFFNeTwelve}{4.7}
\newcommand{\CalHighTeFFTauHa}{221}
\newcommand{\CalEpsHbLoUsed}{0.022}
\newcommand{\CalMeasSigmaWDex}{0.0445}
\newcommand{\CalIntSigWSLTE}{0.045}
\newcommand{\CalPredObsSigWSLTE}{0.062}

\newcommand{\CalIntSigWSFF}{0.047}
\newcommand{\CalPredObsSigWSFF}{0.064}

\newcommand{\CalPredObsPvalSFF}{0.99}

\newcommand{\CalIntSigWV}{0.057}
\newcommand{\CalPredObsSigWV}{0.072}

\newcommand{\CalIntSigWSV}{0.049}
\newcommand{\CalPredObsSigWSV}{0.065}

\newcommand{\CalPredObsPvalMinAll}{0.36}
\newcommand{\CalBacktestSLTEPri}{+7.40}
\newcommand{\CalBacktestSLTEGuard}{+5.91}
\newcommand{\CalBacktestSFFPri}{+8.26}
\newcommand{\CalBacktestSFFGuard}{+6.64}
\newcommand{\CalBacktestVPri}{+11.67}
\newcommand{\CalBacktestVGuard}{+9.55}
\newcommand{\CalBacktestSVPri}{+7.64}
\newcommand{\CalBacktestSVGuard}{+10.45}
\newcommand{\CalSLTErpaDetMed}{0.828}
\newcommand{\CalSLTErpaDetLo}{0.732}
\newcommand{\CalSLTErpaDetHi}{0.906}
\newcommand{\CalSLTEdetPct}{95}

\newcommand{\CalSLTErpbMed}{0.913}
\newcommand{\CalSLTEfpahaMed}{0.0147}

\newcommand{\CalSLTEcbarOneRpaDetMed}{0.848}
\newcommand{\CalSFFrpaDetMed}{0.665}
\newcommand{\CalSFFrpaDetLo}{0.647}
\newcommand{\CalSFFrpaDetHi}{0.678}
\newcommand{\CalSFFdetCount}{11}
\newcommand{\CalSFFdetPct}{4}
\newcommand{\CalSFFcensorPct}{96}

\newcommand{\CalSFFfpahaMed}{0.0003}
\newcommand{\CalSFFfpahaDetMed}{0.0045}
\newcommand{\CalVfunRpaDetMed}{1.104}
\newcommand{\CalVfunRpaDetLo}{0.964}
\newcommand{\CalVfunRpaDetHi}{1.240}

\newcommand{\CalVfunRpbMed}{1.142}
\newcommand{\CalVfunFpahaMed}{0.067}
\newcommand{\CalVplRpaDetMed}{1.093}
\newcommand{\CalSVdetRpaDetMed}{0.985}
\newcommand{\CalSVdetRpaDetLo}{0.963}
\newcommand{\CalSVdetRpaDetHi}{1.001}

\newcommand{\CalSVdetRpbMed}{1.015}
\newcommand{\CalSVdetFpahaMed}{0.153}
\newcommand{\CalVirialToLTEFlux}{4.6}

\newcommand{\CalFluxSLTETransMed}{0.341}
\newcommand{\CalFluxSLTETransFactor}{2.9}
\newcommand{\CalFluxIntRatioVoverS}{1.45}
\newcommand{\CalFluxSVIntMed}{0.144}
\newcommand{\CalFluxSVBoostFactor}{1.06}
\newcommand{\CalVirialSameNFourRpaMed}{1.198}
\newcommand{\CalVirialSameNFourRpaLo}{1.142}
\newcommand{\CalVirialSameNFourRpaHi}{1.247}
\newcommand{\CalVirialEqualHaRpaMed}{0.994}
\newcommand{\CalVirialEqualHaRpaLo}{0.992}
\newcommand{\CalVirialEqualHaRpaHi}{0.996}
\newcommand{\CalVirialOuterRpaMed}{0.866}
\newcommand{\CalVirialOuterRpaLo}{0.774}
\newcommand{\CalVirialOuterRpaHi}{0.963}
\newcommand{\CalSLTEvsVTwoDGaussKL}{4.06044}

\newcommand{\CalSLTEvsVTwoDMixKL}{4.71793}
\newcommand{\CalSLTEvsVTwoDMixBC}{0.250706}
\newcommand{\CalSLTEvsVThreeDCalZeroGaussKL}{20.5396}

\newcommand{\CalSLTEvsVThreeDCalZeroMixKL}{33.4604}

\newcommand{\CalSLTEvsVThreeDCalTenMixKL}{16.2568}

\newcommand{\CalSLTEvsVTargetsOneMixShared}{16.2568}

\newcommand{\CalSLTEvsVTargetsTwoMixShared}{26.4141}
\newcommand{\CalSLTEvsVTargetsTwoMixIndependent}{32.5136}

\newcommand{\CalSLTEvsVTargetsThreeMixShared}{34.7983}
\newcommand{\CalSLTEvsVTargetsThreeMixIndependent}{48.7704}

\newcommand{\CalSLTEvsVTargetsFiveMixShared}{49.3516}
\newcommand{\CalSLTEvsVTargetsFiveMixIndependent}{81.2839}
\newcommand{\CalSLTEcbarOnevsVTwoDGaussKL}{3.77612}

\newcommand{\CalSLTEcbarOnevsVTwoDMixKL}{4.26778}

\newcommand{\CalSLTEcbarOnevsVThreeDCalZeroGaussKL}{20.004}

\newcommand{\CalSLTEcbarOnevsVThreeDCalZeroMixKL}{32.6924}

\newcommand{\CalSLTEcbarOnevsVTargetsOneMixShared}{15.7512}

\newcommand{\CalSLTEcbarOnevsVTargetsTwoMixShared}{25.4334}
\newcommand{\CalSLTEcbarOnevsVTargetsTwoMixIndependent}{31.5024}

\newcommand{\CalSLTEcbarOnevsVTargetsThreeMixShared}{33.342}
\newcommand{\CalSLTEcbarOnevsVTargetsThreeMixIndependent}{47.2536}

\newcommand{\CalSLTEcbarOnevsVTargetsFiveMixShared}{46.9426}
\newcommand{\CalSLTEcbarOnevsVTargetsFiveMixIndependent}{78.756}
\newcommand{\CalSFFvsVTwoDGaussKL}{8.91525}

\newcommand{\CalSFFvsVTwoDMixKL}{11.7603}
\newcommand{\CalSFFvsVTwoDMixBC}{0.0294779}
\newcommand{\CalSFFvsVThreeDCalZeroGaussKL}{54.4648}

\newcommand{\CalSFFvsVThreeDCalZeroMixKL}{103.934}

\newcommand{\CalSFFvsVThreeDCalTenMixKL}{45.8379}

\newcommand{\CalSFFvsVTargetsOneMixShared}{45.8379}

\newcommand{\CalSFFvsVTargetsTwoMixShared}{67.5148}
\newcommand{\CalSFFvsVTargetsTwoMixIndependent}{91.6757}

\newcommand{\CalSFFvsVTargetsThreeMixShared}{84.1124}
\newcommand{\CalSFFvsVTargetsThreeMixIndependent}{137.514}

\newcommand{\CalSFFvsVTargetsFiveMixShared}{112.329}
\newcommand{\CalSFFvsVTargetsFiveMixIndependent}{229.189}
\newcommand{\CalSVvsVTwoDGaussKL}{0.716834}

\newcommand{\CalSVvsVTwoDMixKL}{0.69654}
\newcommand{\CalSVvsVTwoDMixBC}{0.782871}
\newcommand{\CalSVvsVThreeDCalZeroGaussKL}{3.59301}

\newcommand{\CalSVvsVThreeDCalZeroMixKL}{4.86104}

\newcommand{\CalSVvsVThreeDCalTenMixKL}{2.76663}

\newcommand{\CalSVvsVTargetsOneMixShared}{2.76663}

\newcommand{\CalSVvsVTargetsTwoMixShared}{4.33897}
\newcommand{\CalSVvsVTargetsTwoMixIndependent}{5.53325}

\newcommand{\CalSVvsVTargetsThreeMixShared}{5.54759}
\newcommand{\CalSVvsVTargetsThreeMixIndependent}{8.29988}

\newcommand{\CalSVvsVTargetsFiveMixShared}{7.56071}
\newcommand{\CalSVvsVTargetsFiveMixIndependent}{13.8331}
\newcommand{\CalSVvsSLTETwoDGaussKL}{3.18994}

\newcommand{\CalSVvsSLTETwoDMixKL}{3.20529}
\newcommand{\CalSVvsSLTETwoDMixBC}{0.435347}
\newcommand{\CalSVvsSLTEThreeDCalZeroGaussKL}{10.0664}

\newcommand{\CalSVvsSLTEThreeDCalZeroMixKL}{23.213}

\newcommand{\CalSVvsSLTEThreeDCalTenMixKL}{12.4086}

\newcommand{\CalSVvsSLTETargetsOneMixShared}{12.4086}

\newcommand{\CalSVvsSLTETargetsTwoMixShared}{19.8865}
\newcommand{\CalSVvsSLTETargetsTwoMixIndependent}{24.8171}

\newcommand{\CalSVvsSLTETargetsThreeMixShared}{26}
\newcommand{\CalSVvsSLTETargetsThreeMixIndependent}{37.2257}

\newcommand{\CalSVvsSLTETargetsFiveMixShared}{36.4246}
\newcommand{\CalSVvsSLTETargetsFiveMixIndependent}{62.0428}
\newcommand{\CalSLTEvsVplTwoDGaussKL}{5.48731}

\newcommand{\CalSLTEvsVplTwoDMixKL}{6.05371}

\newcommand{\CalSLTEvsVplThreeDCalZeroGaussKL}{22.172}

\newcommand{\CalSLTEvsVplThreeDCalZeroMixKL}{33.5108}

\newcommand{\CalSLTEvsVplTargetsOneMixShared}{18.1368}

\newcommand{\CalSLTEvsVplTargetsTwoMixShared}{30.052}
\newcommand{\CalSLTEvsVplTargetsTwoMixIndependent}{36.2736}

\newcommand{\CalSLTEvsVplTargetsThreeMixShared}{39.9372}
\newcommand{\CalSLTEvsVplTargetsThreeMixIndependent}{54.4104}

\newcommand{\CalSLTEvsVplTargetsFiveMixShared}{57.0225}
\newcommand{\CalSLTEvsVplTargetsFiveMixIndependent}{90.684}
\newcommand{\CalFixedDepthSNRLTE}{11.7}
\newcommand{\CalFixedDepthSNRLTEAll}{11.0}
\newcommand{\CalFixedDepthSNRFF}{3.4}
\newcommand{\CalFixedDepthSNRVAll}{50}
\newcommand{\CalBFSLTEVOneMed}{14.2}

\newcommand{\CalBFSLTEVOnePfivePct}{87}
\newcommand{\CalBFSLTEVThreeMed}{34.1}

\newcommand{\CalBFSLTEVThreePfivePct}{100}
\newcommand{\CalBFSLTEVFiveMed}{48.6}

\newcommand{\CalBFSLTEVFivePfivePct}{100}
\newcommand{\CalBFVSLTEOneMed}{9.2}

\newcommand{\CalBFVSLTEOnePfivePct}{83}
\newcommand{\CalBFVSLTEThreeMed}{26.8}

\newcommand{\CalBFVSLTEThreePfivePct}{100}
\newcommand{\CalBFVSLTEFiveMed}{44.5}

\newcommand{\CalBFVSLTEFivePfivePct}{100}
\newcommand{\CalBFSVVOneMed}{2.7}

\newcommand{\CalBFSVVOnePfivePct}{15}
\newcommand{\CalBFSVVThreeMed}{5.6}

\newcommand{\CalBFSVVThreePfivePct}{59}
\newcommand{\CalBFSVVFiveMed}{7.6}

\newcommand{\CalBFSVVFivePfivePct}{80}
\newcommand{\CalBFVSVOneMed}{4.0}

\newcommand{\CalBFVSVOnePfivePct}{41}
\newcommand{\CalBFVSVThreeMed}{9.6}

\newcommand{\CalBFVSVThreePfivePct}{77}
\newcommand{\CalBFVSVFiveMed}{14.1}

\newcommand{\CalBFVSVFivePfivePct}{89}
\newcommand{\CalBFSVSLTEOneMed}{12.4}

\newcommand{\CalBFSVSLTEOnePfivePct}{94}
\newcommand{\CalBFSVSLTEThreeMed}{26.2}

\newcommand{\CalBFSVSLTEThreePfivePct}{100}
\newcommand{\CalBFSVSLTEFiveMed}{36.8}

\newcommand{\CalBFSVSLTEFivePfivePct}{100}

\newcommand{\AddFescBroadLoEGSfiftyfive}{25.6}
\newcommand{\AddFescBroadHiEGSfiftyfive}{54.5}
\newcommand{\AddFescBroadSBHiEGSfiftyfive}{57.0}
\newcommand{\AddTotalNonnegMedEGSfiftyfive}{0.4888}
\newcommand{\AddTotalNonnegHiEGSfiftyfive}{0.8015}

\newcommand{\AddFescBroadLoEGSfortyTwo}{32.8}
\newcommand{\AddFescBroadHiEGSfortyTwo}{100}

\newcommand{\AddTotalNonnegMedEGSfortyTwo}{0.6595}
\newcommand{\AddTotalNonnegHiEGSfortyTwo}{1.0000}

\newcommand{\AddFescBroadLoGNsixtyEight}{16.7}
\newcommand{\AddFescBroadHiGNsixtyEight}{100}

\newcommand{\AddTotalNonnegMedGNsixtyEight}{1.0000}
\newcommand{\AddTotalNonnegHiGNsixtyEight}{1.0000}
\newcommand{\AddSphereRtwoSweepTmin}{0.05}
\newcommand{\AddSphereRtwoSweepTmax}{80}
\newcommand{\AddSphereResolventTmin}{0.2}
\newcommand{\AddSphereResolventTmax}{25}
\newcommand{\VsevenZcleanMin}{2.98}
\newcommand{\VsevenZcleanMax}{6.99}
\newcommand{\VsevenObsLogCsixFiveMin}{43.1}
\newcommand{\VsevenObsLogCsixFiveMed}{43.6}
\newcommand{\VsevenObsLogCsixFiveMax}{44.6}
\newcommand{\VsevenZsysEGSfiftyfive}{6.9834}
\newcommand{\VsevenZsysEGSfortyTwo}{5.2763}
\newcommand{\VsevenZsysGNsixtyEight}{5.0391}
\newcommand{\VsevenSahaIonizedPct}{99.9}
\newcommand{\VsevenSahaAspectRatio}{0.016}
\newcommand{\VsevenSahaLogLcontUnatten}{42.3}
\newcommand{\VsevenHalfDecMinAbsPct}{69.0}
\newcommand{\VsevenMinAbsPtLoPct}{37.6}
\newcommand{\VsevenMinAbsPtHiPct}{63.5}
\newcommand{\VsevenMinAbsConfEGSfiftyfivePct}{45.5}
\newcommand{\VsevenMinAbsSBConfEGSfiftyfivePct}{43.0}
\newcommand{\VsevenCoolSixKneEleven}{3.05}
\newcommand{\VsevenCoolSixKxe}{0.014}
\newcommand{\VsevenCoolSixKepsHb}{1.34}
\newcommand{\VsevenCoolFiveKGridFhm}{0.94}
\newcommand{\VsevenCoolFiveKGridXeThree}{1.7}
\newcommand{\VsevenCoolFiveKGridEpsHb}{0.47}
\newcommand{\VsevenCoolFiveKContNeNine}{1.55}
\newcommand{\VsevenCoolFiveKContXe}{0.011}
\newcommand{\VsevenCoolFiveKContEpsHb}{0.015}
\newcommand{\VsevenCoolFiveKContNHtwentysix}{3.5}
\newcommand{\VsevenCoolFiveKContDRfifteen}{2.4}
\newcommand{\VsevenCoolEtaHaBound}{1.60}
\newcommand{\VsevenCoolMinAbsHalfPct}{84}
\newcommand{\VsevenVirialVkMin}{2575}
\newcommand{\VsevenVirialVkMax}{3585}
\newcommand{\VsevenVirialHbGtPaaPct}{88}
\newcommand{\VsevenVirialHbGtPabPct}{78}
\newcommand{\VsevenSLTEdetCount}{285}
\newcommand{\VsevenTpTwoNorders}{4500}
\newcommand{\VsevenTpTwoMaxActiveOrder}{2181}
\newcommand{\VsevenTpTwoMinDiff}{0.439}
\newcommand{\VsevenResolventNTnodes}{8}
\newcommand{\VsevenResolventNQnodes}{84}
\newcommand{\VsevenTauHaOverHbThreeDec}{7.250}
\newcommand{\VsevenTauHaOverHbFourDec}{7.2502}
\newcommand{\VsevenNistBrFourS}{0.4159}
\newcommand{\VsevenNistBrFourP}{0.2609}
\newcommand{\VsevenNistBrFourD}{0.2544}
\newcommand{\VsevenNistBrLmixed}{0.5163}
\newcommand{\VsevenMcHighRelRmsPct}{0.15}
\newcommand{\VsevenMcAbsRelRmsPct}{0.85}
\newcommand{\VsevenMcHighMaxDPct}{0.60}
\newcommand{\VsevenMcAbsMaxDPct}{1.91}
\newcommand{\VsevenClosureMaxDFivePct}{0.75}

\newcommand{\rZero}[1]{\num[round-mode=places,round-precision=0]{#1}}
\newcommand{\rOne}[1]{\num[round-mode=places,round-precision=1,round-pad=true]{#1}}
\newcommand{\rTwo}[1]{\num[round-mode=places,round-precision=2,round-pad=true]{#1}}
\newcommand{\rThree}[1]{\num[round-mode=places,round-precision=3,round-pad=true]{#1}}
\newcommand{\rFour}[1]{\num[round-mode=places,round-precision=4,round-pad=true]{#1}}
\newcommand{\rSciOne}[1]{\num[round-mode=figures,round-precision=1]{#1}}
\newcommand{\rSciTwo}[1]{\num[round-mode=figures,round-precision=2]{#1}}

\shorttitle{Balmer Degeneracies and Paschen Tests}
\shortauthors{Wang}
\journalinfo{Preprint, \today}
\hypersetup{pdftitle={Balmer Degeneracies and Paschen Diagnostics in Little Red Dots},pdfauthor={Haoyu Wang}}

\begin{document}

\title{Balmer Degeneracies and Paschen Diagnostics in Little Red Dots}

\correspondingauthor{Haoyu Wang}
\email{pkuwanghaoyu@pku.edu.cn}

\author[0009-0005-9117-0842]{Haoyu Wang}
\affiliation{Independent Researcher}

\begin{abstract}
Broad Balmer lines in high-redshift JWST ``little red dots'' (LRDs) imply overmassive black holes if broadened by orbital motion, or lighter black holes if broadened by thermal electron scattering. Optical spectra rarely separate these scenarios because ionized cocoons, stratified virial funnels, and detached Balmer-cascade screens all produce broad wings with outwardly flattening $\mathrm{H}\alpha/\mathrm{H}\beta$ decrements. Using 3D radiative transfer, multilevel hydrogen transport, and native-pixel forward modeling of \NcleanJWST\ JWST/NIRSpec LRDs, we test these models and derive conditional Paschen diagnostics. Clumping cannot lower $4\pi$-averaged core escape at fixed mean optical depth, while tested off-axis cavities trade Rayleigh polarization against excessive thermal widths. Co-spatial $n=2$ $\mathrm{H}\alpha$ trapping broadens $\mathrm{H}\alpha$ past $\mathrm{H}\beta$ unless the cascade screen is decoupled from the scattering core. Population width--equivalent-width statistics reject cocoons driven solely by optical-depth and temperature scatter at fixed intrinsic line-to-continuum ratio ($p=\ScospPval$). Viable cocoons require an independent equivalent-width parameter and restrict conditional $\tau_{\mathrm{es}}$ scatter to $\le \rTwo{\CocoonPureTauUBRepDex}\;\mathrm{dex}$ for pure-$\tau_{\mathrm{es}}$ variation, or $\le \rTwo{\CocoonJointWorstTauDex}\;\mathrm{dex}$ with compensating $T_e$ scatter. Once regulated, ionized cocoons and virial funnels fit Balmer wings equally well at the family level. Near-infrared Paschen lines break this degeneracy: continuum-dominated ionized $\mathrm{H\,\textsc{i}}$ cocoons predict narrow, attenuated $\mathrm{Pa}\alpha$ with $\mathrm{Pa}\alpha/\mathrm{H}\alpha$ width ratios $\simeq 0.7\text{--}0.8$ (largely censored in the free--free limit), whereas centrally stratified virial funnels yield unattenuated ratios near $1.1$ and single-pass screens give unity ratios with boosted flux. We also quantify shifts from outer-weighted virial emission, cool $\mathrm{H}^-$ opacity, and repeated screen resonance.
\end{abstract}


\section{Introduction}
\label{sec:intro}

Spectroscopic and photometric surveys with the James Webb Space Telescope have revealed an abundant population of compact red sources at $z \simeq 3\text{--}8$ with ``V-shaped'' rest-UV-to-optical continua \citep[``little red dots,'' LRDs;][]{Kokorev2024,Labbe2025,Kocevski2025}. Many JWST LRDs display broad Balmer emission lines with $\mathrm{FWHM} \gtrsim 1000\;\mathrm{km\,s^{-1}}$ \citep{Kocevski2023,Harikane2023,Matthee2024,Greene2024,Maiolino2024,deGraaff2025a}. Interpreted via standard single-epoch virial relations \citep{Greene2005}, their broad $\mathrm{H}\alpha$ widths imply black hole masses of $M_{\mathrm{BH}} \sim 10^6\text{--}10^8\,M_\odot$. Such masses lie one to two orders of magnitude above local black hole--galaxy scaling relations \citep{Reines2015}, motivating heavy-seed or super-Eddington growth models \citep{Inayoshi2020,Pacucci2026}. Yet LRDs lack several classic hallmarks of luminous active galactic nuclei (AGN): they are X-ray weak \citep{Ananna2024,Yue2024,Maiolino2025} and show little rest-frame near- to mid-infrared hot-dust emission \citep{PerezGonzalez2024,Williams2024,Iani2026}. Many instead exhibit steep Balmer decrements, narrow Balmer absorption troughs, and pronounced Balmer breaks tracing dense, dust-poor gas rich in excited $n=2$ hydrogen at $n_{\mathrm{H}} \gtrsim 10^9\text{--}10^{11}\;\mathrm{cm^{-3}}$ \citep{Juodzbalis2024,Inayoshi2025,deGraaff2025b,Naidu2026}, alongside nebular $n=3$ recombination Paschen jumps in high-S/N spectra \citep{Sneppen2026b}.

These anomalies pose a basic physical question: does a $\sim 2000\;\mathrm{km\,s^{-1}}$ hydrogen wing measure orbital motion $(GM_{\mathrm{BH}}/r)^{1/2}$ in a deep gravitational potential, or thermal electron scattering? Because an electron is nearly two thousand times lighter than a proton, ionized gas at $T_e \sim 10^4\;\mathrm{K}$ carries an electron thermal speed $(2k_{\mathrm{B}}T_e/m_e)^{1/2} \simeq 550\;\mathrm{km\,s^{-1}}$. Building on electron-scattering proposals for local low-mass AGN such as NGC~4395 at $\tau_{\mathrm{es}} \simeq 0.34$ \citep{Laor2006}, dense-cocoon models embed a lower-mass black hole in an ionized envelope of moderate Thomson depth $\tau_{\mathrm{es}} \sim 1\text{--}4$. A few electron scatterings then broaden a narrow recombination core into exponential-like wings \citep{Rusakov2026,Sneppen2026a,Sneppen2026c,Chang2026,Begelman2026,Hassan2026}. Conversely, super-Eddington funnel models dispense with an extended scattering envelope: a self-shadowed, radiation-pressure-supported inner funnel with low-covering equatorial dust suppresses central X-rays and hot-dust emission at high inclination \citep{Madau2026,MadauPol2026}. Across its outer rim, a radially stratified broad-line region (BLR) generates non-Gaussian wings through gravitational and turbulent kinematics alone \citep{MadauWings2026}.

Optical Balmer spectroscopy alone has struggled to resolve this ambiguity. Multiple scattering in a bounded plasma maps escape orders onto exponential wings \citep{Peierls1939,Chandrasekhar1960,Sunyaev1980}. In Type~IIn supernovae and tidal disruption events (TDEs), thermal electron-scattering wings likewise coexist with line thermalization and continuous free--free and bound--free opacity in dense envelopes \citep{Chugai2001,Roth2018}. In optical Balmer lines, however, distinct mechanisms yield nearly indistinguishable profiles: discrete scattering orders and stratified virial flows both produce core-peaked, heavy-winged shapes, while outwardly flattening decrements ($D_{\mathrm{wing}} < D_{\mathrm{core}}$) arise from continuous cocoon absorption, radial Case-C funnel excitation, or Doppler-selective $n=2$ core conversion.

Recent multi-line observations, radiative-transfer models, and population analyses sharpen both sides of this problem. In individual LRDs, joint $\mathrm{H}\alpha$, $\mathrm{H}\beta$, and $\mathrm{Pa}\beta$ spectroscopy at $z=2.26$ has tested simple electron-scattering models \citep{Brazzini2025}. In strongly lensed A2744-QSO1 at $z=7.04$, separating a steep-decrement intermediate $\mathrm{H}\alpha$ component reconciles broad $\mathrm{H}\beta$ and $\mathrm{H}\alpha$ widths, though Balmer widths alone remain consistent with either virial motion or scattering absent lens-dynamical mass constraints \citep{Zou2026}. Monte Carlo radiative-transfer calculations have also explored coupled resonance, Raman, and Thomson scattering across hydrogen series \citep{Chang2026}. At the population level, clean JWST/NIRSpec grating samples follow a tight broad-$\mathrm{H}\alpha$ width--luminosity relation alongside an order-of-magnitude spread in rest-frame equivalent width \citep[][hereafter Paper~I]{Wang2026a}. The intrinsic conditional width scatter is $\rThree{\IntSigmaWcondDex}\;\mathrm{dex}$ across our $\NcleanJWST$ sources ($0.054\;\mathrm{dex}$ for the $29$ LRDs in Paper~I), less than half that of local AGN. Meanwhile, native-pixel velocity moments and same-grating $\mathrm{H}\alpha/\mathrm{H}\beta$ spectra show that $D(|v|) = F_{\mathrm{H}\alpha}/F_{\mathrm{H}\beta}$ declines outward from core to wings in high-S/N individual targets such as RUBIES-EGS-55604, whereas lower-S/N dual-line stacks remain noisy \citep[][hereafter Paper~II]{Wang2026b}. Heteroscedastic wing noise and local continuum subtraction therefore require forward-propagating physical models through instrumental resolution, pixel footprints, and empirical noise rather than inverting noisy wing moments.

Here we address three questions across these competing scenarios. First, which dense-hydrogen scattering configurations remain self-consistent under three-dimensional core escape, vector Stokes polarization, multilevel $n=2$ trapping, and pure-hydrogen continuum opacity (Sections~\ref{sec:models}--\ref{sec:micro})? Second, which parameter regimes survive joint confrontation with JWST/NIRSpec population width--equivalent-width covariance, finite-window profile kurtosis, and velocity-resolved Balmer wings (Section~\ref{sec:jwst})? Third, how do near-infrared $\mathrm{Pa}\alpha$ and $\mathrm{Pa}\beta$ widths and fluxes separate the surviving optical regimes in JWST NIRSpec and MIRI observations, and how sensitive are those predictions to outer-weighted virial emission, cool $\mathrm{H}^-$ opacity, and repeated screen resonance (Section~\ref{sec:paschen})? Section~\ref{sec:discussion} synthesizes the surviving regimes, their physical boundary conditions, and their consequences for LRD black hole masses, while Appendices~\ref{app:math_proofs}--\ref{app:stats_sensitivity} collect transport proofs, numerical benchmarks, and statistical sensitivity tests. Throughout, we adopt the flat Planck18 cosmology with $H_0 = 67.66\;\mathrm{km\,s^{-1}\,Mpc^{-1}}$ and cold-matter plus baryon density $\Omega_{\mathrm{m},0} = 0.30966$ \citep{Planck2020}.

\section{Competing Physical Models and Forward Operators}
\label{sec:models}

\subsection{Three Physical Configurations for Chromatic Balmer Wings}
\label{subsec:physical_overview}

Broad Balmer wings with outwardly declining decrements ($D_{\mathrm{wing}} < D_{\mathrm{core}}$, where $D \equiv F_{\mathrm{H}\alpha}/F_{\mathrm{H}\beta}$) can be generated by three distinct physical configurations (Table~\ref{tab:models}). Tracing how each configuration sorts photons by path length, emission radius, or atomic transition explains both their overlap in optical Balmer spectra and their divergence in the Paschen series.

\begin{deluxetable*}{l>{\raggedright\arraybackslash}p{2.6cm}c>{\raggedright\arraybackslash}p{3.2cm}>{\raggedright\arraybackslash}p{4.3cm}>{\raggedright\arraybackslash}p{3.4cm}}
\tabletypesize{\scriptsize}
\setlength{\tabcolsep}{3.0pt}
\tablecaption{Competing Physical Model Families, Varied Parameters, and Prior Domains\label{tab:models}}
\tablewidth{0pt}
\tablehead{
\colhead{Family} & \colhead{Configuration} & \colhead{$k$} & \colhead{Primary Varied Parameters} & \colhead{Prior Domain \& Auxiliary Inputs\tablenotemark{a}} & \colhead{Broadening \& Chromatic Mechanism}
}
\startdata
$\mathcal{S}$ & Pure-H Thomson cocoon & 5 & $\tau_{\mathrm{es}}, T_e, \sigma_0,$ & $\tau_{\mathrm{es}} \in [0.4, 5.0]$, $T_e \in [5000, 30000]\;\mathrm{K}$, & Thermal $e^-$ scattering with finite-domain \\
(LTE / ff) & (3D sphere; $\mathrm{H\,\textsc{i}} + \mathrm{H}^-$) & $(+1)$\tablenotemark{b} & $\varepsilon_{\mathrm{cont},\mathrm{H}\beta}, D_{0,\mathrm{src}}$ & $\sigma_0 \in [100, 350]\;\mathrm{km\,s^{-1}}$, $\varepsilon_{\mathrm{cont},\mathrm{H}\beta} \in [0, 0.30]$, $D_{0,\mathrm{src}} \in [2.86, 25]$; auxiliary $x_{\mathrm{H}^-} \in [0, 0.85]$ & continuous-opacity path pruning $w_\ell(N)=(1+\varepsilon_\ell)^{-N}p_0(N;(1+\varepsilon_\ell)T)$ \\
\hline
$\mathcal{V}$ & High-inclination radially & 6 & $v_{\mathrm{K,in}}, i_{\min}, R_{\mathrm{out}}/R_{\mathrm{in}},$ & $v_{\mathrm{K,in}} \in [2200, 4000]\;\mathrm{km\,s^{-1}}$, $i_{\min} \in [45^\circ, 72^\circ]$, & Keplerian + macro-turbulent motion \\
(Funnel) & stratified virial BLR & & $\gamma_{\mathrm{H}\beta}-\gamma_{\mathrm{H}\alpha}, \beta_{\mathrm{turb}}, D_{\mathrm{outer}}$ & $R_{\mathrm{out}}/R_{\mathrm{in}} \in [8, 80]$, $\gamma_{\mathrm{H}\beta} \in [1.5, 2.8]$, $\gamma_{\mathrm{H}\alpha} \in [1.3, 2.5]$, $\beta_{\mathrm{turb}} \in [0.10, 0.45]$, $D_{\mathrm{outer}} \in [6, 25]$; fixed $D_{\mathrm{inner}}=3.4$ & $\sigma_{\mathrm{loc}}^2=\sigma_{\mathrm{th}}^2+(\beta_{\mathrm{turb}}v_{\mathrm{K}})^2$ with radial Case-C decrement $D(r)$ \\
\hline
$\mathcal{SV}$ & Inner $e^-$ core + detached & 5 & $\tau_{\mathrm{es}}, T_e, \sigma_{\mathrm{gas}},$ & $\tau_{\mathrm{es}} \in [0.4, 4.5]$, $T_e \in [6000, 25000]\;\mathrm{K}$, & Inner Thomson wings followed by \\
(Hybrid) & $n=2$ cascade screen & & $\tau_{\mathrm{H}\beta,0}, \epsilon_{\mathrm{th},4}$ & $\sigma_{\mathrm{gas}} \in [120, 420]\;\mathrm{km\,s^{-1}}$, $\tau_{\mathrm{H}\beta,0} \in [0.5, 25]$, $\epsilon_{\mathrm{th},4} \in [0.01, 0.25]$; auxiliary $D_{0,\mathrm{src}} \in [2.86, 8]$ & Doppler-selective $n=2$ core conversion ($\tau_{\mathrm{H}\alpha,0}=\VsevenTauHaOverHbThreeDec\,\tau_{\mathrm{H}\beta,0}$, $4\to 3\to 2$) \\
\enddata
\tablenotetext{a}{Core parameter bounds follow the baseline configuration (\texttt{frozen\_rules\_p3.json}) archived with the reproduction package, with $v_{\mathrm{K,in}} \in [2200, 4000]\;\mathrm{km\,s^{-1}}$ marking the hard clip bounds enforced in our forward virial sampler ($\mathcal{V}^\ast$ draws $\mathcal{N}(3100,180^2)\;\mathrm{km\,s^{-1}}$ with $0/300$ clipped, spanning $\VsevenVirialVkMin\text{--}\VsevenVirialVkMax\;\mathrm{km\,s^{-1}}$). Auxiliary inputs denote opacity-composition ($x_{\mathrm{H}^-} \equiv \kappa_{\mathrm{H}^-}(\mathrm{H}\beta)/\kappa_{\mathrm{tot}}(\mathrm{H}\beta)$) or intrinsic line-ratio priors marginalized or scanned in sensitivity tests. In Section~\ref{sec:paschen}, all four conditional forecast ensembles across the three families adopt auxiliary near-infrared priors not constrained by optical Balmer fits: $L_{\mathrm{Pa}\alpha,0}/L_{\mathrm{H}\beta,0} \in [0.336, 0.75]$ ($L_{\mathrm{Pa}\beta,0}/L_{\mathrm{Pa}\alpha,0} = 0.485$) and, for $\mathcal{V}^\ast$, Paschen radial-emissivity offsets $\gamma_{\mathrm{Pa}\alpha}-\gamma_{\mathrm{H}\alpha}\in[0.02,0.40]$ and $\gamma_{\mathrm{Pa}\beta}-\gamma_{\mathrm{Pa}\alpha}\in[0,0.15]$ (scanned in Section~\ref{subsec:paschen_sensitivity}), with funnel-rim inclination $\cos i \sim \mathrm{Unif}(0,\cos i_{\min})$ at $i_{\min}=62^\circ$.}
\tablenotetext{b}{The partial-covering extension $\mathcal{S}_{\mathrm{cov}}$ adds an independent continuum dilution parameter $\log_{10} f_{\mathrm{cov}}$ ($k=6$) orthogonal to line width ($\partial w/\partial\ln f_{\mathrm{cov}} = 0$).}
\end{deluxetable*}

In a \textit{pure-hydrogen thermal electron-scattering cocoon} (Family~$\mathcal{S}$; \citealt{Chugai2001,Roth2018,Rusakov2026}), recombination lines begin as a narrow core ($\sigma_0 \sim 100\text{--}350\;\mathrm{km\,s^{-1}}$) and broaden through $N$ scatterings off free electrons at $T_e \sim 10^4\;\mathrm{K}$, with single-scatter rms velocity shift $\Delta v_{\mathrm{1sc}} = (2k_{\mathrm{B}}T_e/m_e)^{1/2} \simeq 550\,(T_e/10^4\;\mathrm{K})^{1/2}\;\mathrm{km\,s^{-1}}$. Free electrons coexist with bound-free and free-free continuous opacity from excited $\mathrm{H\,\textsc{i}}$ ($n \ge 3$) and negative hydrogen ions ($\mathrm{H}^-$). In ionized hydrogen ($T_e \gtrsim 7500\;\mathrm{K}$), continuous opacity rises toward longer wavelengths from $\mathrm{H}\beta$ to $\mathrm{H}\alpha$ and into the Paschen series, so high-order wing photons suffer stronger path-integrated attenuation at longer wavelengths. This path pruning flattens the outer Balmer decrement ($D_{\mathrm{wing}} < D_{\mathrm{core}}$) while narrowing $\mathrm{H}\alpha$, $\mathrm{Pa}\beta$, and $\mathrm{Pa}\alpha$ relative to $\mathrm{H}\beta$.

In a \textit{radially stratified virial funnel} (Family~$\mathcal{V}$; \citealt{Madau2026,MadauWings2026}), electron scattering is negligible and line photons escape optically thin ($f_{\mathrm{esc},\ell} = 1$) from an axisymmetric BLR spanning $R_{\mathrm{in}} \le r \le R_{\mathrm{out}}$ viewed at high inclination $i$. Inner gas near $R_{\mathrm{in}}$ produces high-velocity wings with moderate decrements ($D_{\mathrm{inner}} \simeq 3\text{--}6$), while outer gas contributes slower core emission with steep Case-C decrements ($D_{\mathrm{outer}} \simeq 8\text{--}25$). Under radial stratification where higher-excitation lines ($\mathrm{H}\beta$, $\mathrm{Pa}\beta$, $\mathrm{Pa}\alpha$) weight smaller radii than $\mathrm{H}\alpha$, both $\mathrm{H}\beta$ and the Paschen lines emerge broader than $\mathrm{H}\alpha$ with unattenuated near-infrared fluxes.

In a \textit{hybrid scattering-plus-cascade model} (Family~$\mathcal{SV}$; \citealt{Inayoshi2025,Chang2026}), an inner electron-scattered line traverses a detached outer layer of excited $n=2$ neutral hydrogen with line-center $\mathrm{H}\beta$ optical depth $\tau_{\mathrm{H}\beta,0} \sim 1\text{--}25$. Inside the narrow atomic Doppler core ($\sigma_{\mathrm{gas}} \sim 150\text{--}400\;\mathrm{km\,s^{-1}}$), absorbed $\mathrm{H}\beta$ ($2\to 4$) photons branch radiatively into $\mathrm{Pa}\alpha$ ($4\to 3$) followed by $\mathrm{H}\alpha$ ($3\to 2$) with $\ell$-mixed statistical branching probability $B_{4\to 3} = A_{43}/(A_{42}+A_{43}) = \VsevenNistBrLmixed$ \citep{Kramida2024}, while high-velocity scattered wings ($|v| \gg \sigma_{\mathrm{gas}}$) pass through unimpeded. Core conversion steepens $D_{\mathrm{core}}$ relative to $D_{\mathrm{wing}}$ and adds narrow-core $\mathrm{Pa}\alpha$ and $\mathrm{H}\alpha$ photons in $1:1$ photon stoichiometry.

\subsection{Finite-Domain Transport for Scattering Cocoons}
\label{subsec:functional}

Scattering cocoons at $\tau_{\mathrm{es}} \sim 1\text{--}4$ lie between the optically thin and diffusive limits, where infinite-medium approximations distort escape weights and wing slopes. Consider a bounded three-dimensional cloud $\Omega \subset \mathbb{R}^3$ with free-electron opacity $\chi_{\mathrm{es}}(\bm{x}) \ge 0$ and spatially proportional continuous absorption $\chi_{\mathrm{c},\ell}(\bm{x}) = \varepsilon_\ell\,\chi_{\mathrm{es}}(\bm{x})$, where $\varepsilon_\ell \equiv \kappa_{\mathrm{cont}}(\lambda_\ell)/\kappa_{\mathrm{es}} \ge 0$ is uniform across the scattering zone. Let $p_0(N; T)$ be the probability that a photon emitted in the pure-Thomson cloud ($\varepsilon_\ell = 0$) of characteristic optical depth $T \equiv \tau_{\mathrm{es}}$ escapes after $N \in \{0,1,2,\dots\}$ scatterings ($\sum_{N=0}^\infty p_0(N;T)=1$).

Adding continuous absorption $\varepsilon_\ell > 0$ multiplies every free-flight segment of Thomson length $\Delta\tau_{\mathrm{es}}$ by $\exp(-\varepsilon_\ell\Delta\tau_{\mathrm{es}})$, rescaling total extinction by $(1+\varepsilon_\ell)$ and introducing a single-scattering albedo $(1+\varepsilon_\ell)^{-1}$ at each vertex. A path-space Radon--Nikodym (Girsanov) measure change on the radiative-transfer Neumann series (Appendix~\ref{app:math_proofs}, Theorem~\ref{thm:girsanov}) gives the unnormalized escape-order weight in any bounded 3D domain $\Omega$:
\begin{equation}
w_\ell(N; T, \varepsilon_\ell) = (1 + \varepsilon_\ell)^{-N}\,p_0\!\bigl(N;\,(1 + \varepsilon_\ell)T\bigr),
\label{eq:girsanov_weights}
\end{equation}
with total escape fraction
\begin{equation}
f_{\mathrm{esc},\ell}(T, \varepsilon_\ell) = \sum_{N=0}^{\infty} w_\ell(N; T, \varepsilon_\ell).
\label{eq:fesc_sum}
\end{equation}
Equation~\eqref{eq:girsanov_weights} differs from the infinite-medium ansatz $(1+\varepsilon_\ell)^{-(N+1)}p_0(N;T)$ through the boundary optical-depth dilation $T \mapsto (1+\varepsilon_\ell)T$ inside $p_0$. The reduction holds whenever $\chi_{\mathrm{c},\ell}/\chi_{\mathrm{es}}$ is spatially constant; Section~\ref{subsec:multilevel} relaxes spatial proportionality to solve stratified slabs where resonant $n=2$ line opacity competes locally with Thomson scattering.

Along an escaping $N$-bounce trajectory with scattering angles $\{\chi_j\}_{j=1}^N$, an initially Gaussian core of dispersion $\sigma_0$ accumulates line-of-sight velocity variance $\sigma_0^2 + \Theta_N\Delta v_{\mathrm{1sc}}^2$, where $\Theta_N \equiv \sum_{j=1}^N (1-\cos\chi_j)$ is the angular action \citep{Rybicki1979,Chugai2001}. In our spherical forward engine ($\mathcal{S}$ and the inner core of $\mathcal{SV}$), we evaluate $p_0(N;(1+\varepsilon_\ell)T)$ by Gauss--Legendre quadrature of the isotropic radial Peierls kernel and replace $\Theta_N$ inside each order's Gaussian kernel by its conditional mean $N\,\bar{c}_N((1+\varepsilon_\ell)T) \equiv \mathbb{E}_0[\Theta_N \mid N;\,(1+\varepsilon_\ell)T]$:
\begin{equation}
\begin{aligned}
\Phi_\ell(v) &= \sum_{N=0}^{N_{\max}} w_\ell(N; T, \varepsilon_\ell)\\
&\quad \times \mathcal{G}\!\left(v;\,\sqrt{\sigma_0^2 + N\,\bar{c}_N\bigl((1+\varepsilon_\ell)T\bigr)\Delta v_{\mathrm{1sc}}^2}\right).
\end{aligned}
\label{eq:sphere_profile}
\end{equation}
Here $\varepsilon_\ell = \varepsilon_{\mathrm{cont},\mathrm{H}\beta}\,\eta_{\ell,\mathrm{H}\beta}(T_e, x_{\mathrm{H}^-})$ uses the pure-hydrogen opacity ratios of Section~\ref{subsec:quantum_opacity}, where $x_{\mathrm{H}^-} \equiv \kappa_{\mathrm{H}^-}(\mathrm{H}\beta)/\kappa_{\mathrm{tot}}(\mathrm{H}\beta)$ is the $\mathrm{H}^-$ share of continuous opacity at $\mathrm{H}\beta$ (tapered smoothly to zero across $T_e = 10^4\text{--}1.2\times 10^4\;\mathrm{K}$ by thermal dissociation). The unit-area Gaussian $\mathcal{G}(v;\sigma)$ is integrated over $20\;\mathrm{km\,s^{-1}}$ bins on $[-8000,+8000]\;\mathrm{km\,s^{-1}}$ with Sheppard's $-\Delta v^2/12$ variance correction. Baseline source luminosities relative to $\mathrm{H}\beta$ are $(1, D_{0,\mathrm{src}}, 0.163, 0.336)$ across $(\mathrm{H}\beta, \mathrm{H}\alpha, \mathrm{Pa}\beta, \mathrm{Pa}\alpha)$ for Case~B recombination, with $L_{\mathrm{Pa}\alpha,0}/L_{\mathrm{H}\beta,0}$ varied across $[0.336, 0.75]$ in Section~\ref{sec:paschen}.

Equation~\eqref{eq:sphere_profile} defines an \textit{order-conditioned mean-action Gaussian closure} of the escaping profile. Replacing $\Theta_N$ by its conditional mean preserves the exact second moment $\langle v^2 \rangle$ at every order while omitting within-order fourth-moment variance $3\Delta v_{\mathrm{1sc}}^4\mathrm{Var}(\Theta_N \mid N,\mathrm{escape})$; for single dipole scattering of a narrow core, the exact kurtosis is $4.2$ versus $3.0$ for a Gaussian. Across our representative state and three extreme cocoon corners (Appendix~\ref{app:stpinf_slab}), full 3D dipole Thomson Monte Carlo simulations retaining trajectory-by-trajectory $\Theta_N$ confirm that this closure reproduces RMS widths within $\VsevenMcHighRelRmsPct\%\text{--}\VsevenMcAbsRelRmsPct\%$, finite-window dispersions within $\ExtClosureRelSigFourFivePct\%\text{--}\ExtClosureRelSigTwoFivePct\%$, and all five Balmer-wing decrement bins within $\VsevenMcHighMaxDPct\%\text{--}\VsevenMcAbsMaxDPct\%$. Full dipole transport steepens the optical-depth width slope at all four corners ($\partial\log\mathrm{FWHM}_{\mathrm{sg}}/\partial\log\tau_{\mathrm{es}} = \ExtMcAllMinDwMc\text{--}\ExtMcAllMaxDwMc$ vs.\ $\ExtMcAbsDwCl\text{--}\ExtMcLowDwCl$), leaving the Section~\ref{subsec:m1_cone} pure-$\tau_{\mathrm{es}}$ ($\le \ExtMcAllMinPureTauMc\text{--}\ExtMcAllMaxPureTauMc\;\mathrm{dex}$) and joint $(w,q)$ optical-depth regulation intact.

\subsection{Stratified Virial Kinematics and Detached Cascade Operators}
\label{subsec:virial_cascade_ops}

Whereas Family~$\mathcal{S}$ sorts photons by scattering order, Families~$\mathcal{V}$ and $\mathcal{SV}$ shape line profiles through spatial kinematics or selective core conversion on the same $20\;\mathrm{km\,s^{-1}}$ velocity grid. For the radially stratified virial funnel ($\mathcal{V}$), optically thin emission over dimensionless radii $\tilde{r} \equiv r/R_{\mathrm{in}} \in [1, R_{\mathrm{out}}/R_{\mathrm{in}}]$ at inclination $i$ integrates over Keplerian speed $v_{\mathrm{K}}(\tilde{r}) = v_{\mathrm{K,in}}\tilde{r}^{-1/2}$ and local dispersion $\sigma_{\mathrm{loc}}(\tilde{r}) = [\sigma_{\mathrm{th}}^2 + (\beta_{\mathrm{turb}}v_{\mathrm{K}}(\tilde{r}))^2]^{1/2}$ ($\sigma_{\mathrm{th}} = 25\;\mathrm{km\,s^{-1}}$):
\begin{equation}
\begin{aligned}
\Phi_\ell(v) &= \int_1^{R_{\mathrm{out}}/R_{\mathrm{in}}} W_\ell(\tilde{r})\,d\ln\tilde{r}\\
&\quad \times \int_0^\pi \frac{d\phi}{\pi}\,\mathcal{G}\!\bigl(v - v_{\mathrm{K}}(\tilde{r})\sin i\cos\phi;\,\sigma_{\mathrm{loc}}(\tilde{r})\bigr).
\end{aligned}
\label{eq:virial_profile}
\end{equation}
Here $\gamma_\ell$ denotes the two-dimensional disk/annular surface-emissivity index, $S_\ell(\tilde{r}) \propto \tilde{r}^{-\gamma_\ell}$ integrated over annular area $2\pi r\,dr = 2\pi r^2\,d\ln r$, yielding radial weight $W_\ell(\tilde{r}) \propto \tilde{r}^{2-\gamma_\ell}$ (equivalently a three-dimensional volume emissivity $j_\ell(r) \propto r^{-(\gamma_\ell+1)}$ in a constant-opening-angle funnel $H/r = \mathrm{const}$). Each transition's second moment scales directly with this weight as $\sigma_\ell^2 = \sigma_{\mathrm{th}}^2 + v_{\mathrm{K,in}}^2(\beta_{\mathrm{turb}}^2 + \frac{1}{2}\sin^2 i)\langle \tilde{r}^{-1}\rangle_{W_\ell}$. To avoid radial double-weighting in Balmer lines, $\mathrm{H}\alpha$ is coupled to $\mathrm{H}\beta$ via $W_{\mathrm{H}\alpha}(\tilde{r}) = D(\tilde{r})\,W_{\mathrm{H}\beta}(\tilde{r})$ with $D(\tilde{r}) = D_{\mathrm{inner}} + (D_{\mathrm{outer}} - D_{\mathrm{inner}})[\ln\tilde{r}/\ln(R_{\mathrm{out}}/R_{\mathrm{in}})]^{1.2}$, cross-checked against a pure power-law ratio $D(\tilde{r}) = D_{\mathrm{inner}}\tilde{r}^{\gamma_{\mathrm{H}\beta}-\gamma_{\mathrm{H}\alpha}}$. In this non-power-law baseline, $\gamma_{\mathrm{H}\alpha}$ serves as the reference index setting $\gamma_{\mathrm{H}\beta}$ and $\gamma_{\mathrm{Pa}\alpha}$, while the local effective $\mathrm{H}\alpha$ surface-emissivity slope is $\gamma_{\mathrm{H}\alpha,\mathrm{eff}}(\tilde{r}) = \gamma_{\mathrm{H}\beta} - d\ln D/d\ln\tilde{r}$ (reducing identically to $\gamma_{\mathrm{H}\alpha}$ in the power-law check). Optical $\mathrm{H}\alpha/\mathrm{H}\beta$ observations constrain $W_{\mathrm{H}\beta}$ relative to $W_{\mathrm{H}\alpha}$ without measuring $W_{\mathrm{Pa}\alpha}$ directly. Motivated by the shared $n=4$ upper level of $\mathrm{H}\beta$ and $\mathrm{Pa}\alpha$ ($n=5$ for $\mathrm{Pa}\beta$) alongside outer-BLR Case-C $\mathrm{H}\alpha$ enhancement, our baseline virial ensemble adopts $\gamma_{\mathrm{H}\beta} > \gamma_{\mathrm{H}\alpha}$ and $\gamma_{\mathrm{Pa}\beta} \ge \gamma_{\mathrm{Pa}\alpha} > \gamma_{\mathrm{H}\alpha}$ ($\gamma_{\mathrm{H}\beta} > \gamma_{\mathrm{Pa}\alpha}$ in $\VsevenVirialHbGtPaaPct\%$ and $\gamma_{\mathrm{H}\beta} > \gamma_{\mathrm{Pa}\beta}$ in $\VsevenVirialHbGtPabPct\%$ of draws). Because local AGN sometimes exhibit Paschen lines equal to or narrower than Balmer lines \citep{Landt2008}, Section~\ref{subsec:paschen_sensitivity} evaluates how the virial forecast shifts when $W_{\mathrm{Pa}\alpha} = W_{\mathrm{H}\beta}$, $W_{\mathrm{Pa}\alpha} = W_{\mathrm{H}\alpha}$, or Paschen emission weights larger radii.

For the detached hybrid screen ($\mathcal{SV}$), an inner pure-Thomson spectrum ($\varepsilon_{\mathrm{cont}} = 0$ in Equation~\ref{eq:sphere_profile}, photon-number profile $n_{\ell,\mathrm{in}}(v) = L_{\ell,\mathrm{in}}(v)/E_\ell$) traverses an outer $n=2$ layer with Doppler absorption probability $\eta_{\mathrm{abs},\ell}(v) = 1 - \exp[-\tau_{\ell,0}e^{-v^2/(2\sigma_{\mathrm{gas}}^2)}]$ and oscillator-locked optical depths $\tau_{\mathrm{H}\alpha,0} = \VsevenTauHaOverHbThreeDec\,\tau_{\mathrm{H}\beta,0}$ and $\tau_{\mathrm{H}\gamma,0} = 0.334\,\tau_{\mathrm{H}\beta,0}$. Including $4\to 3\to 2$ and $\mathrm{H}\gamma$-fed $5\to\{4,3,2\}$ radiative branching with collisional destruction $\epsilon_{\mathrm{th},n}$ ($\epsilon_{\mathrm{th},3} = 0.01$), our single-interaction effective screen operator conserves Rydberg photon energy:
\begin{equation}
\begin{aligned}
n_{\mathrm{H}\beta,\mathrm{out}}(v) &= \bigl[1 - \eta_{\mathrm{abs},\mathrm{H}\beta}(v)\bigr]n_{\mathrm{H}\beta,\mathrm{in}}(v) \\
&\quad + (1-\epsilon_{\mathrm{th},4})(1 - B_{4\to 3})\,\mathcal{N}_4\,\mathcal{G}(v;\sigma_{\mathrm{gas}}), \\
n_{\mathrm{Pa}\alpha,\mathrm{out}}(v) &= n_{\mathrm{Pa}\alpha,\mathrm{in}}(v) + \mathcal{N}_{4\to 3}\,\mathcal{G}(v;\sigma_{\mathrm{gas}}), \\
n_{\mathrm{H}\alpha,\mathrm{out}}(v) &= \bigl[1 - \eta_{\mathrm{abs},\mathrm{H}\alpha}(v)\bigr]n_{\mathrm{H}\alpha,\mathrm{in}}(v) \\
&\quad + (1-\epsilon_{\mathrm{th},3})\,\mathcal{N}_3\,\mathcal{G}(v;\sigma_{\mathrm{gas}}),
\end{aligned}
\label{eq:cascade_screen}
\end{equation}
where $\mathcal{N}_4 = N_{\mathrm{abs},\mathrm{H}\beta} + \mathcal{N}_{5\to 4}$, $\mathcal{N}_{4\to 3} = (1-\epsilon_{\mathrm{th},4})B_{4\to 3}\mathcal{N}_4$, and $\mathcal{N}_3 = N_{\mathrm{abs},\mathrm{H}\alpha} + \mathcal{N}_{4\to 3} + \mathcal{N}_{5\to 3}$. Equation~\eqref{eq:cascade_screen} treats one absorption--re-emission pass through the detached screen; when $\tau_{\mathrm{H}\beta,0} \gg 1$ ($\tau_{\mathrm{H}\alpha,0} \gg 10$), repeated resonant scatterings inside a static neutral screen further convert $\mathrm{H}\beta$ and resonantly broaden the $\mathrm{H}\alpha$ core \citep{Chang2026}. We evaluate this full repeated-resonance transfer directly via a 1D $E_3$ neutral slab in Section~\ref{subsec:paschen_sensitivity}.

\section{Geometric Core Survival and Polarization--Width Constraints}
\label{sec:geometry}

A natural question for scattering cocoons is whether clumpy, flattened, or partially occluded clouds can hide the unscattered narrow core ($N=0$) while maintaining LRD line widths ($\mathrm{FWHM} \simeq 1500\text{--}3500\;\mathrm{km\,s^{-1}}$) and low linear polarization. We examine this first through $4\pi$-averaged escape bounds and then through 3D vector Stokes $(I,Q,U)$ transport in two representative occluded cavities.

\subsection{Narrow-Core Survival and Spherical Order Dispersion}
\label{subsec:core_superpoisson}

Consider a bounded 3D cloud $\Omega$ of finite maximum chord optical depth $\tau_{\max} < \infty$ illuminated by an isotropic source. Along a ray $\hat{\bm{\omega}}$ from emission point $\bm{x}_0$, the unscattered escape probability is $\exp[-\tau(\bm{x}_0,\hat{\bm{\omega}})]$. By Jensen's inequality on the convex exponential, the $4\pi$-averaged unscattered core fraction satisfies
\begin{equation}
\begin{aligned}
p_0(0) &= \left\langle \exp\bigl[-\tau(\bm{x}_0,\hat{\bm{\omega}})\bigr] \right\rangle_{\bm{x}_0,\hat{\bm{\omega}}} \\
&\ge \exp\bigl(-\langle\tau\rangle_{\bm{x}_0,\hat{\bm{\omega}}}\bigr) \ge e^{-\tau_{\max}} > 0,
\end{aligned}
\label{eq:jensen_core}
\end{equation}
with equality on the left only when every ray traverses the same optical depth. At fixed source-weighted mean optical depth $\langle\tau\rangle$, clumping or porous channels increase the $4\pi$-averaged narrow-core leakage relative to a uniform spherical shell. Because Equation~\eqref{eq:jensen_core} governs the $4\pi$ solid-angle average, individual obscured sightlines can still suppress direct escape, and resolving a surviving core along a given view further depends on spectral resolution and signal-to-noise ratio.

\begin{figure*}[t!]
\centering
\includegraphics[width=\textwidth]{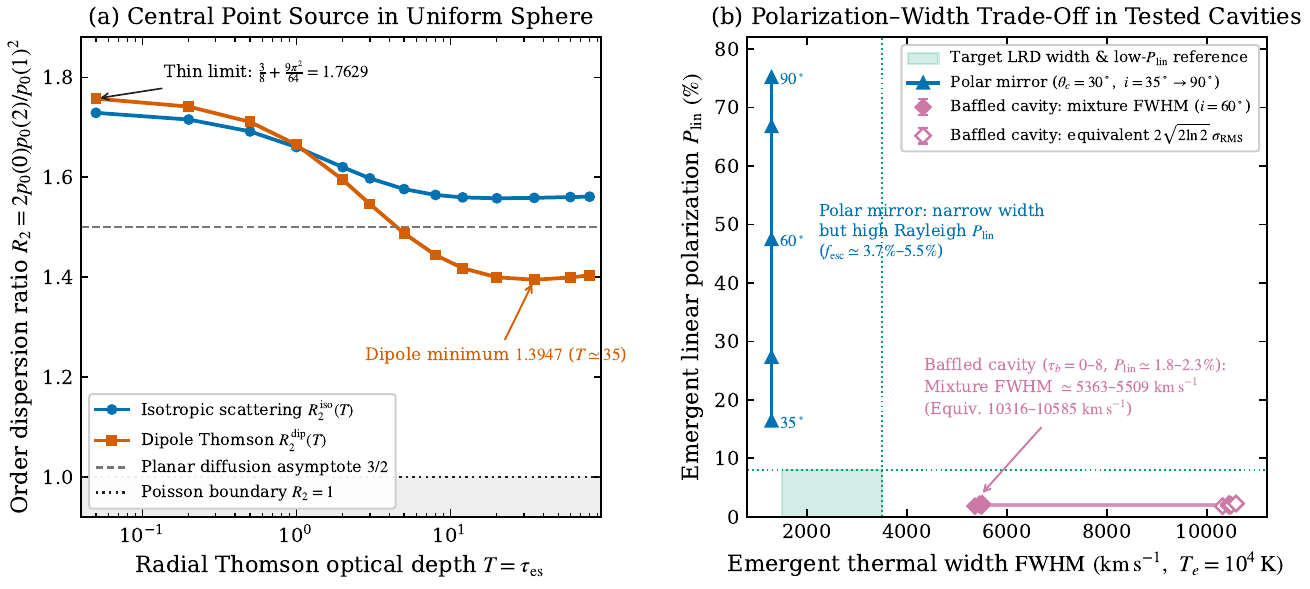}
\caption{Three-dimensional scattering-order dispersion and the polarization--width trade-off in tested occluded cavities. \textbf{(a)} Escape-order ratio $R_2(T) = 2p_0(0)p_0(2)/p_0(1)^2$ for an unpolarized central point source in a uniform sphere of radial Thomson depth $T = \tau_{\mathrm{es}}$, shown for isotropic scattering ($R_2^{\mathrm{iso}}$, blue circles; thin limit $\frac{1}{2}+\frac{\pi^2}{8} = \RtwoIsoThinExact$, minimum $\RtwoIsoMinNum$) and dipole Thomson scattering ($R_2^{\mathrm{dip}}$, orange squares; thin limit $\frac{3}{8}+\frac{9\pi^2}{64} = \RtwoDipThinExact$, minimum $\RtwoDipMinNum$ near $T \simeq 35$). Both remain above the Poisson boundary $R_2 = 1$ (dotted). \textbf{(b)} Emergent linear polarization $P_{\mathrm{lin}}$ vs.\ thermal electron-scattering width at $T_e = 10^4\;\mathrm{K}$ for two off-axis occluded geometries: an equatorial-obscured polar biconical mirror ($\theta_{\mathrm{c}} = 30^\circ$, $\tau_{\mathrm{mirror}} = 0.4$, $i = 35^\circ \to 90^\circ$; blue triangles) and an optically thick baffled integrating cavity ($r_{\mathrm{in}} = 20$, $R = 28$, $\theta_{\mathrm{hole}} = 30^\circ$, baffle $\tau_{\mathrm{b}} \in [0, 8]$ at $i = 60^\circ$; purple diamonds, showing both mixture FWHM and Gaussian-equivalent $2\sqrt{2\ln 2}\,\sigma_{\mathrm{RMS}}$). The green shaded region marks typical LRD line widths ($1500\text{--}3500\;\mathrm{km\,s^{-1}}$) and a low-polarization reference window ($P_{\mathrm{lin}} < 8\%$) for visual comparison.}
\label{fig:fig1}
\end{figure*}

Even for a central isotropic point source in a uniform sphere of radial optical depth $T = \tau_{\mathrm{es}} > 0$, which equalizes all first-flight chords, the escape-order distribution remains broader than Poisson. Defining the second-order dispersion ratio
\begin{equation}
R_2(T) \equiv \frac{2\,p_0(0;T)\,p_0(2;T)}{p_0(1;T)^2},
\label{eq:R2_def}
\end{equation}
where a Poisson law gives $R_2 = 1$ and planar diffusion gives $3/2$, Appendix~\ref{app:math_proofs} (Theorem~\ref{thm:sphere_thin}) proves the optically thin limits ($T \to 0^+$)
\begin{equation}
R_2^{\mathrm{iso}}(0^+) = \frac{1}{2} + \frac{\pi^2}{8} = \RtwoIsoThinExact,
\label{eq:R2_iso_thin}
\end{equation}
\begin{equation}
R_2^{\mathrm{dip}}(0^+) = \frac{3}{8} + \frac{9\pi^2}{64} = \RtwoDipThinExact,
\label{eq:R2_dip_thin}
\end{equation}
for isotropic and dipole Thomson scattering, together with a self-adjoint Hilbert-space resolvent on $L^2([0,T],dr)$ for the escape generating function $Z(q) = \sum_{N=0}^\infty p_0(N;T)q^N$. Evaluated by continuous 3D quadrature across $T \in [\AddSphereRtwoSweepTmin, \AddSphereRtwoSweepTmax]$ (Figure~\ref{fig:fig1}a, after benchmarking the thin limit at $T = 0.005$), $R_2^{\mathrm{iso}}(T)$ stays above $3/2$ (minimum $\RtwoIsoMinNum$), while $R_2^{\mathrm{dip}}(T)$ dips below $3/2$ for $T \gtrsim 5$ to a smooth minimum of $\RtwoDipMinNum$ near $T \simeq 35$, remaining super-Poisson ($R_2 > 1$) everywhere. Photons that scatter once near the center face nearly the same escape barrier $e^{-T}$ as direct photons, whereas a second scattering near the outer boundary opens short-chord escape paths that fatten the higher-order wing.

\subsection{Vector Stokes Trade-Off in Occluded Cavities}
\label{subsec:stokes_dilemma}

Because Equation~\eqref{eq:jensen_core} bounds the $4\pi$ average, an optically thick blocker along the direct line of sight can suppress the direct $N=0$ core for a specific viewing angle while letting scattered light detour around the obstruction, as in Seyfert~2 polar mirrors \citep{Antonucci1985}. However, Rayleigh--Thomson scattering links scattering multiplicity to linear polarization $P_{\mathrm{lin}} \equiv \sqrt{Q^2+U^2}/I$ \citep{Chandrasekhar1960}. Any off-axis polar cone of half-opening angle $\theta_{\mathrm{c}} < \arccos(1/\sqrt{3}) = 54.7^\circ$ has a nonzero quadrupole moment $\langle 1 - 3\mu^2 \rangle < 0$ and produces net polarization when viewed away from its symmetry axis.

We evaluate 3D vector Stokes $(I,Q,U)$ transport at $T_e = 10^4\;\mathrm{K}$ across two representative off-axis occluded geometries (Figure~\ref{fig:fig1}b; Appendix~\ref{app:stpinf_slab}). In an \textit{optically thin polar mirror}, an equatorial torus blocks the direct ray while a biconical polar cone ($\theta_{\mathrm{c}} = 30^\circ$, radial $\tau_{\mathrm{es}} = 0.4$) redirects light mainly via single scattering into inclinations $i \in [35^\circ, 90^\circ]$. Single scattering keeps the thermal width modest ($\mathrm{FWHM}_{\mathrm{eq}} = \rZero{\PolarMirrorWidthEqKms}\;\mathrm{km\,s^{-1}}$), but coherent high-angle scattering produces strong linear polarization rising from $P_{\mathrm{lin}} = \PolarMirPlinThirtyFivePct\%$ at $i = 35^\circ$ to $\PolarMirPlinSixtyPct\%$ at $i = 60^\circ$ and $\PolarMirPlinNinetyPct\%$ at $i = 90^\circ$.

In an \textit{optically thick baffled integrating cavity}, a spherical shell ($r_{\mathrm{in}} = 20$, $R = 28$ in Thomson units) with a polar exit port ($\theta_{\mathrm{hole}} = 30^\circ$) is shielded from the central source by an internal baffle of depth $\tau_{\mathrm{b}} \in \{0, 1.5, 2.6, 4.0, 8.0\}$ and viewed at $i = 60^\circ$. Tracking analog polarized paths through complete escape without order cutoff (maximum sampled order $\CavityFourMaxOrder\text{--}\CavityMidMaxOrder$), multiple internal reflections depolarize the emergent beam to $P_{\mathrm{lin}} = \ExtCavPlinZeroPct\%\text{--}\ExtCavPlinHighPct\%$ ($\ExtCavPlinOptPct\% \pm \ExtCavPlinOptSePct\%$ at $\tau_{\mathrm{b}} = 2.6$). Trapping photons inside the cavity, however, accumulates dozens of thermal deflections and broadens the non-Gaussian profile to a direct half-maximum width $\mathrm{FWHM}_{\mathrm{actual}} = \CavityZeroActualKms\text{--}\CavityHighActualKms\;\mathrm{km\,s^{-1}}$ (Gaussian-equivalent $2\sqrt{2\ln 2}\,\sigma_{\mathrm{RMS}} = \CavityZeroEquivKms\text{--}\CavityHighEquivKms\;\mathrm{km\,s^{-1}}$), well above the $1500\text{--}3500\;\mathrm{km\,s^{-1}}$ LRD window.

These two geometries illustrate the tension between low-order polar redirection (high polarization) and high-order cavity trapping (excessive thermal width) for off-axis views. They do not constitute a general geometric impossibility theorem: for instance, an optically thin axisymmetric scattering ring viewed pole-on behind a small axial blocker cancels $Q$ and $U$ by azimuthal symmetry while retaining a single-scatter width of $\simeq 1296\,(T_e/10^4\;\mathrm{K})^{1/2}\;\mathrm{km\,s^{-1}}$ ($\simeq 1830\;\mathrm{km\,s^{-1}}$ at $T_e = 2\times 10^4\;\mathrm{K}$). Direct polarimetric constraints on high-redshift LRDs remain limited, though continuum and broad-$\mathrm{H}\alpha$ polarization tests in local LRD analogs and funnel models are actively being developed \citep{MadauPol2026}.

\section{Microphysical Constraints on Dense-Hydrogen Line Formation}
\label{sec:micro}

Independent of global cloud shape, dense-hydrogen scattering models face two microphysical constraints: resonant $n=2$ line trapping when neutral hydrogen coexists with free electrons (Section~\ref{subsec:multilevel}), and the wavelength dependence of continuous $\mathrm{H\,\textsc{i}} + \mathrm{H}^-$ absorption across the Balmer and Paschen series (Section~\ref{subsec:quantum_opacity}).

\subsection{Operator Ordering and Co-Spatial \texorpdfstring{$\mathrm{H}\alpha$}{H-alpha} Trapping}
\label{subsec:multilevel}

In hybrid $\mathcal{SV}$ models, Balmer-core conversion ($2\to 4\to 3\to 2$) steepens $D_{\mathrm{core}}$ while leaving broad electron-scattered $\mathrm{H}\beta$ wings intact, naively yielding $\sigma_{\mathrm{H}\beta} > \sigma_{\mathrm{H}\alpha}$. The spatial ordering of scattering and conversion governs this outcome. If photons scatter off electrons first and pass through the narrow $n=2$ layer second, high-velocity wing photons bypass the narrow Doppler absorber; if conversion occurs first inside or behind the scattering zone, freshly created core photons are subsequently broadened back into the wings. Let $\mathcal{S}_v$ denote the photon-conserving electron-scattering matrix ($\bm{1}^{\mathsf{T}}\mathcal{S}_v = \bm{1}^{\mathsf{T}}$) and $\mathcal{C}_v = (\mathcal{I} - \mathcal{A}) + b\,\mathcal{R}\mathcal{A}$ the atomic absorption--re-emission operator, where $\mathcal{A} = \mathrm{diag}[\eta_{\mathrm{abs}}(v)]$ is Doppler absorption and $\mathcal{R} = \bm{\phi}_{\mathrm{gas}}\bm{1}^{\mathsf{T}}$ resets re-emitted photons to the narrow atomic core $\bm{\phi}_{\mathrm{gas}}$ ($\mathcal{R}\mathcal{S}_v = \mathcal{R}$).

\begin{figure*}[t!]
\centering
\includegraphics[width=\textwidth]{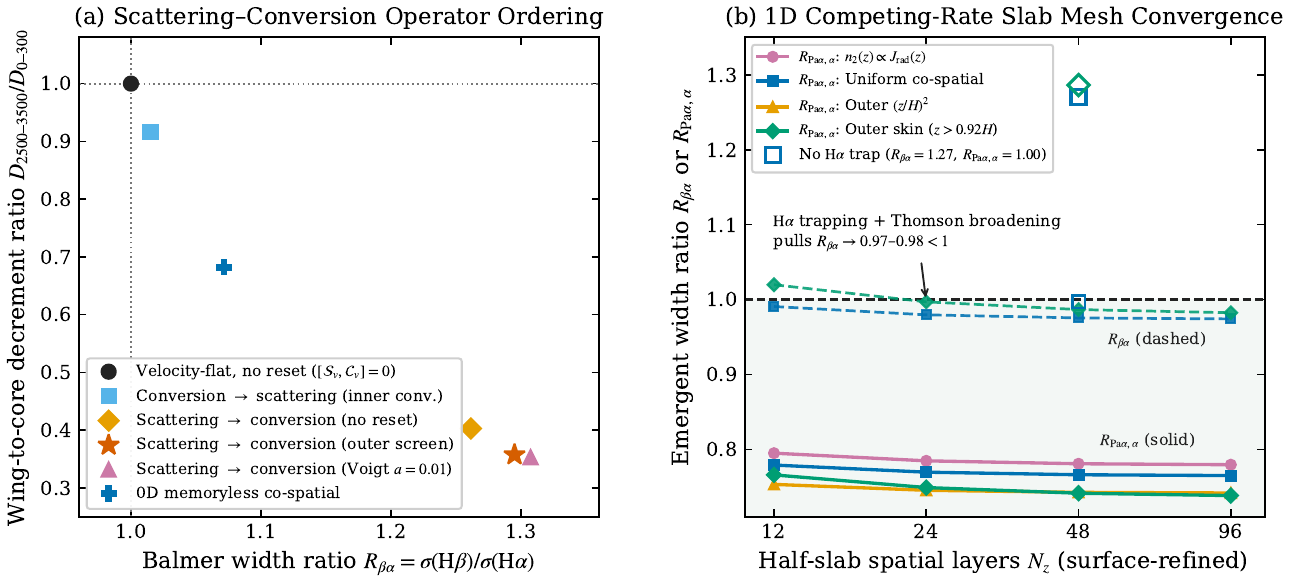}
\caption{Scattering--conversion operator ordering and competing-rate 1D slab convergence at fixed physical state ($\tau_{\mathrm{es,tot}} = 3.0$, $T_e = 10^4\;\mathrm{K}$, $\sigma_{\mathrm{gas}} = 220\;\mathrm{km\,s^{-1}}$, $\tau_{\mathrm{H}\beta,0} = 8.0$, $\tau_{\mathrm{H}\alpha,0} = 58.0$). \textbf{(a)} Controlled operator tests isolating Doppler selectivity $\mathcal{A}$, velocity reset $\mathcal{R}$, and spatial ordering in the plane of $R_{\beta\alpha} = \sigma(\mathrm{H}\beta)/\sigma(\mathrm{H}\alpha)$ and wing-to-core decrement ratio $D_{2500\text{--}3500}/D_{0\text{--}300}$. \textbf{(b)} Spatial mesh refinement ($N_z = 12, 24, 48, 96$ surface-clustered half-slab layers) for the frequency-dependent Milne--Schwarzschild $E_3$ slab across four $n_2(z)$ profiles (solid curves show $R_{\mathrm{Pa}\alpha,\alpha}$ for all four profiles; dashed curves show $R_{\beta\alpha}$ for the uniform and contiguous outer-skin slabs). Including resonant $\mathrm{H}\alpha$ trapping pulls $R_{\beta\alpha}$ below unity ($\SlabJradRba\text{--}\SlabDetachedRba$ across all four contiguous profiles; Table~\ref{tab:app_slab}), whereas disabling $\mathrm{H}\alpha$ trapping restores $R_{\beta\alpha} = \SlabNoHaResUnifRba\text{--}\SlabNoHaResDetachedRba > 1$ (open symbols at $N_z = 48$).}
\label{fig:fig2}
\end{figure*}

As proved in Appendix~\ref{app:math_proofs} (Theorem~\ref{thm:commutator}), the commutator between thermal scattering and core conversion reduces to two rank-one terms:
\begin{equation}
\begin{aligned}
[\mathcal{S}_v,\,\mathcal{R}\mathcal{A}] &= \bigl[(\mathcal{S}_v - \mathcal{I})\bm{\phi}_{\mathrm{gas}}\bigr](\bm{1}^{\mathsf{T}}\mathcal{A}) \\
&\quad + \bm{\phi}_{\mathrm{gas}}\bigl[\bm{1}^{\mathsf{T}}\mathcal{A}(\mathcal{I} - \mathcal{S}_v)\bigr].
\end{aligned}
\label{eq:rank1_commutator}
\end{equation}
The first term has zero photon integral and describes post-conversion wing broadening when conversion precedes scattering; the second has the narrow shape $\bm{\phi}_{\mathrm{gas}}$ and measures pre-scattered wing photons that bypass the absorber when scattering precedes conversion. Acting on $\bm{\phi}_{\mathrm{gas}}$, the two terms are strongly anti-aligned (cosine similarity $\LeibnizCosineSim$). Controlled operator tests (Figure~\ref{fig:fig2}a) confirm that velocity-flat coherent absorption yields $R_{\beta\alpha} = 1$ and $D_{\mathrm{wing}}/D_{\mathrm{core}} = 1$, whereas inner scattering followed by an outer Doppler screen produces $D_{2500\text{--}3500}/D_{0\text{--}300} = \CSablDwc$ and $R_{\beta\alpha} = \CSablRba$.

When the $n=2$ population resides inside or directly contiguous to the ionized scattering slab, resonant $\mathrm{H}\alpha$ trapping alters this picture. For an $\ell$-mixed $n=2$ population sharing a common velocity distribution (neglecting stimulated emission), a column with $\tau_{\mathrm{H}\beta,0} = 8$ carries an $\mathrm{H}\alpha$ ($2\to 3$) line-center depth locked by NIST multiplet oscillator strengths \citep{Kramida2024} to
\begin{equation}
\frac{\tau_{\mathrm{H}\alpha,0}}{\tau_{\mathrm{H}\beta,0}} = \frac{f_{23}\lambda_{\mathrm{H}\alpha}}{f_{24}\lambda_{\mathrm{H}\beta}} = \VsevenTauHaOverHbFourDec,
\label{eq:tau_ha_hb_lock}
\end{equation}
or $\tau_{\mathrm{H}\alpha,0} \simeq 58$ with near-unity radiative re-emission albedo ($1 - \epsilon_{\mathrm{th},3} = 0.99$). To capture the local competition between resonant trapping and electron scattering without escape-probability approximations, we solve the frequency-dependent 1D Milne--Schwarzschild $E_3$ integral equation across a static symmetric slab $z \in [-H, +H]$ of total Thomson depth $2H = 3.0$ on surface-refined meshes up to $N_z = 96$, conserving photon energy to $< 10^{-9}$ (Appendix~\ref{app:stpinf_slab}). At each depth and velocity, the local probability of electron scattering over atomic absorption is $p_{\mathrm{es},\ell}(z,v) = [1 + (\chi_{\ell,0}(z)/\chi_{\mathrm{es}})\exp(-v^2/2\sigma_{\mathrm{gas}}^2)]^{-1}$.

Across all four contiguous $n_2(z)$ profiles tested (radiation-weighted $n_2 \propto J_{\mathrm{rad}}(z)$, uniform co-spatial, outer $(z/H)^2$, and a surface skin at $z > 0.92H$), the converged $N_z = 96$ solutions give $R_{\beta\alpha} < 1$: $\SlabJradRba$ to $\SlabDetachedRba$, alongside narrow $\mathrm{Pa}\alpha$ ($R_{\mathrm{Pa}\alpha,\alpha} = \SlabDetachedRpa\text{--}\SlabJradRpa$; Figure~\ref{fig:fig2}b). Switching off $\mathrm{H}\alpha$ trapping restores $R_{\beta\alpha} = \SlabNoHaResUnifRba\text{--}\SlabNoHaResDetachedRba > 1$. Resonant $\mathrm{H}\alpha$ scatterings lengthen the residence time of core $\mathrm{H}\alpha$ photons inside the ionized gas and reflect photons from a contiguous outer skin back into the inner Thomson core, pumping $\mathrm{H}\alpha$ into the wings faster than $\mathrm{H}\beta$.

This result does not forbid every trace of free electrons in a conversion layer. Splitting the same total half-depth $H=1.5$ into an inner pure-Thomson core $(1-f_{\mathrm{ov}})H$ and a \textit{geometrically decoupled} outer screen $f_{\mathrm{ov}}H$, from which inward-scattered photons do not re-enter the inner core (Appendix~\ref{app:stpinf_slab}), recovers $R_{\beta\alpha} > 1$ continuously as $f_{\mathrm{ov}}$ decreases, crossing unity at $f_{\mathrm{ov}} \simeq \ExtSlabOverlapFcross$. Within the static 1D slab family and two-zone overlap scan ($\tau_{\mathrm{es,tot}}=3.0$, $\tau_{\mathrm{H}\beta,0}=8.0$) analyzed here, maintaining $\sigma_{\mathrm{H}\beta} > \sigma_{\mathrm{H}\alpha}$ therefore requires geometrically decoupling the conversion screen from the primary Thomson core to suppress $\mathrm{H}\alpha$ back-reflection, with co-spatial electron overlap limited to $f_{\mathrm{ov}} \lesssim \ExtSlabOverlapFcross$.

\subsection{Pure-Hydrogen Continuum Opacity, Physical Closure, and Wing Escape Bound}
\label{subsec:quantum_opacity}

In a pure-hydrogen cocoon ($\mathcal{S}$) without a foreground line-conversion screen, chromatic differences between hydrogen lines are set by the continuous opacity ratio $\eta_{\ell,\mathrm{H}\beta} \equiv \kappa_{\mathrm{cont}}(\lambda_\ell)/\kappa_{\mathrm{cont}}(\lambda_{\mathrm{H}\beta})$. We compute non-relativistic quantum cross sections over $T_e \in [4000, 30000]\;\mathrm{K}$ (Appendix~\ref{app:quantum_opacity}): (1) bound-free $\mathrm{H\,\textsc{i}}$ Gaunt factors $g_{\mathrm{bf}}(n,\nu)$ for $1 \le n \le 256$ via the downward angular recurrences of \citet{Nahar2021}, capturing the Paschen ($0.8204\;\mu\mathrm{m}$) and Brackett ($1.4584\;\mu\mathrm{m}$) edges; (2) thermally averaged Sommerfeld Coulomb free--free Gaunt factors $g_{\mathrm{ff}}(T_e,\nu)$ via Gauss--Laguerre quadrature; and (3) $\mathrm{H}^-$ bound-free photodetachment, which vanishes redward of the $1.6419\;\mu\mathrm{m}$ threshold and thus at $\mathrm{Pa}\alpha$ ($1.8756\;\mu\mathrm{m}$), together with free--free absorption from \citet{John1988} across $T_e \in [4000, 15000]\;\mathrm{K}$ (smoothly extrapolating the $1400\text{--}10{,}080\;\mathrm{K}$ fit into $10^4\text{--}1.5\times 10^4\;\mathrm{K}$, where $\mathrm{H}^-$ is thermally dissociated).

At $T_e = 10^4\;\mathrm{K}$, LTE $\mathrm{H\,\textsc{i}}$ ($\mathrm{bf}+\mathrm{ff}$) opacity normalized to $\mathrm{H}\beta$ rises monotonically across $\eta_{\mathrm{H}\alpha} = \EtaHaHbLTEtenK$, $\eta_{\mathrm{Pa}\beta} = \EtaPabHbLTEtenK$, and $\eta_{\mathrm{Pa}\alpha} = \EtaPaaHbLTEtenK$; in the pure free--free limit, $\lambda^3$ scaling pushes $\eta_{\mathrm{Pa}\alpha}$ to $\EtaPaaHbFFtenK$. Across all non-negative mixtures of the tabulated net $\mathrm{H\,\textsc{i}}$ ($4000\text{--}30000\;\mathrm{K}$) and $\mathrm{H}^-$ ($4000\text{--}15000\;\mathrm{K}$) channels, the Balmer opacity ratio lies within
\begin{equation}
\PureHetaMin \le \eta \equiv \frac{\kappa_{\mathrm{cont}}(\mathrm{H}\alpha)}{\kappa_{\mathrm{cont}}(\mathrm{H}\beta)} \le \PureHetaMax.
\label{eq:eta_balmer_envelope}
\end{equation}

A local CGS Saha--Boltzmann benchmark maps these continuous-opacity normalizations directly onto characteristic shell scales and continuum observables. At $T_e = 10^4\;\mathrm{K}$ and $n_e \simeq n_{\mathrm{H}} = 3\times 10^{11}\;\mathrm{cm^{-3}}$, hydrogen is $\VsevenSahaIonizedPct\%$ ionized, LTE $\mathrm{H}^-$ opacity is negligible ($f_{\mathrm{H}^-} = \rSciTwo{\ExtClosureFhmLTE}$), and $\varepsilon_{\mathrm{cont},\mathrm{H}\beta} = \ExtClosureEpsHbLTE$ lies inside the Balmer-viable range of Section~\ref{sec:jwst}. A uniform thin shell of radial Thomson depth $\tau_{\mathrm{es}} = 2.5$ has thickness $\Delta R = \tau_{\mathrm{es}}/(n_e\sigma_{\mathrm{T}}) \simeq \ExtClosureDeltaRThirteen\times 10^{13}\;\mathrm{cm}$. Under Case~B recombination ($L_{\mathrm{H}\alpha} = 4\pi R_{\mathrm{sh}}^2\Delta R\,f_{\mathrm{cov}}f_{\mathrm{fill}}f_{\mathrm{esc},\mathrm{H}\alpha}\,n_e n_p\alpha_{\mathrm{H}\alpha}^{\mathrm{eff}}h\nu_{\mathrm{H}\alpha}$, with $\alpha_{\mathrm{H}\alpha}^{\mathrm{eff}} = 1.17\times 10^{-13}\;\mathrm{cm^3\,s^{-1}}$ at $10^4\;\mathrm{K}$), matching $L_{\mathrm{H}\alpha} = 10^{42.5}\;\mathrm{erg\,s^{-1}}$ places the shell at $R_{\mathrm{sh}} \simeq \ExtClosureRshellFourteen\times 10^{14}\,(f_{\mathrm{cov}}f_{\mathrm{fill}}f_{\mathrm{esc},\mathrm{H}\alpha})^{-1/2}\;\mathrm{cm}$, giving an aspect ratio $\Delta R/R_{\mathrm{sh}} \simeq \VsevenSahaAspectRatio$. Across this column, LTE excited populations ($n_2^{\mathrm{LTE}} = \CalSahaNtwoDens\;\mathrm{cm^{-3}}$, $N_2^{\mathrm{LTE}} = \CalSahaNtwoColSixteen\times 10^{16}\;\mathrm{cm^{-2}}$; $n_3^{\mathrm{LTE}} = \CalSahaNthreeDens\;\mathrm{cm^{-3}}$, $N_3^{\mathrm{LTE}} = \CalSahaNthreeColSixteen\times 10^{16}\;\mathrm{cm^{-2}}$) produce bound-free edge jumps of $\Delta\tau_{\mathrm{bf}}(3646\;\text{\AA}) = \CalSahaBalmerJumpTau$ and $\Delta\tau_{\mathrm{bf}}(8204\;\text{\AA}) = \CalSahaPaschenJumpTau$, comparable to observed LRD Balmer breaks \citep{Inayoshi2025,deGraaff2025b,Naidu2026}. Using the Equation~\eqref{eq:fesc_sum} escape factor at $R_{\mathrm{sh}} = \ExtClosureRshellFourteen\times 10^{14}\;\mathrm{cm}$, the shell's escaping $5100\;\text{\AA}$ free--free to LTE continuum luminosity is only $\log_{10}[\lambda L_\lambda(5100\;\text{\AA})/\mathrm{erg\,s^{-1}}] = \CalSahaLogLcontFF\text{--}\CalSahaLogLcontLTE$ ($\VsevenSahaLogLcontUnatten$ for unattenuated escape $f_{\mathrm{esc}}=1$, or $\CalSahaLogLcontScaled$ when $R_{\mathrm{sh}}^2 \propto f_{\mathrm{esc},\mathrm{H}\alpha}^{-1}$). By comparison, the observed optical continua of our $\NcleanJWST$ LRDs span $\log_{10}[\lambda L_\lambda(6563\;\text{\AA})/\mathrm{erg\,s^{-1}}] = \VsevenObsLogCsixFiveMin\text{--}\VsevenObsLogCsixFiveMax$ with median $\VsevenObsLogCsixFiveMed$. The scattering shell therefore contributes negligible optical continuum; an inner photosphere, accretion disk, or host galaxy must dominate instead, providing a physical counterpart to the continuum-dilution factor $f_{\mathrm{cov}}$ inferred from population statistics in Section~\ref{subsec:m1_cone}.

Evaluating the same strict-LTE state on bound-bound transitions defines the validity regime of continuum-only cocoon models. Three distinct velocity scales enter our analysis: the pre-scattering core dispersion $\sigma_0$ in Equation~\eqref{eq:sphere_profile}, the foreground screen Doppler width $\sigma_{\mathrm{gas}}$ in Family~$\mathcal{SV}$, and the local atomic Doppler width $\sigma_{\mathrm{D}}$ inside the ionized scattering zone. Including LTE stimulated emission, $N_2^{\mathrm{LTE}}$ and $N_3^{\mathrm{LTE}}$ give line-center optical depths at $\sigma_{\mathrm{D}} = 220\;\mathrm{km\,s^{-1}}$ of $\tau_{\mathrm{H}\alpha,0} = \CalSahaTauHaTwoTwenty$, $\tau_{\mathrm{H}\beta,0} = \CalSahaTauHbTwoTwenty$, and $\tau_{\mathrm{Pa}\alpha,0} = \CalSahaTauPaaTwoTwenty$, scaling as $(220\;\mathrm{km\,s^{-1}}/\sigma_{\mathrm{D}})$ up to $\tau_{\mathrm{H}\alpha,0} \simeq \CalSahaTauHaThFour\times 10^4$ at pure thermal broadening ($\sigma_{\mathrm{th}} = \CalSahaSigThKms\;\mathrm{km\,s^{-1}}$), while radiation-damping wings stay optically thin ($\tau_{\mathrm{wing},\mathrm{H}\alpha} = \CalSahaTauWingHaUnitTwo\times 10^{-2}$ at $|v| = 1000\;\mathrm{km\,s^{-1}}$). Consequently, Section~\ref{subsec:multilevel} rules out cocoons with large co-spatial $n=2$ columns whose local width $\sigma_{\mathrm{D}} \sim 220\;\mathrm{km\,s^{-1}}$ spans $\pm\CalSahaVtrapMacroKms\;\mathrm{km\,s^{-1}}$ and overlaps single electron scattering ($\Delta v_{\mathrm{1sc}} \simeq 550\;\mathrm{km\,s^{-1}}$). Co-spatial trapping is avoided in two regimes: either $n=2,3$ are strongly sub-thermal ($b_{2,3} \ll 1$), which places any strong $3646\;\text{\AA}$ Balmer break in a separate outer layer, or local atomic motions remain near-thermal ($\sigma_{\mathrm{D}} \simeq \CalSahaSigThKms\;\mathrm{km\,s^{-1}} \ll \Delta v_{\mathrm{1sc}}$), confining resonance within $|v| \lesssim \CalSahaVtrapThKms\;\mathrm{km\,s^{-1}}$ while $\sigma_0$ reflects macroscopic core kinematics. Raising $T_e$ alone does not remove strict-LTE line opacity: reaching $\varepsilon_{\mathrm{ff}}(\mathrm{H}\beta) = 0.05$ at $T_e = 3\times 10^4\;\mathrm{K}$ requires $n_e \simeq \CalHighTeFFNeTwelve\times 10^{12}\;\mathrm{cm^{-3}}$, where strict LTE still gives $\tau_{\mathrm{H}\alpha,0}(220\;\mathrm{km\,s^{-1}}) \simeq \CalHighTeFFTauHa$. Throughout Sections~\ref{sec:jwst} and~\ref{sec:paschen}, $\mathcal{S}_{\mathrm{LTE}}^\ast$ and $\mathcal{S}_{\mathrm{ff}}^\ast$ therefore denote \textit{conditional continuum-absorption scattering templates} operating in this continuum-only regime, with LTE and free--free labels specifying $\eta_{\ell,\mathrm{H}\beta}$. Across all ionized states ($T_e \gtrsim 7500\;\mathrm{K}$), $\mathrm{H\,\textsc{i}}$ continuum opacity dominates and enforces $\kappa_{\mathrm{cont}}(\mathrm{Pa}\alpha) > \kappa_{\mathrm{cont}}(\mathrm{H}\alpha)$; only in cool, weakly ionized gas ($T_e \lesssim 6000\;\mathrm{K}$ with $f_{\mathrm{H}^-} \gtrsim 0.7$, where $\eta_{\mathrm{Pa}\alpha}^{\mathrm{H}^-} = \EtaPaaHbHminusSixK$ vs.\ $\eta_{\mathrm{Pa}\alpha}^{\mathrm{HI}} = \EtaPaaHbLTEsixK$) does the $1.6419\;\mu\mathrm{m}$ $\mathrm{H}^-$ cutoff invert $\kappa_{\mathrm{cont}}(\mathrm{Pa}\alpha) < \kappa_{\mathrm{cont}}(\mathrm{H}\alpha)$ (Section~\ref{subsec:paschen_sensitivity}).

Because $\eta > 1$ throughout Equation~\eqref{eq:eta_balmer_envelope}, convexity of $u \mapsto u^\eta$ yields an analytical upper bound on wing photon escape in any homogeneous pure-hydrogen scattering cloud where $\mathrm{H}\alpha$ and $\mathrm{H}\beta$ share a common emission region and path measure with non-negative true wing fluxes $F_{\ell,W} > 0$. Writing the continuous optical path at $\mathrm{H}\beta$ along trajectory $\gamma$ as $\tau_{\mathrm{c},\mathrm{H}\beta}(\gamma) \ge 0$, Jensen's inequality under the zero-absorption wing measure (Appendix~\ref{app:quantum_opacity}) gives $f_{\mathrm{esc},\mathrm{H}\alpha,W}/f_{\mathrm{esc},\mathrm{H}\beta,W} \ge (f_{\mathrm{esc},\mathrm{H}\beta,W})^{\eta-1}$, and therefore
\begin{equation}
f_{\mathrm{esc},\mathrm{H}\alpha,W} \le \left(\frac{D_W}{D_{\mathrm{core},0}}\right)^{\frac{\eta}{\eta - 1}} \le \left(\frac{D_W}{D_{\mathrm{core}}}\right)^{\frac{\eta_{\max}}{\eta_{\max} - 1}},
\label{eq:escape_bound}
\end{equation}
using $D_{\mathrm{core}} \le D_{\mathrm{core},0}$ and the conservative upper limit $\eta_{\max} = \PureHetaMax$. Because $\mathrm{H}\alpha$ and $\mathrm{H}\beta$ continuum opacities differ by at most a factor of $\PureHetaMax$, halving the wing decrement by continuous absorption alone requires absorbing $\ge \VsevenHalfDecMinAbsPct\%$ of scattered $\mathrm{H}\alpha$ wing photons.

\section{Confrontation with JWST/NIRSpec Little Red Dots}
\label{sec:jwst}

\subsection{Sample Tiers and Forward Pixel Operators}
\label{subsec:sample_operators}

To determine which physical regimes survive direct comparison with high-redshift observations, we confront Families~$\mathcal{S}$, $\mathcal{V}$, and $\mathcal{SV}$ with archival JWST/NIRSpec grating spectra ($R \sim 1000\text{--}2700$) compiled in Paper~II \citep{Wang2026b}. Sample tiers, prior domains, test statistics, and family-wise significance thresholds ($\alpha = 0.025$ per primary test, controlling joint error at $\alpha_{\mathrm{global}} = \JointFWERbooleUB$) were specified prior to evaluating model likelihoods and are archived in the machine-readable configuration accompanying our reproduction package. The data form three nested tiers:
\begin{enumerate}
\item \textit{Population covariance sample ($N = \NcleanJWST$)}: Forty deduplicated broad-$\mathrm{H}\alpha$ LRDs at $z = \VsevenZcleanMin\text{--}\VsevenZcleanMax$ passing continuum quality control, divided into a low-redshift training subset ($z \le 5.5$, $N = \NtrainLowZ$) and a high-redshift holdout subset ($z > 5.5$, $N = \NtestHighZ$).
\item \textit{High-S/N velocity-window sample ($N = 20$)}: Twenty sources with broad-$\mathrm{H}\alpha$ $\mathrm{S/N} \ge 15$ and $\ge 98\%$ unmasked coverage across velocity half-windows $V \in [1500, 4500]\;\mathrm{km\,s^{-1}}$ and continuum sidebands.
\item \textit{Velocity-resolved Balmer sample ($N = 3$)}: Three bright sources with simultaneous same-grating $\mathrm{H}\beta$ and $\mathrm{H}\alpha$ spectra: RUBIES-EGS-55604 ($z = \VsevenZsysEGSfiftyfive$, G395M), RUBIES-EGS-42046 ($z = \VsevenZsysEGSfortyTwo$, G395M; \citealt{deGraaff2025a}), and JADES-GN-68797 ($z = \VsevenZsysGNsixtyEight$, G395H; \citealt{DEugenio2025}). Together they carry $\TmplTopThreeSharePct\%$ of the inverse-variance weight in the $33$-source dual-line archive, whose combined wing-to-core template ratio is $\TmplAllThirtyThreeRatio$.
\end{enumerate}

Following Paper~II, each tier applies a dedicated forward observation operator: Tier~1 evaluates noiseless single-Gaussian $\mathrm{FWHM}_{\mathrm{sg}}$ and $\mathrm{EW}_0$ response derivatives against the absorption-modeled Paper~II catalog and per-source error covariances; Tier~2 projects synthetic profiles onto each target's native NIRSpec LSF and sub-pixel footprints, adds empirical $4$-pixel sideband noise blocks, and refits linear sideband continua and 1G/2G broad-line models; and Tier~3 projects synthetic $\mathrm{H}\beta$ and $\mathrm{H}\alpha$ templates through source-matched LSFs, pixel footprints, and linear sideband operators onto the deblended broad-line fluxes and covariances (with un-deblended total fluxes tested in parallel).

\begin{figure*}[t!]
\centering
\includegraphics[width=\textwidth]{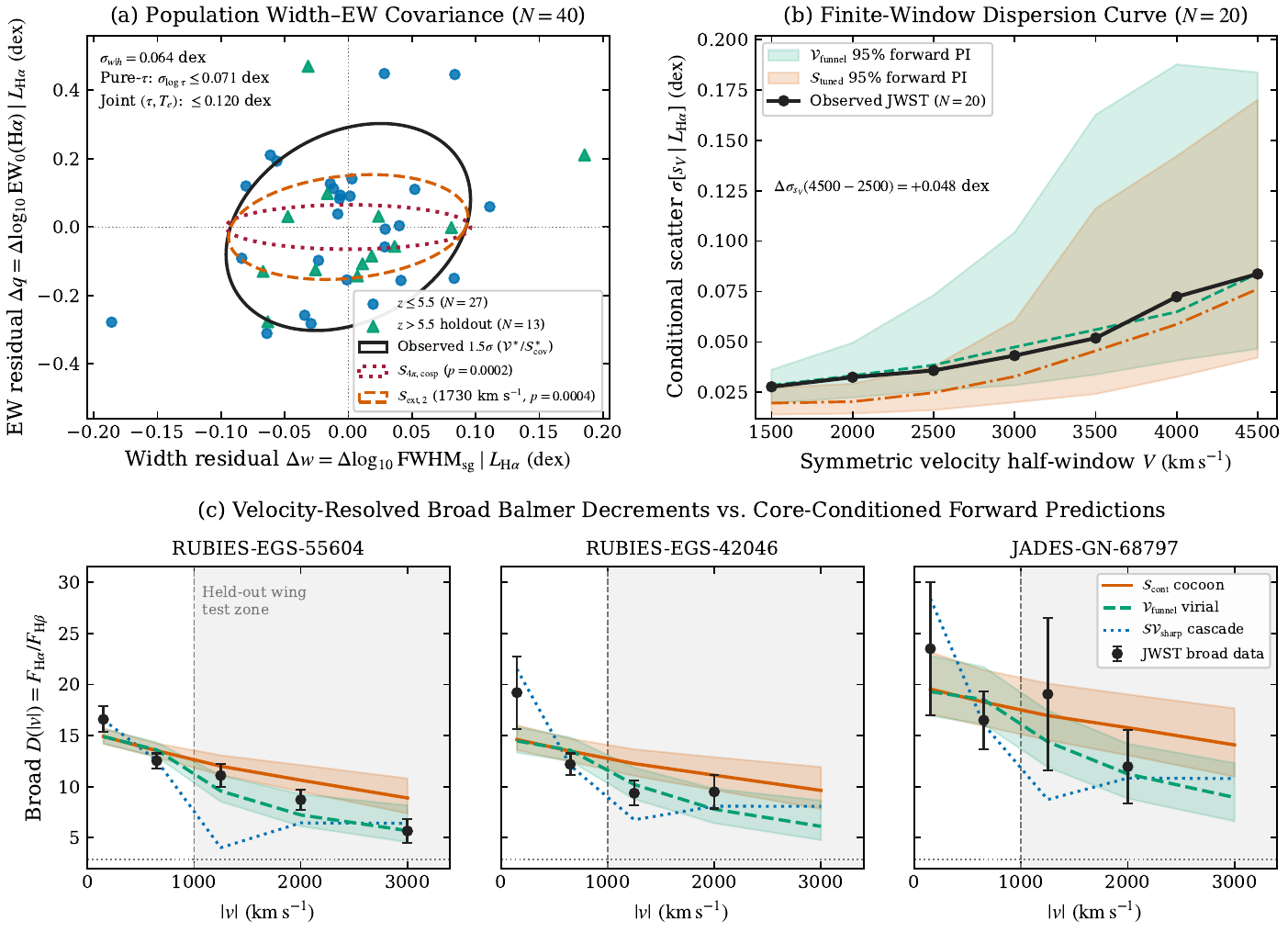}
\caption{Confrontation of competing physical models with archival JWST/NIRSpec LRDs. \textbf{(a)} Conditional residual plane $\Delta w = \Delta\log_{10}\mathrm{FWHM}_{\mathrm{sg}}\mid L_{\mathrm{H}\alpha}$ vs.\ $\Delta q = \Delta\log_{10}\mathrm{EW}_0(\mathrm{H}\alpha)\mid L_{\mathrm{H}\alpha}$ for $N = \NcleanJWST$ LRDs ($z \le 5.5$ circles; $z > 5.5$ holdout triangles). Ellipses compare observed $1.5\sigma$ covariance (black solid; matched by $\mathcal{V}^\ast$ and partial-covering $\mathcal{S}_{\mathrm{cov}}^\ast$) against the constrained co-spatial cocoon ($\mathcal{S}_{4\pi,\mathrm{cosp}}$, red dotted; $p = \ScospPval$) and representative $2$-parameter external-screen cocoon ($\mathcal{S}_{\mathrm{ext},2}$, orange dashed; $p = \SextTwoPval$). \textbf{(b)} Conditional scatter $\sigma[s_V\mid L_{\mathrm{H}\alpha}]$ of cumulative velocity dispersion $s_V = \log_{10}\sigma(V)$ across $V \in [1500, 4500]\;\mathrm{km\,s^{-1}}$ for $N = 20$ high-S/N sources (black points), compared with full $7$-window $95\%$ empirical block-noise forward prediction bands (shaded; dashed/dot-dashed medians) for $\mathcal{V}_{\mathrm{funnel}}$ and $\mathcal{S}_{\mathrm{tuned}}$. \textbf{(c)} Velocity-resolved broad Balmer decrements $D(|v|)$ in the three bright grating LRDs (black points where $\mathrm{H}\beta\;\mathrm{S/N} \ge 2$; gray shading marks the $[1000, 3500]\;\mathrm{km\,s^{-1}}$ wing test zone) overlaid with core-conditioned forward predictions (medians, with $16\text{--}84\%$ bands for $\mathcal{S}_{\mathrm{cont}}$ and $\mathcal{V}_{\mathrm{funnel}}$) for $\mathcal{S}_{\mathrm{cont}}$ (orange solid), $\mathcal{V}_{\mathrm{funnel}}$ (green dashed), and $\mathcal{SV}_{\mathrm{sharp}}$ (blue dotted).}
\label{fig:fig3}
\end{figure*}

\subsection{Population Width--Equivalent-Width Covariance (\texorpdfstring{$N = \NcleanJWST$}{N = 40})}
\label{subsec:m1_cone}

Regressing $w \equiv \log_{10}(\mathrm{FWHM}_{\mathrm{sg}}/\mathrm{km\,s^{-1}})$ and $q \equiv \log_{10}[\mathrm{EW}_0(\mathrm{H}\alpha)/\text{\AA}]$ against $h \equiv \log_{10}(L_{\mathrm{H}\alpha}/\mathrm{erg\,s^{-1}})$ across the $\NcleanJWST$ LRDs reveals a sharp asymmetry (Figure~\ref{fig:fig3}a). At fixed $L_{\mathrm{H}\alpha}$, broad line widths show observed scatter $\sigma_{w\mid h}^{\mathrm{obs}} = \rThree{\ObsSigmaWcondDex}\;\mathrm{dex}$ (intrinsic point estimate $\rThree{\IntSigmaWcondDex}\;\mathrm{dex}$, $95\%$ bootstrap upper bound $\rThree{\IntSigmaWcondUBDex}\;\mathrm{dex}$), whereas equivalent widths scatter by $\sigma_{q\mid h}^{\mathrm{obs}} = \rThree{\ObsSigmaQcondDex}\;\mathrm{dex}$ with positive residual correlation $r_{wq\mid h} = \ObsCorrWQcond$. Sources with steep broad decrements ($D > 10$) show a slightly negative mean width residual ($\HighDmeanWresidDex\;\mathrm{dex}$), opposite to naive expectations if larger column densities drove broader scattering wings.

To test whether a model can reproduce the noise-subtracted population covariance $\bm{S}_{\mathrm{obs}\mid h} - \bm{\Sigma}_{\mathrm{meas}}$, we linearize $(\Delta w, \Delta q)^{\mathsf{T}} = \bm{J}_\perp\Delta\bm{x}$ and project onto the positive-semidefinite (PSD) latent covariance cone $\bm{J}_\perp\bm{\Sigma}_x\bm{J}_\perp^{\mathsf{T}}$ under a variance-normalized Frobenius metric (Appendix~\ref{app:stats_sensitivity}). For cocoons parameterized by $\Delta\bm{x} = (\Delta\log_{10}\tau_{\mathrm{es}}, \Delta\log_{10}T_e)^{\mathsf{T}}$, cooling balance caps conditional temperature scatter at $\sigma_{\log_{10}T_e\mid h} \le 0.15\;\mathrm{dex}$ (scanned across $0.10\text{--}0.50\;\mathrm{dex}$ in Appendix~\ref{app:stats_sensitivity}).

This joint $(w,q)$ test isolates two constraints on scattering cocoons:
\begin{enumerate}
\item \textit{Need for an independent EW degree of freedom}: In a co-spatial $4\pi$ cocoon with a \textit{fixed intrinsic line-to-continuum ratio}, continuum and line photons experience the same attenuation, so $\partial q/\partial\log_{10}\tau_{\mathrm{es}} = \partial q/\partial\log_{10}T_e = 0$. Driven solely by $\tau_{\mathrm{es}}$ and $T_e$ scatter, this constrained model produces no intrinsic EW dispersion and is rejected across all $\CospGridRejected/\CospGridCount$ tested grid states ($d_{\mathrm{cone}}^2 = \ScospConeDist$ vs.\ $97.5\%$ bootstrap threshold $\ScospConeCrit$, $p = \ScospPval$). In a $2$-parameter external-screen cocoon ($\mathcal{S}_{\mathrm{ext},2}$) that attenuates $\mathrm{H}\alpha$ without attenuating the continuum, increasing $\tau_{\mathrm{es}}$ broadens the line while lowering $\mathrm{EW}_0(\mathrm{H}\alpha)$, inducing an anti-correlation opposite to the observed $r_{wq\mid h} = \ObsCorrWQcond$. At our representative state ($\tau_{\mathrm{es}}=2.8$, $T_e=10^4\;\mathrm{K}$, $\varepsilon_{\mathrm{cont},\mathrm{H}\beta}=0.10$, $\mathrm{FWHM}_{\mathrm{sg}} = \rZero{\SextRepFWHMKms}\;\mathrm{km\,s^{-1}}$), $\mathcal{S}_{\mathrm{ext},2}$ is rejected at $p = \SextTwoPval$ and requires $\sigma_{\log_{10}T_e\mid h} \ge \SextTwoSigmaTcritDex\;\mathrm{dex}$ to pass. Across the grid, only $\SextGridExact/\SextGridInRange$ heavily absorbed corners ($\tau_{\mathrm{es}} = 3.6$, $\varepsilon_{\mathrm{cont},\mathrm{H}\beta} = 0.20$, where $>90\%$ of $\mathrm{H}\alpha$ is destroyed) fit the covariance without an added EW parameter. Matching the observed $(w,q)$ distribution therefore requires an extra physical degree of freedom, such as partial continuum covering $f_{\mathrm{cov}}$ or intrinsic line-to-continuum scatter, independent of $\tau_{\mathrm{es}}$.
\item \textit{Optical-depth regulation}: Across realistic LRD widths ($1500\text{--}4200\;\mathrm{km\,s^{-1}}$), line width rises steeply with Thomson depth, with $\partial\log_{10}\mathrm{FWHM}_{\mathrm{sg}}/\partial\log_{10}\tau_{\mathrm{es}} = \DwDtauRealLo\text{--}\DwDtauRealHi$ ($\DwDtauRep$ at the representative state). For pure-$\tau_{\mathrm{es}}$ scatter, this limits $\sigma(\log_{10}\tau_{\mathrm{es}}\mid L_{\mathrm{H}\alpha}) \le \rThree{\CocoonPureTauUBRepDex}\;\mathrm{dex}$ at the representative state and $\CocoonPureTauUBLoDex\text{--}\CocoonPureTauUBHiDex\;\mathrm{dex}$ across the grid. Allowing arbitrary compensating $(\tau_{\mathrm{es}}, T_e)$ anti-correlation within $\sigma_{\log_{10}T_e\mid h} \le 0.15\;\mathrm{dex}$ via linear programming gives a joint $(w,q)$ limit of $\le \rThree{\CocoonJointWorstTauDex}\;\mathrm{dex}$ at the representative state ($\rThree{\CocoonJointGridLoDex}\text{--}\rThree{\CocoonJointGridHiDex}\;\mathrm{dex}$ across all $\SextGridInRange$ in-range states; width-only free-$\rho$ limit $\rThree{\CocoonWidthWorstTauDex}\;\mathrm{dex}$). Once $\tau_{\mathrm{es}}$ scatter stays within these bounds and an independent covering factor $f_{\mathrm{cov}}$ is included, the regulated cocoon regime $\mathcal{S}_{\mathrm{cov}}^\ast$ reproduces $\bm{S}_{\mathrm{obs}\mid h}$ ($d_{\mathrm{cone}}^2 = 0$), as does the virial regime $\mathcal{V}^\ast$ via modest Eddington-ratio scatter and inclination-dependent obscuration (asterisks hereafter denote Balmer-constrained regimes). Forward selection-function simulations and high-completeness subsets show that flux, EW, and continuum cuts cannot compress a broad parent $\tau_{\mathrm{es}}$ distribution into this narrow band (Appendix~\ref{app:stats_sensitivity}).
\end{enumerate}

\subsection{Velocity-Window Dispersion and Profile Kurtosis (\texorpdfstring{$N = 20$}{N = 20})}
\label{subsec:m2_windows}

Across the $N = 20$ high-S/N sample, conditional scatter in the cumulative second moment $s_V \equiv \log_{10}\sigma(V)$ rises from $\rThree{\ObsSigTwoFiveDex}\;\mathrm{dex}$ at $V = 2500\;\mathrm{km\,s^{-1}}$ to $\rThree{\ObsSigFourFiveDex}\;\mathrm{dex}$ at $V = 4500\;\mathrm{km\,s^{-1}}$ ($\Delta\sigma_{4500-2500} = \rThree{\ObsDeltaSigWinDex}\;\mathrm{dex}$; Figure~\ref{fig:fig3}b). Forward pixel simulations with source-specific LSFs and empirical $4$-pixel noise blocks show that all four tested ensembles ($\mathcal{S}_{\mathrm{untuned}}$, $\mathcal{S}_{\mathrm{tuned}}$, $\mathcal{V}_{\mathrm{funnel}}$, and $\mathcal{SV}_{\mathrm{hybrid}}$) enclose both $\sigma[s_{2500}\mid L_{\mathrm{H}\alpha}]$ and $\Delta\sigma_{4500-2500}$ within their $95\%$ prediction bands. Finite-window second moments at $\mathrm{S/N} \sim 15$ are thus a consistency check satisfied by all four models.

A sharper single-line diagnostic is profile kurtosis, traced by the BIC-weighted dispersion of $\log_{10}(\mathrm{FWHM}_{2\mathrm{G}}/\mathrm{FWHM}_{1\mathrm{G}})$ between one- and two-Gaussian broad-line fits. In the Paper~II catalog, which explicitly models narrow Balmer absorption troughs present in $12$ LRDs, the observed switching scatter is $\rThree{\SwitchCatalogTwentyMedianDex}\;\mathrm{dex}$ ($N=20$) and $\rThree{\SwitchCatalogFortyMedianDex}\;\mathrm{dex}$ ($N=\NcleanJWST$; Table~\ref{tab:app_m2_switch}). Both pure-scattering cocoon ensembles naturally enclose these values ($95\%$ intervals $\rThree{\MtwoSuntunedSwitchLo}\text{--}\rThree{\MtwoSuntunedSwitchHi}\;\mathrm{dex}$ for $\mathcal{S}_{\mathrm{untuned}}$ and $\rThree{\MtwoStunedSwitchLo}\text{--}\rThree{\MtwoStunedSwitchHi}\;\mathrm{dex}$ for $\mathcal{S}_{\mathrm{tuned}}$), because superposing a direct $N=0$ core onto broad $N \ge 1$ wings inherently creates leptokurtic profiles. By contrast, our minimal thin-ring $\mathcal{V}_{\mathrm{funnel}}$ ensemble underpredicts catalog switching scatter ($\rThree{\MtwoVfunnelSwitchLo}\text{--}\rThree{\MtwoVfunnelSwitchHi}\;\mathrm{dex}$), showing that a purely virial BLR needs wider radial stratification ($R_{\mathrm{out}}/R_{\mathrm{in}} \gtrsim 50$) or a low-velocity outer core \citep{MadauWings2026} to match single-line peakiness. Conversely, $\mathcal{SV}_{\mathrm{hybrid}}$ overpredicts switching scatter ($\rThree{\MtwoSVhybridSwitchLo}\text{--}\rThree{\MtwoSVhybridSwitchHi}\;\mathrm{dex}$) owing to its sharp narrow cascade core. Appendix~\ref{app:stats_sensitivity} also documents why refitting raw pixels without masking the $12$ narrow absorption troughs inflates the apparent switching scatter to $\rThree{\SwitchRefitTwentyMedianDex}\;\mathrm{dex}$.

\subsection{Velocity-Resolved Balmer Wings and Escape Upper Bounds (\texorpdfstring{$N = 3$}{N = 3})}
\label{subsec:m3_wings}

Figure~\ref{fig:fig3}c compares core-conditioned forward predictions with broad Balmer decrements $D(|v|) = F_{\mathrm{H}\alpha}/F_{\mathrm{H}\beta}$ across five velocity windows ($[0,300]$, $[300,1000]$, $[1000,1500]$, $[1500,2500]$, and $[2500,3500]\;\mathrm{km\,s^{-1}}$) in RUBIES-EGS-55604, RUBIES-EGS-42046, and JADES-GN-68797. In all three objects, $D(|v|)$ declines from steep cores ($D_{\mathrm{core}} = \EGSfiftyfiveDcBroad$, $\EGSfortyTwoDcBroad$, $\GNsixtyEightDcBroad$ over $[0,1000]\;\mathrm{km\,s^{-1}}$) to flatter wings ($D_{\mathrm{wing}} = \EGSfiftyfiveDwBroad$, $\EGSfortyTwoDwBroad$, $\GNsixtyEightDwBroad$ over $[1500,3500]\;\mathrm{km\,s^{-1}}$).

To avoid ratio-normality bias in lower-S/N outer $\mathrm{H}\beta$ bins, we score linear Fieller residuals $\bm{z}(\theta) = \bm{F}_{\mathrm{H}\beta} - \mathrm{diag}[\bm{R}(\theta)]\,\bm{F}_{\mathrm{H}\alpha}$ \citep{Fieller1954}. We condition on $[0,1000]\;\mathrm{km\,s^{-1}}$ to marginalize core normalization and evaluate the joint $3$-source Gaussian predictive log-score $\Delta\ln p$ on the held-out $[1000,3500]\;\mathrm{km\,s^{-1}}$ wings relative to an achromatic baseline ($\mathcal{M}_0$; Appendix~\ref{app:stats_sensitivity}). On broad-line fluxes, continuous-absorption cocoons ($\mathcal{S}_{\mathrm{cont}}$) and stratified virial funnels ($\mathcal{V}_{\mathrm{funnel}}$) both outperform $\mathcal{M}_0$ with nearly identical family-level scores: $\Delta\ln p = \MthreeBroadDeltaLogScont$ ($\chi^2 = \MthreeBroadMahaScont$; $\bar{c}_N \equiv 1$ gives $\MthreeBroadDeltaLogScbarOne$) for $\mathcal{S}_{\mathrm{cont}}$ versus $\Delta\ln p = \MthreeBroadDeltaLogVfun$ ($\chi^2 = \MthreeBroadMahaVfun$) for $\mathcal{V}_{\mathrm{funnel}}$. Adding rank-$2$ sideband continuum covariance gives $\Delta\ln p = \MthreeSBDeltaLogScont$ versus $\MthreeSBDeltaLogVfun$, and core-mean normalization gives $\MthreeCoreMeanDeltaLogScont$ versus $\MthreeCoreMeanDeltaLogVfun$. Across all broad-line splits, including sideband covariance, the $[1500,3500]\;\mathrm{km\,s^{-1}}$ outer-wing cut, core-mean normalization, and cross-line error correlation $\rho_{ba}\in[-0.25,+0.25]$, $\mathcal{S}_{\mathrm{cont}}$ and $\mathcal{V}_{\mathrm{funnel}}$ stay within $<1\;\mathrm{nat}$ of each other, well inside our $|\Delta\ln p| < 2.0$ tie zone. Two secondary checks show larger offsets: the constrained power-law virial variant $\mathcal{V}_{\mathrm{pl}}$ scores $\MthreeBroadDeltaLogVpl$ (below both $\mathcal{V}_{\mathrm{funnel}}$ and $\mathcal{S}_{\mathrm{cont}}$, though still well above $\mathcal{M}_0$), and on un-deblended total fluxes narrow-line cores dilute the broad ratio, lowering both scores ($\MthreeTotalDeltaLogScont$ for $\mathcal{S}_{\mathrm{cont}}$ vs.\ $\MthreeTotalDeltaLogVfun$ for $\mathcal{V}_{\mathrm{funnel}}$).

By contrast, sharp-core cascade screens ($\mathcal{SV}_{\mathrm{sharp}}$) drop $D(|v|)$ too abruptly across the $[1000,1500]\;\mathrm{km\,s^{-1}}$ shoulder (blue dotted curves in Figure~\ref{fig:fig3}c), yielding $\Delta\ln p = \MthreeBroadDeltaLogSVcas$ ($\MthreeSBDeltaLogSVcas$ with sideband covariance). Excising $[1000,1500]\;\mathrm{km\,s^{-1}}$ and scoring only $[1500,3500]\;\mathrm{km\,s^{-1}}$ restores positive scores ($\Delta\ln p = \MthreeGuardDeltaLogSVcas$ vs.\ $\MthreeGuardDeltaLogScont$ for $\mathcal{S}_{\mathrm{cont}}$ and $\MthreeGuardDeltaLogVfun$ for $\mathcal{V}_{\mathrm{funnel}}$). As shown in Section~\ref{subsec:paschen_ensembles}, widening the single-pass screen to $\sigma_{\mathrm{gas}} \in [220, 320]\;\mathrm{km\,s^{-1}}$ yields a positive full-wing score ($\Delta\ln p = \CalBacktestSVPri$) while still trailing $\mathcal{V}^\ast$ ($\CalBacktestVPri$) across the $[1000,1500]\;\mathrm{km\,s^{-1}}$ shoulder despite leading on $[1500,3500]\;\mathrm{km\,s^{-1}}$ ($\CalBacktestSVGuard$), confirming that the inner shoulder remains sensitive to foreground screen kinematics.

Finally, we evaluate Equation~\eqref{eq:escape_bound} at $\eta_{\max} = \PureHetaMax$ using source-matched LSF and sideband calibration on smooth Gaussian and spherical-scattering templates ($\delta_{\mathrm{op}} \le \DeltaOpMatchedWCmaxPct\%$ on wing-to-core ratios and $\le \DeltaOpMatchedBinMaxPct\%$ on outer bins; Appendix~\ref{app:quantum_opacity}), assuming smooth wings near the continuum sidebands. Conditioned on positive broad-wing fluxes (positive-draw fractions $\rFour{\GNsixtyEightValidBroad}\text{--}\rFour{\EGSfiftyfiveValidBroad}$), the smooth-template point upper bounds on broad-wing $\mathrm{H}\alpha$ escape are $f_{\mathrm{esc},\mathrm{H}\alpha,W} \le \EGSfiftyfiveFescTemplateBroadPct\%$ in RUBIES-EGS-55604 ($95\%$ interval $\AddFescBroadLoEGSfiftyfive\%\text{--}\AddFescBroadHiEGSfiftyfive\%$, or $\le \AddFescBroadSBHiEGSfiftyfive\%$ with sideband covariance), $\le \EGSfortyTwoFescTemplateBroadPct\%$ in RUBIES-EGS-42046 ($95\%$ interval $\AddFescBroadLoEGSfortyTwo\%\text{--}\AddFescBroadHiEGSfortyTwo\%$), and $\le \GNsixtyEightFescTemplateBroadPct\%$ in JADES-GN-68797 ($95\%$ interval $\AddFescBroadLoGNsixtyEight\%\text{--}\AddFescBroadHiGNsixtyEight\%$), with individual $2\sigma$ upper escape tails unconstrained in the two lower-S/N sources. In RUBIES-EGS-55604, the $[2500,3500]\;\mathrm{km\,s^{-1}}$ outer bin tightens the point escape upper bound to $\le \EGSfiftyfiveFescTemplateBroadOuterBinPct\%$, and un-deblended total fluxes still yield point upper bounds of $\le \EGSfiftyfiveFescTemplateTotalPct\%$ across $[1500,3500]\;\mathrm{km\,s^{-1}}$ and $\le \EGSfiftyfiveFescTemplateTotalOuterBinPct\%$ in $[2500,3500]\;\mathrm{km\,s^{-1}}$. Pure-hydrogen continuous opacity must therefore absorb $> \VsevenMinAbsConfEGSfiftyfivePct\%$ of scattered wing $\mathrm{H}\alpha$ photons in RUBIES-EGS-55604 at $97.5\%$ confidence ($> \VsevenMinAbsSBConfEGSfiftyfivePct\%$ with sideband covariance), while point lower bounds on minimum required wing absorption span $\VsevenMinAbsPtLoPct\%\text{--}\VsevenMinAbsPtHiPct\%$ across the three sources, with stronger absorption equally compatible.

\section{Conditional Near-Infrared Paschen Diagnostics}
\label{sec:paschen}

\subsection{Balmer-Constrained Forecast Ensembles and Optical Consistency Check}
\label{subsec:paschen_ensembles}

Optical Balmer wings leave regulated pure-hydrogen cocoons and stratified virial funnels nearly degenerate, yet the same mechanisms act differently on the near-infrared Paschen lines ($\mathrm{Pa}\beta\;\lambda 12822$ and $\mathrm{Pa}\alpha\;\lambda 18756$). To quantify this leverage at a fixed reference luminosity without tuning to Paschen data, we construct four $300$-draw \textit{conditional forecast ensembles} inside the Table~\ref{tab:models} prior domain, calibrated to satisfy the population width constraint of Section~\ref{subsec:m1_cone}:
\begin{enumerate}
\item \textit{Ionized LTE-continuum cocoon ($\mathcal{S}_{\mathrm{LTE}}^\ast$)}: $\tau_{\mathrm{es}} = 2.45\times 10^{\mathcal{N}(0,\,0.025^2)}$, $T_e \in [8500, 14500]\;\mathrm{K}$ (log-uniform), $\sigma_0 \in [160, 260]\;\mathrm{km\,s^{-1}}$, $\varepsilon_{\mathrm{cont},\mathrm{H}\beta} \in [\CalEpsHbLoUsed, 0.13]$ (log-uniform), $x_{\mathrm{H}^-} \in \{0, 0, 0.25, 0.55\}$, and $D_{0,\mathrm{src}} \in [7.5, 16]$, plus a paired $\bar{c}_N \equiv 1$ control.
\item \textit{Pure free--free cocoon ($\mathcal{S}_{\mathrm{ff}}^\ast$)}: Paired draw-by-draw with $\mathcal{S}_{\mathrm{LTE}}^\ast$ at identical $(\tau_{\mathrm{es}}, T_e, \sigma_0, \varepsilon_{\mathrm{cont},\mathrm{H}\beta}, D_{0,\mathrm{src}})$ in the pure free--free continuous-opacity limit ($x_{\mathrm{H}^-} = 0$).
\item \textit{Stratified virial funnel ($\mathcal{V}^\ast$)}: $\cos i \sim \mathrm{Unif}(0, \cos 62^\circ)$ ($i_{\min}=62^\circ$), $v_{\mathrm{K,in}} \sim \mathcal{N}(3100, 180^2)\;\mathrm{km\,s^{-1}}$ ($0/300$ clipped by Table~\ref{tab:models}), $R_{\mathrm{out}}/R_{\mathrm{in}} \in [20, 48]$ (log-uniform), $\gamma_{\mathrm{H}\alpha} \in [1.62, 1.88]$, $\gamma_{\mathrm{H}\beta} - \gamma_{\mathrm{H}\alpha} \in [0.20, 0.65]$, $\gamma_{\mathrm{Pa}\alpha} - \gamma_{\mathrm{H}\alpha} \in [0.02, 0.40]$, $\gamma_{\mathrm{Pa}\beta} - \gamma_{\mathrm{Pa}\alpha} \in [0, 0.15]$, $\beta_{\mathrm{turb}} \in [0.22, 0.34]$, and $D_{\mathrm{outer}} \in [10, 21]$, plus a power-law check $\mathcal{V}_{\mathrm{pl}}^\ast$.
\item \textit{Single-pass detached cascade screen ($\mathcal{SV}^\ast$)}: $\tau_{\mathrm{es}} = 2.25\times 10^{\mathcal{N}(0,\,0.020^2)}$, $T_e \in [10500, 13500]\;\mathrm{K}$ (log-uniform), $\sigma_{\mathrm{gas}} \in [220, 320]\;\mathrm{km\,s^{-1}}$, $\tau_{\mathrm{H}\beta,0} \in [4.0, 11.0]$ (log-uniform), $\epsilon_{\mathrm{th},4} \in [0.03, 0.15]$, and $D_{0,\mathrm{src}} \in [2.9, 4.8]$.
\end{enumerate}
Here $\mathcal{S}_{\mathrm{LTE}}^\ast$ and $\mathcal{S}_{\mathrm{ff}}^\ast$ operate in the continuum-only regime of Section~\ref{subsec:quantum_opacity} (negligible co-spatial bound-bound resonance), with the lower bound $\varepsilon_{\mathrm{cont},\mathrm{H}\beta} \ge \CalEpsHbLoUsed$ fixed prior to Paschen scoring so $\mathcal{S}_{\mathrm{ff}}^\ast$ retains $\ge 8$ detected draws ($\CalSFFdetCount$ realized) above a MIRI MRS $3\sigma$ flux threshold of $F(\mathrm{Pa}\alpha)/F(\mathrm{H}\alpha) = \PaschenFluxLimit$ for 2D/3D divergence estimation. All four ensembles draw $L_{\mathrm{Pa}\alpha,0}/L_{\mathrm{H}\beta,0} \sim \mathrm{Unif}(0.336, 0.75)$ with $L_{\mathrm{Pa}\beta,0}/L_{\mathrm{Pa}\alpha,0} = 0.485$, and emergent profiles are convolved with fiducial JWST grating resolutions ($\sigma_{\mathrm{LSF,NIRSpec}} = 127.3\;\mathrm{km\,s^{-1}}$ for $\mathrm{H}\beta, \mathrm{H}\alpha, \mathrm{Pa}\beta$; $\sigma_{\mathrm{LSF,MIRI}} = 47.1\;\mathrm{km\,s^{-1}}$ for $\mathrm{Pa}\alpha$).

Propagating all $300$ draws of each ensemble through the exact population width estimator of Section~\ref{subsec:m1_cone} and the $3$-source Balmer wing Fieller likelihood of Section~\ref{subsec:m3_wings} verifies optical self-consistency (Appendix~\ref{app:stats_sensitivity}, Table~\ref{tab:app_paschen_sens}). Noise-free fixed-$L_{\mathrm{H}\alpha}$ intrinsic $\mathrm{FWHM}_{\mathrm{sg}}$ dispersions are $\CalIntSigWSLTE\;\mathrm{dex}$ ($\mathcal{S}_{\mathrm{LTE}}^\ast$), $\CalIntSigWSFF\;\mathrm{dex}$ ($\mathcal{S}_{\mathrm{ff}}^\ast$), $\CalIntSigWV\;\mathrm{dex}$ ($\mathcal{V}^\ast$), and $\CalIntSigWSV\;\mathrm{dex}$ ($\mathcal{SV}^\ast$), all below the Section~\ref{subsec:m1_cone} $95\%$ intrinsic upper bound ($\rThree{\IntSigmaWcondUBDex}\;\mathrm{dex}$). Adding the per-source measurement errors of the $N=\NcleanJWST$ sample ($\rThree{\CalMeasSigmaWDex}\;\mathrm{dex}$ rms) yields median predicted observed conditional scatters of $\CalPredObsSigWSLTE\text{--}\CalPredObsSigWV\;\mathrm{dex}$, enclosing the measured $\rThree{\ObsSigmaWcondDex}\;\mathrm{dex}$ in all four cases (two-sided $p = \CalPredObsPvalMinAll\text{--}\CalPredObsPvalSFF$). On the $3$-source broad Balmer wings, these fixed reference-luminosity slices score $\Delta\ln p = \CalBacktestSLTEPri$ ($\mathcal{S}_{\mathrm{LTE}}^\ast$), $\CalBacktestSFFPri$ ($\mathcal{S}_{\mathrm{ff}}^\ast$), and $\CalBacktestVPri$ ($\mathcal{V}^\ast$) across $[1000,3500]\;\mathrm{km\,s^{-1}}$. Whereas the family-level grids of Section~\ref{subsec:m3_wings} tie within $<1\;\mathrm{nat}$ ($\MthreeBroadDeltaLogScont$ vs.\ $\MthreeBroadDeltaLogVfun$) by spanning higher-$\tau_{\mathrm{es}}$, heavily absorbed states needed by RUBIES-EGS-55604, a single narrow-$\tau_{\mathrm{es}}$ slice centered at $\tau_{\mathrm{es}} \simeq 2.45$ trades steepest-source wing curvature for population width tightness. Meanwhile, $\mathcal{V}^\ast$ matches the Section~\ref{subsec:m1_cone} covariance and Section~\ref{subsec:m3_wings} Balmer wings while its $R_{\mathrm{out}}/R_{\mathrm{in}} \in [20, 48]$ range requires the radial or core extension noted in Table~\ref{tab:summary} for single-line kurtosis, and $\mathcal{SV}^\ast$ provides an outer-wing-consistent cascade benchmark ($\Delta\ln p = \CalBacktestSVGuard$ on $[1500,3500]\;\mathrm{km\,s^{-1}}$ vs.\ $\CalBacktestSVPri$ with the inner shoulder).

\begin{figure*}[t!]
\centering
\includegraphics[width=\textwidth]{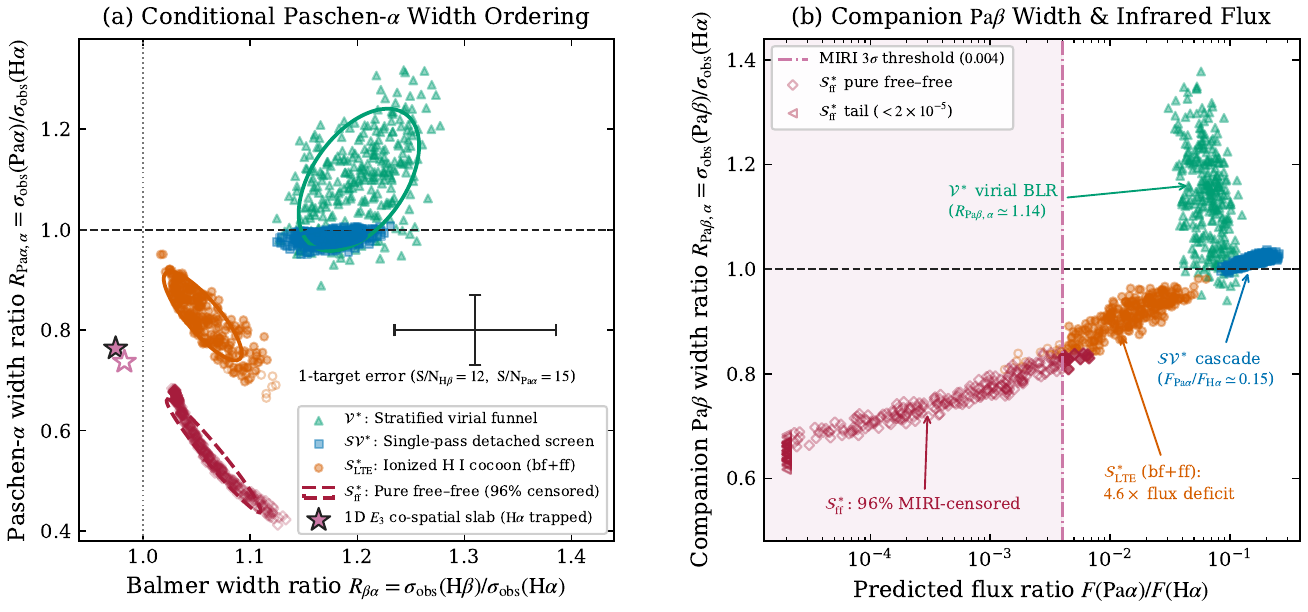}
\caption{Conditional near-infrared Paschen forecasts in instrument-convolved observable space ($\sigma_{\mathrm{LSF}} = 127.3\;\mathrm{km\,s^{-1}}$ for NIRSpec $\mathrm{H}\beta,\mathrm{H}\alpha,\mathrm{Pa}\beta$; $47.1\;\mathrm{km\,s^{-1}}$ for MIRI MRS $\mathrm{Pa}\alpha$; $300$ draws per ensemble). \textbf{(a)} Observed width-ratio plane $R_{\mathrm{Pa}\alpha,\alpha} = \sigma_{\mathrm{obs}}(\mathrm{Pa}\alpha)/\sigma_{\mathrm{obs}}(\mathrm{H}\alpha)$ vs.\ $R_{\beta\alpha} = \sigma_{\mathrm{obs}}(\mathrm{H}\beta)/\sigma_{\mathrm{obs}}(\mathrm{H}\alpha)$ for the baseline stratified virial funnel ($\mathcal{V}^\ast$), single-pass detached cascade screen ($\mathcal{SV}^\ast$), ionized $\mathrm{H\,\textsc{i}}$ LTE-continuum cocoon ($\mathcal{S}_{\mathrm{LTE}}^\ast$, $T_e \in [8500, 14500]\;\mathrm{K}$), and pure free--free cocoon ($\mathcal{S}_{\mathrm{ff}}^\ast$). Filled symbols and solid $1.65\sigma$ ellipses mark draws above $F(\mathrm{Pa}\alpha)/F(\mathrm{H}\alpha) \ge \PaschenFluxLimit$; open symbols mark MIRI-censored draws ($\CalSFFcensorPct\%$ of $\mathcal{S}_{\mathrm{ff}}^\ast$), while the dashed red ellipse shows the full $300$-draw $\mathcal{S}_{\mathrm{ff}}^\ast$ covariance. Purple stars show LSF-convolved 1D co-spatial slabs ($R_{\beta\alpha} < 1$); the cross marks single-target errors at $\mathrm{S/N}_{\mathrm{H}\beta}=12$, $\mathrm{S/N}_{\mathrm{Pa}\alpha}=15$ ($\pm\rThree{\PaschenErrBetaTwelve}$, $\pm\rThree{\PaschenErrAlphaFifteen}$), matching Table~\ref{tab:paschen_forecasts}. \textbf{(b)} Companion plane $R_{\mathrm{Pa}\beta,\alpha}$ vs.\ flux ratio $F(\mathrm{Pa}\alpha)/F(\mathrm{H}\alpha)$ ($\mathrm{Pa}\beta$ at NIRSpec resolution corresponds to the complementary $z \simeq 1.5\text{--}3.1$ multi-grating test; pink shading marks $< \PaschenFluxLimit$, and left-pointing triangles denote draws clipped at $\rSciOne{\PaschenFluxFloor}$). Sensitivity shifts under outer-weighted virial Paschen emission, cool $\mathrm{H}^-$ opacity, and repeated screen resonance are quantified in Section~\ref{subsec:paschen_sensitivity} and Table~\ref{tab:app_paschen_sens}.}
\label{fig:fig4}
\end{figure*}

\subsection{Baseline Width Hierarchies and Flux Decomposition}
\label{subsec:paschen_signatures}

Across the baseline conditional ensembles (Figure~\ref{fig:fig4} and Table~\ref{tab:paschen_forecasts}), the three model families separate cleanly in width ordering and infrared flux. For \textit{stratified virial funnels ($\mathcal{V}^\ast$)}, all draws exceed the MIRI detection limit with median $F(\mathrm{Pa}\alpha)/F(\mathrm{H}\alpha) = \CalVfunFpahaMed$, predicting Paschen lines broader than $\mathrm{H}\alpha$: $R_{\mathrm{Pa}\alpha,\alpha} = \CalVfunRpaDetMed$ ($90\%$ predictive interval $\CalVfunRpaDetLo\text{--}\CalVfunRpaDetHi$; power-law check $\CalVplRpaDetMed$) and $R_{\mathrm{Pa}\beta,\alpha} = \CalVfunRpbMed$.

For \textit{continuum-dominated ionized cocoons ($\mathcal{S}_{\mathrm{LTE}}^\ast$ and $\mathcal{S}_{\mathrm{ff}}^\ast$)}, rising Brackett and free--free continuous opacity strips high-order wings from $\mathrm{Pa}\alpha$ and $\mathrm{Pa}\beta$, pulling $R_{\mathrm{Pa}\alpha,\alpha}$ below unity and suppressing infrared line flux. In $\mathcal{S}_{\mathrm{LTE}}^\ast$, $\CalSLTEdetPct\%$ of draws exceed $\PaschenFluxLimit$, with full-ensemble median $F(\mathrm{Pa}\alpha)/F(\mathrm{H}\alpha) = \CalSLTEfpahaMed$ ($\CalVirialToLTEFlux\times$ below $\mathcal{V}^\ast$), $R_{\mathrm{Pa}\alpha,\alpha}^{\mathrm{det}} = \CalSLTErpaDetMed$ ($\CalSLTErpaDetLo\text{--}\CalSLTErpaDetHi$; $\bar{c}_N \equiv 1$ gives $\CalSLTEcbarOneRpaDetMed$), and $R_{\mathrm{Pa}\beta,\alpha} = \CalSLTErpbMed$. Decomposing the $\CalVirialToLTEFlux\times$ flux deficit attributes $\CalFluxSLTETransFactor\times$ to continuous-opacity transport suppression ($f_{\mathrm{esc},\mathrm{Pa}\alpha}/f_{\mathrm{esc},\mathrm{H}\alpha} = \CalFluxSLTETransMed$) and $\CalFluxIntRatioVoverS\times$ to the higher intrinsic $D_{0,\mathrm{src}}$ required to match core Balmer decrements after continuous $\mathrm{H}\alpha$ attenuation. In the pure free--free limit $\mathcal{S}_{\mathrm{ff}}^\ast$, $\lambda^3$ absorption censors $\CalSFFcensorPct\%$ of draws below $\PaschenFluxLimit$ (full-ensemble median $\CalSFFfpahaMed$), making MIRI non-detection the primary discriminant; the detected $\CalSFFdetPct\%$ tail ($\CalSFFdetCount/300$ draws, conditional median flux ratio $\CalSFFfpahaDetMed$) has a conditional median width ratio of $R_{\mathrm{Pa}\alpha,\alpha}^{\mathrm{det}} = \CalSFFrpaDetMed$.

For \textit{single-pass detached cascade screens ($\mathcal{SV}^\ast$)}, all draws are bright ($F(\mathrm{Pa}\alpha)/F(\mathrm{H}\alpha) = \CalSVdetFpahaMed$) with width ratios locked near unity ($R_{\mathrm{Pa}\alpha,\alpha} = \CalSVdetRpaDetMed$, $90\%$ interval $\CalSVdetRpaDetLo\text{--}\CalSVdetRpaDetHi$; $R_{\mathrm{Pa}\beta,\alpha} = \CalSVdetRpbMed$). This elevated flux ratio combines a lower intrinsic pre-cascade Balmer decrement ($D_{0,\mathrm{src}} \in [2.9, 4.8]$, median intrinsic $L_{\mathrm{Pa}\alpha,0}/L_{\mathrm{H}\alpha,0} = \CalFluxSVIntMed$) with a $\CalFluxSVBoostFactor\times$ single-pass $4\to 3$ radiative cascade boost, which adds narrow-core $\mathrm{Pa}\alpha$ and $\mathrm{H}\alpha$ energy in the Rydberg ratio $E_{\mathrm{Pa}\alpha}/E_{\mathrm{H}\alpha} = 7/20 = 0.35$.

\begin{deluxetable*}{lccccccccc}
\tabletypesize{\scriptsize}
\setlength{\tabcolsep}{3.0pt}
\tablecaption{Conditional Paschen Predictions and Finite-Sample Discriminability ($\mathrm{S/N}_{\mathrm{Pa}\alpha}=15$, $\mathrm{S/N}_{\mathrm{H}\beta}=12$, shared $\sigma_{\mathrm{cal}}=0.10\;\mathrm{dex}$)\label{tab:paschen_forecasts}}
\tablewidth{0pt}
\tablehead{
\colhead{Model Pair} & \colhead{$R_{\mathrm{Pa}\alpha,\alpha}^{\mathrm{det}}$} & \colhead{$F_{\mathrm{Pa}\alpha}/F_{\mathrm{H}\alpha}$} & \colhead{Det.} & \colhead{2D Widths} & \colhead{3D ($0.10\;\mathrm{dex}$)} & \multicolumn{2}{c}{$N_{\mathrm{targ}}=1$} & \multicolumn{2}{c}{$N_{\mathrm{targ}}=3$ / $5$} \\
\cline{7-8} \cline{9-10}
\colhead{($\mathcal{M}_1 \parallel \mathcal{M}_2$)} & \colhead{(Det.\ Med., $\mathcal{M}_1$)} & \colhead{(All-Draw Med.)} & \colhead{($\%$)} & \colhead{$D_{\mathrm{KL}}^{\mathrm{mix}}$ / $\mathrm{BC}$} & \colhead{$D_{\mathrm{KL}}^{\mathrm{mix}}$ (nats)} & \colhead{Med.\ $\Delta\ln\mathrm{BF}$} & \colhead{$P(>5)$} & \colhead{Med.\ $\Delta\ln\mathrm{BF}$} & \colhead{$P(>5)$}
}
\startdata
$\mathcal{S}_{\mathrm{LTE}}^\ast \parallel \mathcal{V}^\ast$ & $\CalSLTErpaDetMed$ & $\CalSLTEfpahaMed$ & $\CalSLTEdetPct$ & $\rTwo{\CalSLTEvsVTwoDMixKL}$ / $\rThree{\CalSLTEvsVTwoDMixBC}$ & $\rOne{\CalSLTEvsVThreeDCalTenMixKL}$ & $\CalBFSLTEVOneMed$ & $\CalBFSLTEVOnePfivePct\%$ & $\CalBFSLTEVThreeMed$ / $\CalBFSLTEVFiveMed$ & $\CalBFSLTEVThreePfivePct\%$ / $\CalBFSLTEVFivePfivePct\%$ \\
$\mathcal{V}^\ast \parallel \mathcal{S}_{\mathrm{LTE}}^\ast$ & $\CalVfunRpaDetMed$ & $\CalVfunFpahaMed$ & $100$ & --- & --- & $\CalBFVSLTEOneMed$ & $\CalBFVSLTEOnePfivePct\%$ & $\CalBFVSLTEThreeMed$ / $\CalBFVSLTEFiveMed$ & $\CalBFVSLTEThreePfivePct\%$ / $\CalBFVSLTEFivePfivePct\%$ \\
$\mathcal{S}_{\mathrm{ff}}^\ast \parallel \mathcal{V}^\ast$\tablenotemark{a} & $\CalSFFrpaDetMed$ & $\CalSFFfpahaMed$ & $\CalSFFdetPct$ & $\rOne{\CalSFFvsVTwoDMixKL}$ / $\rThree{\CalSFFvsVTwoDMixBC}$ & $\rOne{\CalSFFvsVThreeDCalTenMixKL}$ & --- & --- & --- & --- \\
$\mathcal{SV}^\ast \parallel \mathcal{S}_{\mathrm{LTE}}^\ast$ & $\CalSVdetRpaDetMed$ & $\CalSVdetFpahaMed$ & $100$ & $\rTwo{\CalSVvsSLTETwoDMixKL}$ / $\rThree{\CalSVvsSLTETwoDMixBC}$ & $\rOne{\CalSVvsSLTEThreeDCalTenMixKL}$ & $\CalBFSVSLTEOneMed$ & $\CalBFSVSLTEOnePfivePct\%$ & $\CalBFSVSLTEThreeMed$ / $\CalBFSVSLTEFiveMed$ & $\CalBFSVSLTEThreePfivePct\%$ / $\CalBFSVSLTEFivePfivePct\%$ \\
$\mathcal{SV}^\ast \parallel \mathcal{V}^\ast$ & $\CalSVdetRpaDetMed$ & $\CalSVdetFpahaMed$ & $100$ & $\rTwo{\CalSVvsVTwoDMixKL}$ / $\rThree{\CalSVvsVTwoDMixBC}$ & $\rTwo{\CalSVvsVThreeDCalTenMixKL}$ & $\CalBFSVVOneMed$ & $\CalBFSVVOnePfivePct\%$ & $\CalBFSVVThreeMed$ / $\CalBFSVVFiveMed$ & $\CalBFSVVThreePfivePct\%$ / $\CalBFSVVFivePfivePct\%$ \\
$\mathcal{V}^\ast \parallel \mathcal{SV}^\ast$ & $\CalVfunRpaDetMed$ & $\CalVfunFpahaMed$ & $100$ & --- & --- & $\CalBFVSVOneMed$ & $\CalBFVSVOnePfivePct\%$ & $\CalBFVSVThreeMed$ / $\CalBFVSVFiveMed$ & $\CalBFVSVThreePfivePct\%$ / $\CalBFVSVFivePfivePct\%$ \\
\enddata
\tablecomments{Columns~3 and~4 report full-ensemble ($300$-draw) medians of $F_{\mathrm{Pa}\alpha}/F_{\mathrm{H}\alpha}$ and detection fractions above $F_{\mathrm{Pa}\alpha}/F_{\mathrm{H}\alpha} \ge \PaschenFluxLimit$. Column~2 ($R_{\mathrm{Pa}\alpha,\alpha}^{\mathrm{det}}$), 2D/3D empirical-mixture $D_{\mathrm{KL}}^{\mathrm{mix}}$ and Bhattacharyya overlap $\mathrm{BC}$, and finite-sample $\Delta\ln\mathrm{BF}$ statistics are conditioned on detected draws under baseline noise $(\sigma_{R_{\beta\alpha}}, \sigma_{R_{\mathrm{Pa}\alpha,\alpha}}, \sigma_{\log_{10}F,\mathrm{stat}}) = (\rThree{\PaschenErrBetaTwelve}, \rThree{\PaschenErrAlphaFifteen}, 0.16/\ln 10)$ plus a shared NIRSpec--MIRI zero-point offset $\sigma_{\mathrm{cal}} = 0.10\;\mathrm{dex}$ ($4000$ simulated experiments under $\mathcal{M}_1$). Gaussian vs.\ mixture comparisons at $\sigma_{\mathrm{cal}} = 0.00$ and $0.10\;\mathrm{dex}$, multi-target scaling, and $\bar{c}_N \equiv 1$ / $\mathcal{V}_{\mathrm{pl}}^\ast$ controls appear in Appendix~\ref{app:stats_sensitivity} (Table~\ref{tab:app_paschen_multi}).}
\tablenotetext{a}{In $\mathcal{S}_{\mathrm{ff}}^\ast$, $\CalSFFcensorPct\%$ of draws fall below $\PaschenFluxLimit$ (all-draw median $\CalSFFfpahaMed$) versus $0\%$ in $\mathcal{V}^\ast$ and $\mathcal{SV}^\ast$, so MIRI non-detection is the primary discriminant; $R_{\mathrm{Pa}\alpha,\alpha}^{\mathrm{det}}$ and 2D/3D $D_{\mathrm{KL}}^{\mathrm{mix}}$ evaluate the detected $\CalSFFdetPct\%$ tail ($\CalSFFdetCount/300$ draws, detected-tail median flux ratio $\CalSFFfpahaDetMed$).}
\end{deluxetable*}

\subsection{Sensitivity to Radial Emissivity, Cool \texorpdfstring{$\mathrm{H}^-$}{H-} Opacity, and Repeated Resonance}
\label{subsec:paschen_sensitivity}

The baseline separation in Figure~\ref{fig:fig4} relies on virial Paschen radial weighting, ionized $\mathrm{H\,\textsc{i}}$-dominated cocoon opacity, and single-pass screen transfer. Holding the optical Balmer profiles identical in the virial radial-emissivity tests, we evaluate how relaxing each assumption shifts the Paschen forecast (Table~\ref{tab:app_paschen_sens}):
\begin{enumerate}
\item \textit{Virial radial emissivity $W_{\mathrm{Pa}\alpha}(r)$}: Assigning $\mathrm{Pa}\alpha$ the same radial weight as $\mathrm{H}\beta$ (the optically thin shared $n=4$ limit) raises the virial median to $R_{\mathrm{Pa}\alpha,\alpha} = \CalVirialSameNFourRpaMed$ ($\CalVirialSameNFourRpaLo\text{--}\CalVirialSameNFourRpaHi$). Setting $W_{\mathrm{Pa}\alpha} = W_{\mathrm{H}\alpha}$ gives an intrinsic ratio of unity, while differential NIRSpec vs.\ MIRI LSF convolution places the observed median slightly below unity at $\CalVirialEqualHaRpaMed$ ($90\%$ interval $\CalVirialEqualHaRpaLo\text{--}\CalVirialEqualHaRpaHi$), matching $\mathcal{SV}^\ast$ in width while staying well above $\mathcal{S}_{\mathrm{LTE}}^\ast$ in both width and flux. Motivated by local AGN with narrower Paschen than Balmer lines \citep{Landt2008}, weighting $\mathrm{Pa}\alpha$ toward larger radii ($\gamma_{\mathrm{Pa}\alpha} = \gamma_{\mathrm{H}\alpha} - 0.30$) pulls the intrinsic and median observed virial width ratio substantially below unity ($R_{\mathrm{Pa}\alpha,\alpha} = \CalVirialOuterRpaMed$, $90\%$ interval $\CalVirialOuterRpaLo\text{--}\CalVirialOuterRpaHi$); even then, its unattenuated flux ratio ($F_{\mathrm{Pa}\alpha}/F_{\mathrm{H}\alpha} = \CalVfunFpahaMed$) stays $\CalVirialToLTEFlux\times$ above $\mathcal{S}_{\mathrm{LTE}}^\ast$.
\item \textit{Cool $\mathrm{H}^-$-dominated cocoons ($T_e \lesssim 6000\;\mathrm{K}$)}: In our ionized ensemble ($T_e \ge 8500\;\mathrm{K}$), $\kappa_{\mathrm{cont}}(\mathrm{Pa}\alpha) > \kappa_{\mathrm{cont}}(\mathrm{H}\alpha)$ everywhere. In a cool photosphere at $T_e = 5000\text{--}6500\;\mathrm{K}$ with strong $\mathrm{H}^-$ dominance ($x_{\mathrm{H}^-} = 0.70\text{--}0.85$), the $1.6419\;\mu\mathrm{m}$ photodetachment cutoff reverses the opacity ordering ($\kappa_{\mathrm{Pa}\alpha} < \kappa_{\mathrm{H}\alpha}$) in $\ExtCoolHminusInvPct\%$ of draws, raising the cocoon forecast to $R_{\mathrm{Pa}\alpha,\alpha} = \ExtCoolHminusRpaMed$ ($\ExtCoolHminusRpaLo\text{--}\ExtCoolHminusRpaHi$) and $F_{\mathrm{Pa}\alpha}/F_{\mathrm{H}\alpha} = \ExtCoolHminusFpahaMed$, overlapping the virial zone. In Saha equilibrium at $\tau_{\mathrm{es}}=2.5$, however, reaching $f_{\mathrm{H}^-} \ge 0.70$ at $6000\;\mathrm{K}$ requires $n_e \ge \VsevenCoolSixKneEleven\times 10^{11}\;\mathrm{cm^{-3}}$ ($x_e \le \VsevenCoolSixKxe$), driving $\varepsilon_{\mathrm{cont},\mathrm{H}\beta} \ge \VsevenCoolSixKepsHb$ into an absorption-dominated regime. At $5000\;\mathrm{K}$, $n_e = 10^{10}\;\mathrm{cm^{-3}}$ still yields $\varepsilon_{\mathrm{cont},\mathrm{H}\beta} = \VsevenCoolFiveKGridEpsHb$ ($f_{\mathrm{H}^-} = \VsevenCoolFiveKGridFhm$, $x_e = \VsevenCoolFiveKGridXeThree\times 10^{-3}$); lowering the continuous $f_{\mathrm{H}^-} = 0.70$ threshold to $\varepsilon_{\mathrm{cont},\mathrm{H}\beta} = \VsevenCoolFiveKContEpsHb$ requires $n_e = \VsevenCoolFiveKContNeNine\times 10^9\;\mathrm{cm^{-3}}$ ($x_e = \VsevenCoolFiveKContXe$), where maintaining $\tau_{\mathrm{es}} = 2.5$ demands a Compton-thick total hydrogen column $N_{\mathrm{H}} = \VsevenCoolFiveKContNHtwentysix\times 10^{26}\;\mathrm{cm^{-2}}$ across $\Delta R = \VsevenCoolFiveKContDRfifteen\times 10^{15}\;\mathrm{cm}$. Furthermore, across $5000\text{--}6000\;\mathrm{K}$, $f_{\mathrm{H}^-} \ge 0.70$ restricts $\eta_{\mathrm{H}\alpha} \le \VsevenCoolEtaHaBound$, which requires $\ge \VsevenCoolMinAbsHalfPct\%$ $\mathrm{H}\alpha$ wing absorption to halve $D_W/D_{\mathrm{core}}$ via Equation~\eqref{eq:escape_bound}, and demands $\tau_{\mathrm{es}} \gtrsim 3.5\text{--}4.5$ to offset lower $\Delta v_{\mathrm{1sc}}$.
\item \textit{Repeated internal resonance in a detached neutral screen}: Solving exact 1D $E_3$ complete-frequency-redistribution transfer inside a pure-neutral ($\tau_{\mathrm{es}} = 0$) detached screen at $\tau_{\mathrm{H}\beta,0} = 8$ ($\tau_{\mathrm{H}\alpha,0} = 58$) preserves $R_{\beta\alpha}^{\mathrm{obs}} = \ExtNeutralRepEightRba > 1$, but shifts the Paschen signature substantially from the single-pass operator ($R_{\mathrm{Pa}\alpha,\alpha} = \ExtNeutralSingleEightRpaa$, $F_{\mathrm{Pa}\alpha}/F_{\mathrm{H}\alpha} = \ExtNeutralSingleEightFpaha$) to narrower $\mathrm{Pa}\alpha$ ($R_{\mathrm{Pa}\alpha,\alpha} = \ExtNeutralRepEightRpaa$) and stronger flux boosting ($F_{\mathrm{Pa}\alpha}/F_{\mathrm{H}\alpha} = \ExtNeutralRepEightFpaha$). Multiple $\mathrm{H}\beta$ absorptions drive near-complete core conversion while $\tau_{\mathrm{H}\alpha,0} = 58$ resonantly diffuses escaping core $\mathrm{H}\alpha$ photons out to $\pm\sigma_{\mathrm{gas}}\sqrt{2\ln\tau_{\mathrm{H}\alpha,0}}$, leaving optically thin $\mathrm{Pa}\alpha$ narrow \citep{Chang2026}.
\end{enumerate}

Joint Paschen width and flux measurements thus separate continuum-dominated ionized $\mathrm{H\,\textsc{i}}$ cocoons, centrally stratified virial funnels, and detached cascade screens, while distinguishing cool $\mathrm{H}^-$ photospheres and repeated-resonance screens through their multi-line signatures.

\subsection{Information Gain, Success Probabilities, and JWST Strategy}
\label{subsec:jwst_strategy}

Combining NIRSpec ($\mathrm{H}\beta, \mathrm{H}\alpha$) with MIRI MRS ($\mathrm{Pa}\alpha$) introduces cross-instrument flux-stitching systematics \citep[cf.\ NIRSpec--MIRI photometric alignment in][]{Iani2026}, which we parameterize by a shared zero-point uncertainty $\sigma_{\mathrm{cal}}$ scanned across $0.00\text{--}0.15\;\mathrm{dex}$. Table~\ref{tab:paschen_forecasts} reports empirical-mixture Kullback--Leibler divergences $D_{\mathrm{KL}}^{\mathrm{mix}}$ alongside finite-sample median log-Bayes factors and threshold probabilities $P(\Delta\ln\mathrm{BF} > 5)$ under a representative shared offset $\sigma_{\mathrm{cal}} = 0.10\;\mathrm{dex}$ across $N_{\mathrm{targ}} = 1, 3, 5$ targets.

For separating ionized cocoons ($\mathcal{S}_{\mathrm{LTE}}^\ast$) from baseline virial funnels ($\mathcal{V}^\ast$), calibration-free 2D widths already give $D_{\mathrm{KL}}^{\mathrm{mix}} = \rTwo{\CalSLTEvsVTwoDMixKL}\;\mathrm{nats}$ ($\mathrm{BC} = \rThree{\CalSLTEvsVTwoDMixBC}$), rising to $\rOne{\CalSLTEvsVThreeDCalTenMixKL}\;\mathrm{nats}$ in 3D at $\sigma_{\mathrm{cal}} = 0.10\;\mathrm{dex}$. In finite-sample realizations, a single detected target achieves $\Delta\ln\mathrm{BF} > 5$ in $\CalBFSLTEVOnePfivePct\%$ (if $\mathcal{S}_{\mathrm{LTE}}^\ast$ is true) to $\CalBFVSLTEOnePfivePct\%$ (if $\mathcal{V}^\ast$ is true) of draws, rising to $\CalBFSLTEVThreePfivePct\%$ across $N_{\mathrm{targ}} = 3$ targets. Separating single-pass cascade screens ($\mathcal{SV}^\ast$) from $\mathcal{V}^\ast$ is more demanding: a single target reaches $\Delta\ln\mathrm{BF} > 5$ in only $\CalBFSVVOnePfivePct\%\text{--}\CalBFVSVOnePfivePct\%$ of realizations, growing to $\CalBFSVVThreePfivePct\%\text{--}\CalBFVSVThreePfivePct\%$ at $N_{\mathrm{targ}} = 3$ and $\CalBFSVVFivePfivePct\%\text{--}\CalBFVSVFivePfivePct\%$ at $N_{\mathrm{targ}} = 5$.

Flux censoring directly shapes optimal JWST survey design. At a fixed MIRI exposure depth yielding a $3\sigma$ threshold of $F(\mathrm{Pa}\alpha)/F(\mathrm{H}\alpha) = \PaschenFluxLimit$, the median $\mathcal{S}_{\mathrm{LTE}}^\ast$ draw ($\CalSLTEfpahaMed$) reaches $\mathrm{S/N} \simeq \CalFixedDepthSNRLTEAll$ ($\CalFixedDepthSNRLTE$ among detected draws), and the detected $\mathcal{S}_{\mathrm{ff}}^\ast$ tail sits near $\mathrm{S/N} \simeq \CalFixedDepthSNRFF$, whereas $\mathcal{V}^\ast$ and $\mathcal{SV}^\ast$ exceed $\mathrm{S/N} \gtrsim \CalFixedDepthSNRVAll$. Reaching $\mathrm{S/N}_{\mathrm{Pa}\alpha} \approx 15$ for width measurements on absorbed cocoons therefore favors a \textit{two-stage observing strategy}: (1) a MIRI MRS screening integration reaching $F(\mathrm{Pa}\alpha)/F(\mathrm{H}\alpha)_{3\sigma} = \PaschenFluxLimit$ on bright $z \simeq 3\text{--}5.5$ LRDs ($\mathrm{Pa}\alpha$ in Channels~1--3, $7.5\text{--}12.2\;\mu\mathrm{m}$), where non-detections immediately disfavor unattenuated $\mathcal{V}^\ast$ and $\mathcal{SV}^\ast$ while pointing to strong free--free absorption; followed by (2) deeper MIRI integrations to $\mathrm{S/N} \approx 15$ on detected targets. At lower redshift ($z \simeq 1.5\text{--}3.1$), pairing NIRSpec G235M/H for $\mathrm{H}\alpha$ with G395M/H for $\mathrm{Pa}\beta$, as demonstrated in GN-28074 at $z=2.26$ \citep{Juodzbalis2024,Brazzini2025}, eliminates NIRSpec--MIRI zero-point offsets altogether and provides an independent $\mathrm{Pa}\beta$ width test.

\section{Discussion and Conclusions}
\label{sec:discussion}

\subsection{Hierarchy of Constraints and Surviving Regimes}
\label{subsec:synthesis}

Table~\ref{tab:summary} organizes our theoretical bounds and JWST tests by their sensitivity to modeling assumptions. The most assumption-light results are geometric and atomic: clumping cannot reduce $4\pi$-averaged unscattered core escape below $\exp(-\langle\tau\rangle)$, spherical escape orders remain super-Poisson, and pure-hydrogen Balmer continuous opacity ratios stay within $\PureHetaMin \le \eta \le \PureHetaMax$. Likewise, the $\NcleanJWST$-source population covariance directly rules out cocoons whose line widths and equivalent widths are driven solely by $\tau_{\mathrm{es}}$ and $T_e$ scatter at fixed intrinsic line-to-continuum ratio.

\begin{deluxetable*}{>{\raggedright\arraybackslash}p{3.3cm}>{\raggedright\arraybackslash}p{2.3cm}>{\raggedright\arraybackslash}p{2.3cm}>{\raggedright\arraybackslash}p{2.6cm}>{\raggedright\arraybackslash}p{2.6cm}>{\raggedright\arraybackslash}p{2.6cm}}
\tabletypesize{\scriptsize}
\setlength{\tabcolsep}{2.6pt}
\tablecaption{Summary of Theoretical Constraints and JWST Diagnostic Status Across Physical Realizations\label{tab:summary}}
\tablewidth{0pt}
\tablehead{
\colhead{Diagnostic / Constraint} & \colhead{Constrained $4\pi$ /} & \colhead{Tested Off-Axis} & \colhead{Regulated Ionized} & \colhead{Stratified Virial} & \colhead{Detached $n=2$} \\
\colhead{} & \colhead{Co-Spatial Cocoon} & \colhead{Occluded Cavity} & \colhead{Cocoon ($\mathcal{S}_{\mathrm{LTE}}^\ast / \mathcal{S}_{\mathrm{ff}}^\ast$)} & \colhead{Funnel ($\mathcal{V}^\ast$)} & \colhead{Cascade Screen ($\mathcal{SV}^\ast$)}
}
\startdata
Core escape \& tested Stokes cavities (\S\ref{sec:geometry}) & Pass ($N=0$ core) & Fails tested window\tablenotemark{a} & Pass ($N=0$ core) & Not applicable\tablenotemark{b} & Pass ($N=0$ core) \\
Contiguous $\mathrm{H}\alpha$ trapping ($R_{\beta\alpha}\ge 1$; \S\ref{subsec:multilevel}) & Fails tested slabs\tablenotemark{c} & Not applicable & Assumed (continuum-only)\tablenotemark{c} & Not applicable & Pass (decoupled, $f_{\mathrm{ov}}<\ExtSlabOverlapFcross$)\tablenotemark{c} \\
$N=\NcleanJWST$ width--EW covariance (\S\ref{subsec:m1_cone}) & Rejected ($p=\ScospPval$)\tablenotemark{d} & Not applicable & Pass ($\sigma_{\log\tau}\le \rTwo{\CocoonPureTauUBRepDex}\text{--}\rTwo{\CocoonJointWorstTauDex}$ + $f_{\mathrm{cov}}$) & Pass & Pass ($\sigma_{\log\tau}\le \rTwo{\CocoonPureTauUBRepDex}\text{--}\rTwo{\CocoonJointWorstTauDex}$ + $f_{\mathrm{cov}}$) \\
$N=20$ window $\sigma(V)$ curve (\S\ref{subsec:m2_windows}) & Pass & Not applicable & Pass & Pass & Pass \\
$N=20/\NcleanJWST$ catalog 2G/1G kurtosis (\S\ref{subsec:m2_windows}) & Pass & Not applicable & Pass & Requires extension\tablenotemark{e} & Disfavored (excess spike) \\
$N=3$ broad Balmer wings (\S\ref{subsec:m3_wings}) & Depends on $\varepsilon_{\mathrm{cont}}$\tablenotemark{f} & Not applicable & Pass (family ${\MthreeBroadDeltaLogScont}$; slice ${\CalBacktestSLTEPri}/{\CalBacktestSFFPri}$)\tablenotemark{f} & Pass (family ${\MthreeBroadDeltaLogVfun}$; slice ${\CalBacktestVPri}$) & Outer wing / shoulder lag\tablenotemark{g} \\
\hline
Conditional JWST $\mathrm{Pa}\alpha$ forecast (\S\ref{sec:paschen}) & --- & --- & Narrow ($R_{\mathrm{Pa}\alpha,\alpha}\simeq 0.7\text{--}0.8$), IR-absorbed ($\CalSFFcensorPct\%$ ff cens.)\tablenotemark{h} & Broad ($R_{\mathrm{Pa}\alpha,\alpha}\simeq 1.1$), unattenuated ($F\simeq \rTwo{\CalVfunFpahaMed}$)\tablenotemark{h} & Single-pass $\simeq 1.0$, $F\simeq \rTwo{\CalSVdetFpahaMed}$; repeated res.\ $\simeq 0.7$, $F\simeq \rTwo{\ExtNeutralRepEightFpaha}$ \\
\enddata
\tablenotetext{a}{Evaluated for the $\theta_{\mathrm{c}}=30^\circ$ polar mirror ($P_{\mathrm{lin}} = \PolarMirPlinThirtyFivePct\%\text{--}\PolarMirPlinNinetyPct\%$) and baffled cavity ($\mathrm{FWHM}_{\mathrm{actual}} = \CavityZeroActualKms\text{--}\CavityHighActualKms\;\mathrm{km\,s^{-1}}$); pole-on axisymmetric rings can cancel net Stokes $(Q,U)$.}
\tablenotetext{b}{Virial kinematics do not rely on thermal electron scattering; continuum/line polarization in funnels depends on dust/electron scattering geometry \citep{MadauPol2026}.}
\tablenotetext{c}{Tested contiguous 1D $E_3$ slabs ($\tau_{\mathrm{es}}=3, \tau_{\mathrm{H}\beta,0}=8$) give $R_{\beta\alpha} = \SlabJradRba\text{--}\SlabDetachedRba < 1$, and the fixed-state decoupled overlap scan crosses unity at $f_{\mathrm{ov}} \simeq \ExtSlabOverlapFcross$. Continuum-only templates $\mathcal{S}_{\mathrm{LTE}}^\ast/\mathcal{S}_{\mathrm{ff}}^\ast$ neglect co-spatial bound-bound resonance, requiring sub-LTE $b_{2,3}\ll 1$ or narrow thermal cores $\sigma_{\mathrm{D}}\ll\Delta v_{\mathrm{1sc}}$ (\S\ref{subsec:quantum_opacity}).}
\tablenotetext{d}{Applies to fixed intrinsic line-to-continuum ratio driven solely by $(\tau_{\mathrm{es}}, T_e)$ scatter.}
\tablenotetext{e}{Minimal thin-ring virial ensemble underpredicts catalog 2G/1G scatter ($\rThree{\MtwoVfunnelSwitchLo}\text{--}\rThree{\MtwoVfunnelSwitchHi}\;\mathrm{dex}$ vs.\ $\rThree{\SwitchCatalogTwentyMedianDex}\;\mathrm{dex}$), requiring broader radial leverage ($R_{\mathrm{out}}/R_{\mathrm{in}}\gtrsim 50$) or a low-velocity core \citep{MadauWings2026}.}
\tablenotetext{f}{Achromatic ($\varepsilon_{\mathrm{cont}}=0$) cocoons fail the wing decline; family-level continuous absorption ties $\mathcal{V}_{\mathrm{funnel}}$ (${\MthreeBroadDeltaLogScont}$ vs.\ ${\MthreeBroadDeltaLogVfun}$) by spanning higher-$\tau_{\mathrm{es}}$ states across luminosity, whereas fixed-$L_{\mathrm{H}\alpha}$ forecast slices ($\mathcal{S}_{\mathrm{LTE}}^\ast/\mathcal{S}_{\mathrm{ff}}^\ast$) score ${\CalBacktestSLTEPri}/{\CalBacktestSFFPri}$ vs.\ ${\CalBacktestVPri}$ for $\mathcal{V}^\ast$ (Table~\ref{tab:app_paschen_sens}).}
\tablenotetext{g}{Sharp-core cascade fails $[1000,1500]\;\mathrm{km\,s^{-1}}$ ($\Delta\ln p = \MthreeBroadDeltaLogSVcas$); the widened $\mathcal{SV}^\ast$ ensemble scores $\CalBacktestSVPri$ on $[1000,3500]\;\mathrm{km\,s^{-1}}$ (trailing $\mathcal{V}^\ast$ at $\CalBacktestVPri$) while scoring $\CalBacktestSVGuard$ on $[1500,3500]\;\mathrm{km\,s^{-1}}$.}
\tablenotetext{h}{Ionized $\mathcal{S}_{\mathrm{LTE}}^\ast$ ($T_e \in [8500, 14500]\;\mathrm{K}$) and centrally stratified $\mathcal{V}^\ast$ baselines; cool $\mathrm{H}^-$ cocoons ($T_e \lesssim 6000\;\mathrm{K}$) and outer-weighted virial Paschen emission modify these zones as quantified in Table~\ref{tab:app_paschen_sens}.}
\end{deluxetable*}

Profile shapes and Paschen forecasts depend more directly on the spatial structure of the line-emitting region. Single-zone, untuned cocoons fail the joint JWST tests, yet thermal electron scattering survives in a restricted continuum-dominated regime ($\mathcal{S}_{\mathrm{cov}}^\ast$). In this regime, the gas must be ionized ($T_e \gtrsim 8500\;\mathrm{K}$, $n_e \sim 10^{11}\;\mathrm{cm^{-3}}$) with sub-LTE excitation $b_{2,3} \ll 1$ or near-thermal atomic widths $\sigma_{\mathrm{D}} \ll \Delta v_{\mathrm{1sc}}$ so co-spatial $n=2$ $\mathrm{H}\alpha$ trapping does not invert $R_{\beta\alpha}$. Conditional Thomson-depth scatter at our representative state must stay within $\le \rThree{\CocoonPureTauUBRepDex}\;\mathrm{dex}$ for pure-$\tau_{\mathrm{es}}$ variation, or $\le \rThree{\CocoonJointWorstTauDex}\;\mathrm{dex}$ with compensating $T_e$ scatter ($\rTwo{\CocoonJointGridLoDex}\text{--}\rTwo{\CocoonJointGridHiDex}\;\mathrm{dex}$ across the grid). An independent continuum-dilution factor ($f_{\mathrm{cov}}$) is also needed to decouple equivalent-width scatter from line width. Flattening the Balmer wings further requires strong continuous wing absorption, with smooth-template, positivity-conditioned point lower bounds of $\VsevenMinAbsPtLoPct\%\text{--}\VsevenMinAbsPtHiPct\%$ across our three dual-line targets ($> \VsevenMinAbsConfEGSfiftyfivePct\%$ at $97.5\%$ confidence in RUBIES-EGS-55604). By comparison, stratified virial funnels ($\mathcal{V}^\ast$) match the population covariance and fit velocity-resolved Balmer wings equally well at the family level, provided radial emissivity spans a wide dynamic range or includes a low-velocity core to reproduce single-line kurtosis. Detached cascade screens ($\mathcal{SV}^\ast$) require geometric decoupling from the scattering core in our static slab benchmarks and trail across the $[1000,1500]\;\mathrm{km\,s^{-1}}$ Balmer shoulder unless smoothed by broader screen kinematics or multiphase structure.

\subsection{Black Hole Mass Implications and Falsifiability}
\label{subsec:bh_falsify}

Because regulated ionized cocoons and stratified virial funnels reproduce existing optical Balmer observations equally well at the family level, optical line profiles alone cannot settle the LRD black hole mass debate \citep{Rusakov2026,Madau2026,Wang2026a}. Spatially resolved dynamical masses can break this degeneracy in rare strongly lensed systems such as A2744-QSO1 \citep{Zou2026}, while near-infrared Paschen spectroscopy offers a general test across the unlensed LRD population. Measuring broad, unattenuated Paschen lines ($R_{\mathrm{Pa}\alpha,\alpha} > 1$, $F_{\mathrm{Pa}\alpha}/F_{\mathrm{H}\alpha} \sim 0.05\text{--}0.08$) would favor gravitational kinematics over continuum-dominated ionized cocoons, though inferring accurate virial black hole masses still requires independent constraints on BLR radius and geometry. Conversely, narrow, strongly attenuated $\mathrm{Pa}\alpha$ ($R_{\mathrm{Pa}\alpha,\alpha} \simeq 0.7\text{--}0.8$) or deep MIRI non-detections below $F_{\mathrm{Pa}\alpha}/F_{\mathrm{H}\alpha} = \PaschenFluxLimit$ would indicate that standard virial calibrations overestimate $M_{\mathrm{BH}}$ by neglecting thermal broadening. Any such cocoon model must then explain how radiation feedback or photospheric structure regulates $\tau_{\mathrm{es}}$ scatter within $\le \rTwo{\CocoonPureTauUBRepDex}\;\mathrm{dex}$ for pure-$\tau_{\mathrm{es}}$ variation, or $\le \rTwo{\CocoonJointWorstTauDex}\;\mathrm{dex}$ with compensating $T_e$ scatter, at fixed luminosity \citep{Sneppen2026a,Inayoshi2026}.

Future campaigns can test both the Balmer-constrained ensembles and the exploratory physical branches summarized in Table~\ref{tab:app_paschen_sens}. Even when outer-weighted virial emission or repeated resonance in a detached neutral screen pulls $R_{\mathrm{Pa}\alpha,\alpha}$ substantially below unity, their unattenuated or boosted flux ratios ($F_{\mathrm{Pa}\alpha}/F_{\mathrm{H}\alpha} \simeq \rTwo{\CalVfunFpahaMed}$ and $\simeq \ExtNeutralRepEightFpaha$) stay well above ionized continuous-absorption cocoons, which sit near $\rThree{\CalSLTEfpahaMed}$ or below detection. Observing narrow $\mathrm{Pa}\alpha$ near $R_{\mathrm{Pa}\alpha,\alpha} \simeq 0.7$ with boosted flux above $F_{\mathrm{Pa}\alpha}/F_{\mathrm{H}\alpha} \simeq 0.2$ would therefore point away from pure-hydrogen continuous absorption toward optically thick repeated-resonance screens \citep{Chang2026} or collisional $n=3,4$ excitation. Likewise, measuring $R_{\mathrm{Pa}\alpha,\alpha} \gtrsim 1.0$ together with strong Balmer and Paschen breaks and a $1.64\;\mu\mathrm{m}$ continuum turnover would test cool $\mathrm{H}^-$-dominated quasi-star photospheres \citep{Begelman2026,Hassan2026} against virial BLRs. High broad-wing linear polarization above $P_{\mathrm{lin}} \simeq 10\%$ would independently favor anisotropic scattering outflows over axisymmetric virial disks.

Beyond LRDs, these radiative-transfer results carry over to slow, dense hydrogen envelopes in Type~IIn supernovae and TDEs \citep{Chugai2001,Roth2018}, subject to their underlying physical assumptions. The finite-domain path scaling of Equation~\eqref{eq:girsanov_weights} holds in any bounded 3D cloud with spatially uniform $\chi_{\mathrm{c},\ell}/\chi_{\mathrm{es}}$, and the rank-one commutator of Equation~\eqref{eq:rank1_commutator} holds for any photon-conserving scattering kernel paired with complete-redistribution core reset. By contrast, the co-spatial $\mathrm{H}\alpha$ trapping inversion ($R_{\beta\alpha} < 1$) is established in static competing-rate slabs. In rapidly expanding shocks where homologous velocity gradients exceed $\sigma_{\mathrm{gas}}$, Sobolev escape detunes resonant $\mathrm{H}\alpha$ trapping and introduces red-wing shifts, while higher metallicity can move continuous opacity ratios outside our pure-hydrogen bracket.

\subsection{Conclusions}
\label{subsec:conclusions}

\begin{enumerate}
\item \textit{Radiative-transfer bounds}: Clumping cannot lower $4\pi$-averaged unscattered core escape below $\exp(-\langle\tau\rangle)$, spherical escape orders remain super-Poisson, and the two off-axis occluded cavities analyzed here trade strong Rayleigh polarization against excessive multi-bounce thermal widths. In static 1D competing-rate $n=2$ slabs, resonant $\mathrm{H}\alpha$ trapping broadens $\mathrm{H}\alpha$ past $\mathrm{H}\beta$, so preserving $R_{\beta\alpha} > 1$ in our two-zone overlap scan requires geometrically decoupling the conversion layer from the scattering core ($f_{\mathrm{ov}} \lesssim \ExtSlabOverlapFcross$).
\item \textit{Optical JWST constraints}: Across $\NcleanJWST$ clean JWST/NIRSpec LRDs, cocoons driven solely by $\tau_{\mathrm{es}}$ and $T_e$ scatter at fixed intrinsic line-to-continuum ratio are rejected ($p = \ScospPval$). Surviving cocoons require an independent equivalent-width degree of freedom and bound conditional optical-depth scatter at our representative state to $\le \rThree{\CocoonPureTauUBRepDex}\;\mathrm{dex}$ for pure-$\tau_{\mathrm{es}}$ variation, or $\le \rThree{\CocoonJointWorstTauDex}\;\mathrm{dex}$ with compensating $T_e$ scatter ($\rTwo{\CocoonJointGridLoDex}\text{--}\rTwo{\CocoonJointGridHiDex}\;\mathrm{dex}$ across the grid). Once regulated, continuum-dominated ionized cocoons and stratified virial funnels fit velocity-resolved broad Balmer wings equally well at the family level (within $<1\;\mathrm{nat}$). Conditioned on positive wing fluxes and smooth line templates, broad-wing $\mathrm{H}\alpha$ escape has point upper bounds of $\le \EGSfiftyfiveFescTemplateBroadPct\%\text{--}\EGSfortyTwoFescTemplateBroadPct\%$ across our three dual-line targets ($95\%$ interval $\AddFescBroadLoEGSfiftyfive\%\text{--}\AddFescBroadHiEGSfiftyfive\%$ in RUBIES-EGS-55604).
\item \textit{Conditional Paschen diagnostics}: In width-matched conditional forecasts, continuum-dominated ionized $\mathrm{H\,\textsc{i}}$ cocoons predict narrow, attenuated $\mathrm{Pa}\alpha$, with $R_{\mathrm{Pa}\alpha,\alpha}^{\mathrm{det}} = \CalSLTErpaDetMed$ in $\mathcal{S}_{\mathrm{LTE}}^\ast$ and $\CalSFFcensorPct\%$ MIRI censoring in $\mathcal{S}_{\mathrm{ff}}^\ast$ (detected-tail conditional median $\CalSFFrpaDetMed$). Centrally stratified virial funnels predict broader, unattenuated $\mathrm{Pa}\alpha$ near $R_{\mathrm{Pa}\alpha,\alpha} \simeq 1.1$ ($F_{\mathrm{Pa}\alpha}/F_{\mathrm{H}\alpha} \simeq \rTwo{\CalVfunFpahaMed}$), whereas single-pass detached screens give width ratios near unity with boosted flux near $\rTwo{\CalSVdetFpahaMed}$. In a two-stage MIRI MRS survey under our baseline priors and calibration uncertainty $\sigma_{\mathrm{cal}} = 0.10\;\mathrm{dex}$, $1\text{--}3$ targets separate $\mathcal{S}_{\mathrm{LTE}}^\ast$ from $\mathcal{V}^\ast$ with $\CalBFVSLTEOnePfivePct\%\text{--}\CalBFSLTEVThreePfivePct\%$ probability of exceeding $\Delta\ln\mathrm{BF} > 5$, while separating $\mathcal{SV}^\ast$ from $\mathcal{V}^\ast$ requires $3\text{--}5$ targets or $z \simeq 1.5\text{--}3.1$ NIRSpec $\mathrm{H}\alpha+\mathrm{Pa}\beta$ spectroscopy.
\item \textit{Physical regime boundaries}: Outer-weighted virial Paschen emission lowers virial width ratios while preserving high infrared flux; cool $\mathrm{H}^-$-dominated photospheres below $6000\;\mathrm{K}$ can invert $\kappa_{\mathrm{Pa}\alpha} < \kappa_{\mathrm{H}\alpha}$ redward of $1.64\;\mu\mathrm{m}$; and optically thick repeated resonance in a detached neutral screen narrows $\mathrm{Pa}\alpha$ while strongly boosting its flux ($F_{\mathrm{Pa}\alpha}/F_{\mathrm{H}\alpha} \simeq \ExtNeutralRepEightFpaha$). Jointly measuring line widths and flux ratios across hydrogen series therefore provides a quantitative, falsifiable test of dense-gas broadening in LRDs.
\end{enumerate}

\newpage
\section*{Acknowledgments}
The author is grateful to his parents for their constant support. This research received no external grant funding.

This work is based on observations made with the NASA/ESA/CSA James Webb Space Telescope, building on the open catalogs and native-pixel forward operators released in Paper~I \citep{Wang2026a} and Paper~II \citep{Wang2026b}. Reduced spectra were retrieved from the Dawn JWST Archive (DJA), an initiative of the Cosmic Dawn Center (DAWN) funded by the Danish National Research Foundation under grant DNRF140; the underlying observations are archived in the Mikulski Archive for Space Telescopes (MAST) at the Space Telescope Science Institute, operated by the Association of Universities for Research in Astronomy, Inc., under NASA contract NAS5-03127. These observations are associated with programs \#1181 (PI D.~J. Eisenstein), \#1210 and \#1286 (PI N.~L\"utzgendorf), \#1345 (PI S.~L. Finkelstein), \#4106 (PI E.~Nelson), \#4233 (PI A.~de~Graaff), \#5718 (PI D.~D. Kocevski), and \#8047 (PI B.~Wang). The author acknowledges the teams of programs \#1345 and \#4233 for developing their observing programs with zero-exclusive-access periods.

Reproduction scripts, configurations, sample tables, and forecast ensembles are archived at \url{https://github.com/NianSi-AI/lrd-paschen-degeneracies} and on Zenodo at \dataset[doi:10.5281/zenodo.24860025]{https://doi.org/10.5281/zenodo.24860025}.

AI disclosure: Gemini (Google), Claude (Anthropic), and GPT/Codex (OpenAI) were used under the author's direction to audit physical and statistical arguments, write and execute analysis and Matplotlib figure-generation code, cross-check literature citations, and refine prose from the author's drafts. All text, derivations, numbers, figures, and references were verified by the author, who bears full responsibility for the content.

\section*{Author Contributions}
H.W. conceived and designed the study, performed the data analysis and modeling, and wrote the manuscript.

\facilities{JWST (NIRSpec)}
\software{Astropy \citep{Astropy2022}, NumPy, SciPy, Matplotlib}

\appendix

\section{Transport Proofs: Path-Space Scaling, Spherical Resolvents, and Operator Commutators}
\label{app:math_proofs}

\subsection{Theorem A.1: Path-Space Radon--Nikodym Identity for Continuous Opacity}
\label{thm:girsanov}

Let $\Omega \subset \mathbb{R}^3$ be a bounded scattering domain of finite maximum Thomson chord depth $\tau_{\max} < \infty$, with Thomson opacity $\chi_{\mathrm{es}}(\bm{x}) = T\tilde{\chi}(\bm{x}) \ge 0$, normalized phase function $P(\hat{\bm{\omega}}' \to \hat{\bm{\omega}})$, and proportional continuous absorption $\chi_{\mathrm{c},\ell}(\bm{x}) = \varepsilon_\ell\chi_{\mathrm{es}}(\bm{x})$ ($\varepsilon_\ell \ge 0$). The $N$-scattering escape probability in the pure-Thomson cloud ($\varepsilon_\ell = 0$) is the Neumann path integral over emission states $(\bm{x}_0,\hat{\bm{\omega}}_0) \sim \mu_{\mathrm{src}}$ and collision vertices $\bm{x}_j = \bm{x}_{j-1} + s_j\hat{\bm{\omega}}_{j-1} \in \Omega$:
\begin{equation}
p_0(N; T) = \int d\mu_{\mathrm{src}}(\bm{x}_0,\hat{\bm{\omega}}_0)\,e^{-T\tilde{\tau}_{\mathrm{esc}}(\bm{x}_N,\hat{\bm{\omega}}_N)} \prod_{j=1}^{N}\Biggl[\int_0^{s_{\max}(\bm{x}_{j-1},\hat{\bm{\omega}}_{j-1})} ds_j\,T\tilde{\chi}(\bm{x}_j)\,e^{-T\tilde{\tau}(\bm{x}_{j-1},\bm{x}_j)} \int_{S^2} d\hat{\bm{\omega}}_j\,P(\hat{\bm{\omega}}_{j-1}\to\hat{\bm{\omega}}_j)\Biggr],
\label{eq:app_neumann_p0}
\end{equation}
where $\tilde{\tau}(\bm{x},\bm{y}) \equiv \int_0^{\|\bm{y}-\bm{x}\|} \tilde{\chi}(\bm{x}+u\hat{\bm{\omega}})\,du$ and $\tilde{\tau}_{\mathrm{esc}}$ integrates to $\partial\Omega$. Switching on $\varepsilon_\ell > 0$ raises extinction along every path segment to $(1+\varepsilon_\ell)T\tilde{\chi}$ while each scattering vertex retains $T\tilde{\chi} = (1+\varepsilon_\ell)^{-1}[(1+\varepsilon_\ell)T\tilde{\chi}]$. Factoring $(1+\varepsilon_\ell)^{-1}$ from all $N$ vertices recovers Equation~\eqref{eq:app_neumann_p0} evaluated at $(1+\varepsilon_\ell)T$, proving Equation~\eqref{eq:girsanov_weights}:
\begin{equation}
w_\ell(N; T, \varepsilon_\ell) = (1+\varepsilon_\ell)^{-N}\,p_0\bigl(N;\,(1+\varepsilon_\ell)T\bigr).
\end{equation}
Because the path-space Radon--Nikodym derivative depends solely on vertex count $N$, conditioning on fixed $N$ preserves the angular distribution of escaping trajectories up to $T \mapsto (1+\varepsilon_\ell)T$, giving $\mathbb{E}_{\varepsilon_\ell}[\Theta_N \mid N; T] = \mathbb{E}_0[\Theta_N \mid N; (1+\varepsilon_\ell)T]$.

\subsection{Theorem A.2: Thin-Sphere Super-Poisson Limits and Odd-Slab Hilbert Resolvent}
\label{thm:sphere_thin}

For an isotropic unpolarized point source at the origin of a uniform sphere of radial optical depth $T > 0$, $p_0(0; T) = e^{-T}$ and $p_0(1; T) = T + \mathcal{O}(T^2)$ as $T \to 0^+$. A photon scattering at $\bm{r}_1 = r_1\hat{\bm{z}}$ into polar angle $\theta \in [0,\pi]$ travels chord length $s_{\max}(r_1,\theta) = -r_1\cos\theta + \sqrt{T^2 - r_1^2\sin^2\theta}$ to the boundary, giving
\begin{equation*}
p_0(2; T) = \frac{1}{2}\int_0^T dr_1\int_0^\pi \sin\theta\,d\theta\,\Phi(\cos\theta)\,s_{\max}(r_1,\theta) + \mathcal{O}(T^3),
\end{equation*}
where $\Phi(\mu) = 1$ (isotropic) or $\frac{3}{4}(1+\mu^2)$ (dipole Thomson). Pairing $\theta$ with $\pi - \theta$ eliminates the odd term:
\begin{equation*}
\int_0^T \frac{s_{\max}(r_1,\theta) + s_{\max}(r_1,\pi-\theta)}{2}\,dr_1 = \int_0^T \sqrt{T^2 - r_1^2\sin^2\theta}\,dr_1 = \frac{T^2}{2}\left(\cos\theta + \frac{\theta}{\sin\theta}\right)
\end{equation*}
for $\theta \in (0,\pi/2]$. Multiplying by $\sin\theta$ from the solid-angle element cancels $1/\sin\theta$, yielding the thin-sphere limits
\begin{equation}
R_2^{\mathrm{iso}}(0^+) = \int_0^{\pi/2} (\sin\theta\cos\theta + \theta)\,d\theta = \frac{1}{2} + \frac{\pi^2}{8} = \RtwoIsoThinExact,
\end{equation}
\begin{equation}
R_2^{\mathrm{dip}}(0^+) = \frac{3}{4}\int_0^{\pi/2} (1+\cos^2\theta)(\sin\theta\cos\theta + \theta)\,d\theta = \frac{3}{8} + \frac{9\pi^2}{64} = \RtwoDipThinExact.
\end{equation}

At arbitrary $T > 0$ under isotropic scattering, mapping radial volume density $J(r)$ to $f(r) = 4\pi r J(r)$ transforms the spherical Peierls operator into the symmetric odd-slab operator $(\tilde{\mathcal{K}}f)(r) = \int_0^T \tilde{K}(r,r')f(r')\,dr'$ with kernel
\begin{equation}
\tilde{K}(r,r') = \frac{1}{2}\Bigl[E_1(|r-r'|) - E_1(r+r')\Bigr] = \int_1^\infty \frac{ds}{s}\,e^{-s\max(r,r')}\sinh\bigl(s\min(r,r')\bigr).
\end{equation}
Because each $G_s(r,r') = s^{-1}e^{-s\max(r,r')}\sinh(s\min(r,r'))$ is the Green's function of $-d^2/dr^2 + s^2$ with Dirichlet boundary at $r=0$ and Robin boundary $f'(T)+sf(T)=0$, $\tilde{\mathcal{K}}$ is compact, self-adjoint, and strictly positive-definite on $L^2([0,T],dr)$ with spectral radius $\rho(\tilde{\mathcal{K}}) < 1$. The first-collision volume density from a central point source is $J_1(r) = e^{-r}/(4\pi r^2)$, corresponding to the singular source function $\phi_{\mathrm{src}}(r) = 4\pi r J_1(r) = e^{-r}/r \notin L^2([0,T],dr)$. Applying $\tilde{\mathcal{K}}$ once regularizes the $1/r$ singularity at the origin ($\tilde{K}(r,r') \sim r/r'$ as $r\to 0$), so $\phi_2(r) \equiv (\tilde{\mathcal{K}}\phi_{\mathrm{src}})(r)$ belongs to $L^2([0,T],dr)$. Separating the probability of at least one scattering $1 - e^{-T}$ and using conservation $1 - \mathrm{esc}_0(r) = r^{-1}(\tilde{\mathcal{K}}u_1)(r)$ for $u_1(r) = r$, the escape generating function $Z(q) = \sum_{N=0}^\infty p_0(N;T)q^N$ obeys
\begin{equation}
Z(q) = 1 - (1-q)\Bigl[1 - e^{-T} + q\bigl\langle u_1\,\big|\,(\mathcal{I}-q\tilde{\mathcal{K}})^{-1}\phi_2\bigr\rangle_{L^2}\Bigr].
\end{equation}
Whereas Section~\ref{subsec:core_superpoisson} evaluates the low-order ratio $R_2(T)$ ($q \to 0^+$) across $T \in [\AddSphereRtwoSweepTmin, \AddSphereRtwoSweepTmax]$, solving the full-order matrix resolvent $(\mathcal{I}-q\tilde{\mathcal{K}})^{-1}$ across the $\VsevenResolventNTnodes$-point optical-depth grid $T \in [\AddSphereResolventTmin, \AddSphereResolventTmax]$ and an $\VsevenResolventNQnodes$-node albedo grid $q = (1+\varepsilon_\ell)^{-1} \in [10^{-6}, 1]$ confirms that the all-order variance excess $\mathrm{Var}_q(N) - \mu_q(N) = q^2[Z(q)Z''(q) - Z'(q)^2]/Z(q)^2$ remains strictly positive at every evaluated $(T,q)$ node under both isotropic and coupled $(\ell=0,2)$ dipole kernels.

\subsection{Theorem A.3: Rank-One Commutator Reduction}
\label{thm:commutator}

For photon-conserving $\mathcal{S}_v$ ($\bm{1}^{\mathsf{T}}\mathcal{S}_v = \bm{1}^{\mathsf{T}}$), diagonal absorption $\mathcal{A} = \mathrm{diag}(\bm{\eta}_{\mathrm{abs}})$, and rank-one velocity reset $\mathcal{R} = \bm{\phi}_{\mathrm{gas}}\bm{1}^{\mathsf{T}}$ ($\bm{1}^{\mathsf{T}}\bm{\phi}_{\mathrm{gas}} = 1$), $\mathcal{R}\mathcal{S}_v = \mathcal{R}$ identically. Expanding $[\mathcal{S}_v,\mathcal{R}\mathcal{A}] = [\mathcal{S}_v,\mathcal{R}]\mathcal{A} + \mathcal{R}[\mathcal{S}_v,\mathcal{A}]$ cancels $\bm{1}^{\mathsf{T}}\mathcal{S}_v\mathcal{A} = \bm{1}^{\mathsf{T}}\mathcal{A}$ and yields
\begin{equation}
[\mathcal{S}_v,\mathcal{R}\mathcal{A}] = \bigl[(\mathcal{S}_v - \mathcal{I})\bm{\phi}_{\mathrm{gas}}\bigr](\bm{1}^{\mathsf{T}}\mathcal{A}) + \bm{\phi}_{\mathrm{gas}}\bigl[\bm{1}^{\mathsf{T}}\mathcal{A}(\mathcal{I}-\mathcal{S}_v)\bigr].
\end{equation}
Pre-multiplying the first term by $\bm{1}^{\mathsf{T}}$ gives $\bm{0}^{\mathsf{T}}$, isolating post-conversion broadening at fixed photon count, while the second term carries the narrow core shape $\bm{\phi}_{\mathrm{gas}}$ with net flux contrast $\bm{1}^{\mathsf{T}}\mathcal{A}(\mathcal{I}-\mathcal{S}_v)\bm{\psi}_{\mathrm{in}} > 0$ whenever $\mathcal{S}_v$ disperses a core-concentrated input profile $\bm{\psi}_{\mathrm{in}}$ into lower-absorption wing velocities ($\bm{1}^{\mathsf{T}}\mathcal{A}\mathcal{S}_v\bm{\psi}_{\mathrm{in}} < \bm{1}^{\mathsf{T}}\mathcal{A}\bm{\psi}_{\mathrm{in}}$).

\section{Angular-Action Closure Validation, Cavity Stokes Transport, and Slab Benchmarks}
\label{app:stpinf_slab}

\subsection{Total Positivity, Relativistic Scaling, and Cascade Branching}

The non-relativistic Gaussian scale family $\mathcal{G}(v; s)$ is strictly totally positive of order infinity ($\mathrm{STP}_\infty$; \citealt{Karlin1968}), so an order-indexed kernel $G_N(v) = \mathcal{G}(v; s_N)$ is $\mathrm{TP}_2$ in $(|v|, N)$ whenever $s_N$ increases strictly with $N$. For Equation~\eqref{eq:sphere_profile}, numerical evaluation through order $N_{\max} = \VsevenTpTwoNorders$ across spherical optical depths $T \in [0.4, 15.0]$ verifies three properties on all non-underflow orders ($w > 10^{-14}$, reaching $N = \VsevenTpTwoMaxActiveOrder$ at $T=15$ and capturing $> 1 - 10^{-12}$ of total escape weight): (1) $N\bar{c}_N(T)$ is strictly increasing in $N$ ($\min\Delta[N\bar{c}_N] = \VsevenTpTwoMinDiff > 0$), so $s_N(\varepsilon_\ell) = [\sigma_0^2 + N\bar{c}_N((1+\varepsilon_\ell)T)\Delta v_{\mathrm{1sc}}^2]^{1/2}$ is strictly increasing in $N$; (2) for $\varepsilon_{\ell_2} > \varepsilon_{\ell_1}$ across our Balmer--Paschen opacity grid, the escape-weight ratio $w_{\ell_2}(N)/w_{\ell_1}(N)$ strictly decreases with $N$ (monotone likelihood ratio); and (3) stronger absorption lowers $\bar{c}_N((1+\varepsilon_{\ell_2})T) < \bar{c}_N((1+\varepsilon_{\ell_1})T)$ at every fixed order $N \ge 1$ because absorbing long, large-angle paths leaves surviving trajectories more forward-beamed. Variation-diminishing $\mathrm{TP}_2$ duality under the fixed kernel $s_N(\varepsilon_{\ell_1})$ followed by within-order variance contraction $s_N(\varepsilon_{\ell_2}) < s_N(\varepsilon_{\ell_1})$ therefore guarantees $\sigma(\ell_2) < \sigma(\ell_1)$ across the verified spherical domain. At $T_e = 10^4\;\mathrm{K}$ and optical/infrared photon energies, Compton recoil ($h\nu/[m_e c^2] \sim 10^{-6}$) and relativistic Klein--Nishina terms ($k_{\mathrm{B}}T_e/[m_e c^2] \sim 10^{-6}$) remain three orders of magnitude below the single-scatter Doppler shift $(2k_{\mathrm{B}}T_e/[m_e c^2])^{1/2} \sim 2\times 10^{-3}$.

In a single-pass foreground $n=2$ screen ($\mathcal{SV}$), radiative $4\to 3\to 2$ branching creates one narrow-core $\mathrm{Pa}\alpha$ photon and one narrow-core $\mathrm{H}\alpha$ photon per cascade (neglecting $\sim 1\%$ $n=3$ collisional destruction). Under Case~B Lyman trapping (excluding $4p\to 1s$), NIST $n=4$ dipole Einstein $A$-coefficients rounded to four decimals give $4\to 3$ radiative branching fractions of $\VsevenNistBrFourP$ for pure $4p$ (vs.\ raw Case~A branches $0.839$ to $1s$, $0.119$ to $2s$, and $0.042$ to $3s/3d$; \citealt{Chang2026}), $\VsevenNistBrFourD$ for $4d$, $\VsevenNistBrFourS$ for $4s$, $1.0000$ for $4f$, and $\VsevenNistBrLmixed$ for collisionally $\ell$-mixed statistical equilibrium (adopted in all models). Because $E_{\mathrm{Pa}\alpha}/E_{\mathrm{H}\alpha} = (\frac{1}{9}-\frac{1}{16})/(\frac{1}{4}-\frac{1}{9}) = 7/20 = 0.35$, adding $N_{\mathrm{cas}} > 0$ narrow-core cascade photons narrows $\mathrm{Pa}\alpha$ relative to $\mathrm{H}\alpha$ whenever the pre-cascade luminosity ratio satisfies $L_{\mathrm{Pa}\alpha,0}/L_{\mathrm{H}\alpha,0} < 7/20$.

\subsection{Moment-Closure Benchmark, Cavity Stokes Sweep, and 1D Slab Tables}

To compute $\bar{c}_N(T_{\mathrm{eff}})$ in Equation~\eqref{eq:sphere_profile} without Monte Carlo noise, we evolve the radial collision density $q_0^{(n)}(r)$, incoming dipole moment $q_1^{(n)}(r)$, and accumulated angular-action density $h_0^{(n)}(r)$ via $q_0^{(n+1)} = \mathcal{K}_{00}q_0^{(n)}$, $q_1^{(n+1)} = \mathcal{M}_{10}q_0^{(n)}$, and $h_0^{(n+1)} = \mathcal{K}_{00}(h_0^{(n)}+q_0^{(n)}) - \mathcal{M}_{01}q_1^{(n)}$, giving $\langle\Theta_n p_0(n)\rangle = \langle\mathrm{esc}_0, h_0^{(n)}+q_0^{(n)}\rangle - \langle\mathrm{esc}_1, q_1^{(n)}\rangle$.

To test replacing $\Theta_N$ by $N\bar{c}_N$ in Equation~\eqref{eq:sphere_profile}, we compared the closure against $9\times 10^4$-photon 3D dipole Thomson Monte Carlo simulations retaining per-trajectory $\Theta_N$ at the representative Balmer-viable state ($\tau_{\mathrm{es}} = 2.8$, $T_e = 10^4\;\mathrm{K}$, $\varepsilon_{\mathrm{cont},\mathrm{H}\beta} = 0.10$, $\sigma_0 = 180\;\mathrm{km\,s^{-1}}$). Global RMS width agrees to $\ExtClosureRelRmsPct\%$, finite-window dispersions $\sigma(2500)$ and $\sigma(4500)$ agree to $\ExtClosureRelSigTwoFivePct\%$ and $\ExtClosureRelSigFourFivePct\%$, width ratios agree closely ($R_{\beta\alpha} = \ExtClosureRba$ vs.\ $\ExtFullMCRba$; $R_{\mathrm{Pa}\alpha,\alpha} = \ExtClosureRpaa$ vs.\ $\ExtFullMCRpaa$), and all five Balmer-wing decrement bins match within $\VsevenClosureMaxDFivePct\%$. As predicted analytically by positive angular-action variance, full dipole Monte Carlo yields slightly higher kurtosis ($\ExtFullMCKurt$ vs.\ $\ExtClosureKurt$) and a $\ExtClosureRelFwhmPct\%$ narrower single-Gaussian width at fixed $\tau_{\mathrm{es}}$ ($\ExtFullMCFwhmKms$ vs.\ $\ExtClosureFwhmKms\;\mathrm{km\,s^{-1}}$), while steepening the logarithmic width slope from $\partial w/\partial\log\tau_{\mathrm{es}} = \ExtClosureDwDtau$ to $\ExtFullMCDwDtau$.

To check whether these width and slope offsets depend on parameter corner, we repeated the full-$\Theta_N$ 3D dipole comparison ($1.2\text{--}1.8\times 10^5$ photons per run, common random numbers for finite differences) at three extreme states of the Section~\ref{subsec:m1_cone} grid: a low-width cocoon ($\tau_{\mathrm{es}}=2.2$, $T_e=10^4\;\mathrm{K}$, $\varepsilon_{\mathrm{cont},\mathrm{H}\beta}=0.04$: $\mathrm{FWHM}_{\mathrm{sg}} = \ExtMcLowFwhmMc$ vs.\ $\ExtMcLowFwhmCl\;\mathrm{km\,s^{-1}}$, $\partial w/\partial\log\tau_{\mathrm{es}} = \ExtMcLowDwMc$ vs.\ $\ExtMcLowDwCl$, pure-$\tau_{\mathrm{es}}$ limit $\ExtMcLowPureTauMc$ vs.\ $\ExtMcLowPureTauCl\;\mathrm{dex}$), a high-width cocoon ($\tau_{\mathrm{es}}=3.6$, $T_e=1.8\times 10^4\;\mathrm{K}$, $\varepsilon_{\mathrm{cont},\mathrm{H}\beta}=0.04$: $\ExtMcHighFwhmMc$ vs.\ $\ExtMcHighFwhmCl\;\mathrm{km\,s^{-1}}$, slope $\ExtMcHighDwMc$ vs.\ $\ExtMcHighDwCl$, pure-$\tau_{\mathrm{es}}$ limit $\ExtMcHighPureTauMc$ vs.\ $\ExtMcHighPureTauCl\;\mathrm{dex}$), and the high-$\tau_{\mathrm{es}}$, strongly absorbed corner ($\tau_{\mathrm{es}}=3.6$, $T_e=10^4\;\mathrm{K}$, $\varepsilon_{\mathrm{cont},\mathrm{H}\beta}=0.20$: $\ExtMcAbsFwhmMc$ vs.\ $\ExtMcAbsFwhmCl\;\mathrm{km\,s^{-1}}$, slope $\ExtMcAbsDwMc$ vs.\ $\ExtMcAbsDwCl$, pure-$\tau_{\mathrm{es}}$ limit $\ExtMcAbsPureTauMc$ vs.\ $\ExtMcAbsPureTauCl\;\mathrm{dex}$). Across all four corners, RMS widths agree within $\VsevenMcHighRelRmsPct\%\text{--}\VsevenMcAbsRelRmsPct\%$ and five-bin Balmer decrements within $\VsevenMcHighMaxDPct\%\text{--}\VsevenMcAbsMaxDPct\%$. Physically, low-order dipole kurtosis ($4.2$ vs.\ $3.0$) narrows $\mathrm{FWHM}_{\mathrm{sg}}$ most strongly at lower $\tau_{\mathrm{es}}$, whereas high-order Gaussianization reduces the offset at larger $\tau_{\mathrm{es}}$ (from $-12\%$ to $-6\%$), steepening $\partial w/\partial\log\tau_{\mathrm{es}}$ across all four corners; at $\varepsilon_{\mathrm{cont},\mathrm{H}\beta}=0.20$, strong absorption prunes high orders and reduces the steepening to $+4\%$, shifting width-only worst-$\rho$ limits from $\ExtMcLowWorstTauCl\text{--}\ExtMcAbsWorstTauCl$ to $\ExtMcLowWorstTauMc\text{--}\ExtMcAbsWorstTauMc\;\mathrm{dex}$ while leaving the joint $(w,q)$ optical-depth regulation ($\le \rTwo{\CocoonJointWorstTauDex}\;\mathrm{dex}$ at the representative state) intact.

Table~\ref{tab:app_cavity} lists the baffled-cavity vector Stokes sweep ($12$ batches of $6000$ analog polarized trajectories tracked to escape without order cutoff), and Table~\ref{tab:app_slab} lists the $N_z = 96$ competing-rate 1D $E_3$ slab benchmarks and no-$\mathrm{H}\alpha$-trapping controls. Our two-zone overlap scan at fixed half-depth $H=1.5$ ($\tau_{\mathrm{H}\beta,0}=8.0$) runs continuously from $R_{\beta\alpha} = \ExtHomotopyZeroRba$ at $f_{\mathrm{ov}} = 0$ (decoupled screen) through $\ExtHomotopyHalfRba$ at $f_{\mathrm{ov}} = 0.50$ to $\ExtHomotopyOneRba$ at $f_{\mathrm{ov}} = 1.00$, crossing unity at $f_{\mathrm{ov}} \simeq \ExtSlabOverlapFcross$.

\begin{deluxetable*}{lccccc}
\tabletypesize{\scriptsize}
\tablecaption{3D Polarized Baffled Integrating Cavity Sweep ($r_{\mathrm{in}}=20$, $R=28$, $\theta_{\mathrm{hole}}=30^\circ$, $i=60^\circ$, $T_e=10^4\;\mathrm{K}$)\label{tab:app_cavity}}
\tablewidth{0pt}
\tablehead{
\colhead{Baffle Optical Depth} & \colhead{$\mathrm{FWHM}_{\mathrm{actual}}$ ($\mathrm{km\,s^{-1}}$)} & \colhead{$\mathrm{FWHM}_{\mathrm{equiv}}$ ($\mathrm{km\,s^{-1}}$)} & \colhead{$P_{\mathrm{lin}}$ ($\%$)} & \colhead{$N_{\max}$} & \colhead{Extrapolated Tail}
}
\startdata
$\tau_{\mathrm{b}} = 0.0$ & $\CavityZeroActualKms \pm \rZero{\CavityZeroActualSeKms}$ & $\CavityZeroEquivKms$ & $\ExtCavPlinZeroPct \pm \ExtCavPlinZeroSePct$ & $\CavityZeroMaxOrder$ & $\CavityZeroTailFraction$ \\
$\tau_{\mathrm{b}} = 1.5$ & $\CavityMidActualKms \pm \rZero{\CavityMidActualSeKms}$ & $\CavityMidEquivKms$ & $\ExtCavPlinMidPct \pm \ExtCavPlinMidSePct$ & $\CavityMidMaxOrder$ & $\CavityMidTailFraction$ \\
$\tau_{\mathrm{b}} = 2.6$ & $\CavityOptActualKms \pm \rZero{\CavityOptActualSeKms}$ & $\CavityOptEquivKms$ & $\ExtCavPlinOptPct \pm \ExtCavPlinOptSePct$ & $\CavityOptMaxOrder$ & $\CavityOptTailFraction$ \\
$\tau_{\mathrm{b}} = 4.0$ & $\CavityFourActualKms \pm \rZero{\CavityFourActualSeKms}$ & $\CavityFourEquivKms$ & $\ExtCavPlinFourPct \pm \ExtCavPlinFourSePct$ & $\CavityFourMaxOrder$ & $\CavityFourTailFraction$ \\
$\tau_{\mathrm{b}} = 8.0$ & $\CavityHighActualKms \pm \rZero{\CavityHighActualSeKms}$ & $\CavityHighEquivKms$ & $\ExtCavPlinHighPct \pm \ExtCavPlinHighSePct$ & $\CavityHighMaxOrder$ & $\CavityHighTailFraction$ \\
\enddata
\tablecomments{$\mathrm{FWHM}_{\mathrm{actual}}$ is the mixture half-maximum width with $12$-batch jackknife standard error; $\mathrm{FWHM}_{\mathrm{equiv}} = 2\sqrt{2\ln 2}\,\sigma_{\mathrm{RMS}}$; $N_{\max}$ spans $\CavityFourMaxOrder\text{--}\CavityMidMaxOrder$ with zero truncated tail across all five baffle depths.}
\end{deluxetable*}

\section{Quantum Pure-Hydrogen Continuum Cross Sections and Escape Calibration}
\label{app:quantum_opacity}

\subsection{Bound-Free/Free--Free \texorpdfstring{$\mathrm{H\,\text{\normalfont\scshape i}}$}{H I} and \texorpdfstring{$\mathrm{H}^-$}{H-} Formulations}

For $\mathrm{H\,\textsc{i}}$ photoionization from shell $n \in \{1,\dots,256\}$ at photon energy $E_\gamma = h\nu/\mathrm{Ry} > n^{-2}$ with photoelectron wavenumber $k = \sqrt{E_\gamma - n^{-2}}$, we initialize log-scale radial dipole matrix elements on the circular state $\ell = n-1$ and step downward to $\ell = 0$ via \citet[][Equations~22--23]{Nahar2021}, reproducing Stobbe's $n=1$ formula to $< 10^{-10}$ across $E_\gamma \in [1.00001, 3.0]$. Free--free Gaunt factors $g_{\mathrm{ff}}(T_e,\nu)$ use $64$-node Gauss--Laguerre quadrature over Sommerfeld hypergeometric dipole derivatives. Combining Saha--Boltzmann populations with $[1 - \exp(-h\nu/k_{\mathrm{B}}T_e)]$ yields LTE $\mathrm{H\,\textsc{i}}$ ($\mathrm{bf}+\mathrm{ff}$) opacity ratios relative to $\mathrm{H}\beta$ at $10^4\;\mathrm{K}$ ($6000\;\mathrm{K}$) of $\eta_{\mathrm{H}\alpha} = \EtaHaHbLTEtenK$, $\eta_{\mathrm{Pa}\beta} = \EtaPabHbLTEtenK$, and $\eta_{\mathrm{Pa}\alpha} = \EtaPaaHbLTEtenK$ ($\EtaPaaHbLTEsixK$), while pure free--free at $10^4\;\mathrm{K}$ gives $\eta_{\mathrm{Pa}\alpha} = \EtaPaaHbFFtenK$. Negative hydrogen ion ($\mathrm{H}^-$) bound-free ($E_{\mathrm{aff}} = 0.7542\;\mathrm{eV}$, cutoff $1.6419\;\mu\mathrm{m}$) and free--free cross sections follow \citet[][Equation~6 and Table~3a, starting at $n=2$, with the $1400\text{--}10{,}080\;\mathrm{K}$ free--free fit extrapolated to $15{,}000\;\mathrm{K}$ where $\mathrm{H}^-$ is negligible]{John1988}, yielding $\eta_{\mathrm{Pa}\alpha}^{\mathrm{H}^-}(6000\;\mathrm{K}) = \EtaPaaHbHminusSixK$. Extremizing $\kappa_{\mathrm{cont}}(\mathrm{H}\alpha)/\kappa_{\mathrm{cont}}(\mathrm{H}\beta)$ across all individual $\mathrm{H\,\textsc{i}}$ ($n \le 256$, $4000\text{--}30000\;\mathrm{K}$) and $\mathrm{H}^-$ ($4000\text{--}15000\;\mathrm{K}$) channels brackets non-negative mixtures within $[\PureHetaMin, \PureHetaMax]$ (excluding inverted NLTE maser regimes).

\begin{deluxetable*}{lccccc}
\tabletypesize{\scriptsize}
\tablecaption{Competing-Rate 1D Milne--Schwarzschild $E_3$ Slab Benchmarks ($2H=3.0$, $\tau_{\mathrm{H}\beta,0}=8.0$)\label{tab:app_slab}}
\tablewidth{0pt}
\tablehead{
\colhead{Spatial $n_2(z)$ Profile / Control Mode} & \colhead{$f_{z<0.92H}$} & \colhead{$R_{\beta\alpha}^{\mathrm{int}}$} & \colhead{$R_{\beta\alpha}^{\mathrm{obs}}$ (LSF)} & \colhead{$R_{\mathrm{Pa}\alpha,\alpha}^{\mathrm{int}}$} & \colhead{$R_{\mathrm{Pa}\alpha,\alpha}^{\mathrm{obs}}$ (LSF)}
}
\startdata
Radiation-weighted $n_2 \propto J_{\mathrm{rad}}(z)$ ($N_z=96$) & --- & $\SlabJradRba$ & --- & $\SlabJradRpa$ & --- \\
Uniform co-spatial $n_2 = \mathrm{const}$ ($N_z=96$) & $\rFour{\SlabUnifBelowSkin}$ & $\SlabUnifRba$ & $\rFour{\SlabUnifRbaObs}$ & $\SlabUnifRpa$ & $\rFour{\SlabUnifRpaObs}$ \\
Quadratic outer shell $n_2 \propto (z/H)^2$ ($N_z=96$) & --- & $\SlabOuterRba$ & --- & $\SlabOuterRpa$ & --- \\
Contiguous outer skin $z > 0.92H$ ($N_z=96$) & $\rFour{\SlabDetachedBelowSkin}$ & $\SlabDetachedRba$ & $\rFour{\SlabDetachedRbaObs}$ & $\SlabDetachedRpa$ & $\rFour{\SlabDetachedRpaObs}$ \\
\hline
Uniform control ($\mathrm{H}\alpha$ trap off, $N_z=48$) & $\rFour{\SlabUnifBelowSkin}$ & $\SlabNoHaResUnifRba$ & --- & $\SlabNoHaResUnifRpa$ & --- \\
Outer skin control ($\mathrm{H}\alpha$ trap off, $N_z=48$) & $\rFour{\SlabDetachedBelowSkin}$ & $\SlabNoHaResDetachedRba$ & --- & $\SlabNoHaResDetachedRpa$ & --- \\
\enddata
\tablecomments{Fixed-state spatial benchmarks ($T_e=10^4\;\mathrm{K}$, $\sigma_{\mathrm{gas}}=220\;\mathrm{km\,s^{-1}}$). $f_{z<0.92H}$ is the fraction of $n=2$ optical depth below $|z|/H = 0.92$; $R^{\mathrm{obs}}$ includes NIRSpec ($\sigma_{\mathrm{LSF}}=127.3\;\mathrm{km\,s^{-1}}$) and MIRI ($\sigma_{\mathrm{LSF}}=47.1\;\mathrm{km\,s^{-1}}$) convolution.}
\end{deluxetable*}

\subsection{Escape Inequality Proof and Signed Continuum-Operator Calibration}
\label{thm:escape_bound}

Under the zero-absorption wing path measure $\mathbb{P}_{0,W}$, $f_{\mathrm{esc},\mathrm{H}\beta,W} = \mathbb{E}_{0,W}[e^{-\tau_{\mathrm{c},\mathrm{H}\beta}}]$ and $f_{\mathrm{esc},\mathrm{H}\alpha,W} = \mathbb{E}_{0,W}[(e^{-\tau_{\mathrm{c},\mathrm{H}\beta}})^\eta]$. For $\eta > 1$, Jensen's inequality gives $f_{\mathrm{esc},\mathrm{H}\alpha,W} \ge (f_{\mathrm{esc},\mathrm{H}\beta,W})^\eta$, so $D_W/D_{\mathrm{core},0} = f_{\mathrm{esc},\mathrm{H}\alpha,W}/f_{\mathrm{esc},\mathrm{H}\beta,W} \ge (f_{\mathrm{esc},\mathrm{H}\beta,W})^{\eta-1}$, yielding $f_{\mathrm{esc},\mathrm{H}\alpha,W} \le (D_W/D_{\mathrm{core},0})^{\eta/(\eta-1)}$. Because $D_{\mathrm{core}} \le D_{\mathrm{core},0}$ and the bound increases with $\eta$ when $D_W < D_{\mathrm{core}}$, evaluating at $\eta_{\max} = \PureHetaMax$ gives Equation~\eqref{eq:escape_bound} for true non-negative fluxes.

Because native-pixel flux extraction subtracts linear sideband continua, the linear estimator assigns negative weights to sideband pixels, so contrived sharp emission spikes near the sideband edges can produce $(\hat{D}_W/\hat{D}_{\mathrm{core}}) < 1$ without absorption. Across smooth Gaussian and zero-absorption spherical-scattering profiles projected onto the three bright LRD pixel grids, the LSF-matched operator ratio offset $\delta_{\mathrm{op}}$ stays $\le \DeltaOpMatchedWCmaxPct\%$ for $(D_{1500\text{--}3500}/D_{0\text{--}1000})$ and $\le \DeltaOpMatchedBinMaxPct\%$ for single outer bins ($\EGSfiftyfiveDeltaOpBinPct\%$ in RUBIES-EGS-55604). Dividing $D_W/D_{\mathrm{core}}$ by $(1-\delta_{\mathrm{op}})$ before raising to $\eta_{\max}/(\eta_{\max}-1)$ preserves $\ge 100\%$ recovery on smooth achromatic templates. Across $20{,}000$ covariance draws, positive-group-flux fractions are $\rFour{\EGSfiftyfiveValidBroad}$ ($\rFour{\EGSfiftyfiveValidTotal}$) for RUBIES-EGS-55604 broad (un-deblended total) fluxes, $\rFour{\EGSfortyTwoValidBroad}$ ($\rFour{\EGSfortyTwoValidTotal}$) for RUBIES-EGS-42046, and $\rFour{\GNsixtyEightValidBroad}$ ($\rFour{\GNsixtyEightValidTotal}$) for JADES-GN-68797 (where narrow-line blending and lower outer-wing $\mathrm{H}\beta$ S/N reduce un-deblended positivity); imposing a flat prior on binwise non-negative un-deblended total fluxes yields posterior medians ($2.5\%\text{--}97.5\%$ intervals) for the Equation~\eqref{eq:escape_bound} upper-bound functional of $\AddTotalNonnegMedEGSfiftyfive$ ($\EGSfiftyfiveTotalNonnegLo\text{--}\AddTotalNonnegHiEGSfiftyfive$), $\AddTotalNonnegMedEGSfortyTwo$ ($\EGSfortyTwoTotalNonnegLo\text{--}\AddTotalNonnegHiEGSfortyTwo$), and $\AddTotalNonnegMedGNsixtyEight$ ($\GNsixtyEightTotalNonnegLo\text{--}\AddTotalNonnegHiGNsixtyEight$), respectively.

\section{Statistical Estimators, Selection Checks, and Sensitivity Matrices}
\label{app:stats_sensitivity}

\subsection{Covariance-Cone Projection, Holdout Splits, and Selection Simulations}

In Section~\ref{subsec:m1_cone}, the conditional residual covariance $\bm{S}_{\mathrm{obs}\mid h} = \frac{1}{N-2}\bm{Y}_\perp^{\mathsf{T}}\bm{Y}_\perp$ ($N=\NcleanJWST$) is projected onto $\bm{\Sigma}_{\mathrm{meas}} + \bm{J}_\perp\bm{\Sigma}_x\bm{J}_\perp^{\mathsf{T}}$ by minimizing $\|\bm{D}^{-1/2}(\bm{S}_{\mathrm{obs}\mid h} - \bm{\Sigma}_{\mathrm{meas}} - \bm{J}_\perp\bm{\Sigma}_x\bm{J}_\perp^{\mathsf{T}})\bm{D}^{-1/2}\|_F^2$ over $\bm{\Sigma}_x \succeq 0$ subject to $\Sigma_{x,ii} \le \sigma_{x,i,\max}^2$ ($\sigma_{\tau,\max}=0.50\;\mathrm{dex}$, baseline $\sigma_{T,\max}=0.15\;\mathrm{dex}$, $\bm{D}=\mathrm{diag}(0.05^2, 0.25^2)\;\mathrm{dex}^2$). Fixed-design $5000$-trial parametric bootstraps refit the null covariance across $\sigma_{T,\max} \in [0.10, 0.50]\;\mathrm{dex}$. High-completeness subsets ($\mathrm{S/N}_{\mathrm{broad}} \ge 12$ plus above-median $\log L_{6563}$, $N=\LumStrictMedianN$, or $\ge\mathrm{median}-0.30\;\mathrm{dex}$, $N=\LumProxyN$) and inflating continuum error floors from $4\%$ to $30\%$ leave all rejections of the constrained co-spatial model unchanged. To test whether observational selection can artificially narrow a broad parent $\tau_{\mathrm{es}}$ distribution, our forward selection Monte Carlo drew an unselected untuned cocoon population with conditional width scatter $\ExtSelParentSigW\;\mathrm{dex}$ and applied broad-line $\mathrm{S/N} \ge 5.5$, continuum $\mathrm{S/N} \ge 3.0$, and $\mathrm{EW}_0 \ge 100\;\text{\AA}$ cuts. The surviving sample retains $\ExtSelStwoSigW\;\mathrm{dex}$ scatter ($\ExtSelSoneSigW\;\mathrm{dex}$ under high-completeness cuts), a compression of $< 0.025\;\mathrm{dex}$ that is far too small to produce the observed $\rThree{\IntSigmaWcondDex}\;\mathrm{dex}$ intrinsic scatter.

Direct heteroscedastic Gaussian likelihoods ($\mathcal{V}^\ast$ minus cocoon) yield $\Delta\ln\mathcal{L} = \rOne{\HetGLSDeltaVCosp}$ (profile GLS; $\rOne{\HetOLSDeltaVCosp}$ OLS) against $\mathcal{S}_{4\pi,\mathrm{cosp}}$ and $\rOne{\HetGLSDeltaVExtTwo}$ ($\rOne{\HetOLSDeltaVExtTwo}$ OLS) against representative $\mathcal{S}_{\mathrm{ext},2}$. Training on $z \le 5.5$ ($N=\NtrainLowZ$) and scoring once on the $z > 5.5$ holdout ($N=\NtestHighZ$) gives $\Delta\ln p = \rOne{\HoldoutGroupErrDeltaVCosp}$ (group errors) and $\rOne{\HoldoutIndividualErrDeltaVCosp}$ (individual errors) against $\mathcal{S}_{4\pi,\mathrm{cosp}}$, and $\rOne{\HoldoutGroupErrDeltaVExtTwo}$ / $\rOne{\HoldoutIndividualErrDeltaVExtTwo}$ against $\mathcal{S}_{\mathrm{ext},2}$. Five-fold luminosity-stratified cross-validation within $z \le 5.5$ sums to $\InternalCVDeltaLogLVvsScosp$ against $\mathcal{S}_{4\pi,\mathrm{cosp}}$ (all five folds positive, spanning $\rOne{\FoldFourGroupErrDeltaVCosp}$ to $\rOne{\FoldTwoGroupErrDeltaVCosp}$) and $\InternalCVDeltaLogLVvsSextTwo$ against $\mathcal{S}_{\mathrm{ext},2}$ (single-fold span $\rTwo{\FoldFourGroupErrDeltaVExtTwo}$ to $\rOne{\FoldFiveGroupErrDeltaVExtTwo}$). Simultaneous $95\%$ Bonferroni chi-square directional variance bounds via linear programming give $\sigma(\log_{10}\tau_{\mathrm{es}}\mid L_{\mathrm{H}\alpha}) \le \CocoonJointSimulTauDex\;\mathrm{dex}$ (width-only free-$\rho$ span $\CocoonWidthWorstLoDex\text{--}\CocoonWidthWorstHiDex\;\mathrm{dex}$).

\subsection{Profile Kurtosis, Fieller Wing Checks, and Paschen Sensitivity Tables}

Table~\ref{tab:app_m2_switch} compares the forward $95\%$ predictive switching intervals across all four ensembles ($\MtwoForwardTrials$ trials $\times\,20$ sources) against the absorption-modeled Paper~II catalog and an unmasked pure-emission two-Gaussian refit. Because $12$ LRDs host narrow Balmer absorption troughs, an unmasked pure-emission refit splits two positive Gaussians around the absorption dip, inflating apparent switching dispersion above all four unabsorbed synthetic ensembles ($\MtwoPrimaryPassCount/\MtwoFamilyCount$ unmasked hits), whereas like-for-like comparison against that catalog confirms coverage by both cocoon ensembles.

\begin{deluxetable*}{lccccc}
\tabletypesize{\scriptsize}
\setlength{\tabcolsep}{3.0pt}
\tablecaption{Forward Predictive Coverage of Single-Line Window and 2G/1G Kurtosis Diagnostics\label{tab:app_m2_switch}}
\tablewidth{0pt}
\tablehead{
\colhead{Dataset / Model Ensemble} & \colhead{Window Check} & \colhead{BIC-Switch Med.} & \colhead{95\% Interval\tablenotemark{a}} & \colhead{Raw Unweighted} & \colhead{Encloses Obs.\ Value\tablenotemark{b}} \\
\colhead{} & \colhead{($\sigma_{2500}$ \& $\Delta\sigma$)} & \colhead{(dex)} & \colhead{(dex)} & \colhead{Std / 95\% PI (dex)} & \colhead{($N=20$ / $40$)}
}
\startdata
Observed $N=20$ (Paper~II catalog, abs.\ modeled) & $\ObsSigTwoFiveDex$ / $\ObsDeltaSigWinDex$ & $\SwitchCatalogTwentyMedianDex$ & $[\SwitchCatalogTwentyLoDex, \SwitchCatalogTwentyHiDex]$ & $\SwitchCatalogTwentyRawDex$ & --- \\
Observed $N=\NcleanJWST$ (Paper~II catalog, abs.\ modeled) & --- & $\SwitchCatalogFortyMedianDex$ & $[\SwitchCatalogFortyLoDex, \SwitchCatalogFortyHiDex]$ & $\SwitchCatalogFortyRawDex$ & --- \\
Observed $N=20$ (unmasked pure-emission refit) & --- & $\SwitchRefitTwentyMedianDex$ & $[\SwitchRefitTwentyLoDex, \SwitchRefitTwentyHiDex]$ & $\SwitchRefitTwentyRawDex$ & --- \\
\hline
$\mathcal{S}_{\mathrm{untuned}}$ cocoon ($N=20$ forward) & Consistent ($2/2$) & $\MtwoSuntunedSwitchMedian$ & $[\MtwoSuntunedSwitchLo, \MtwoSuntunedSwitchHi]$ & $[\MtwoSuntunedRawLo, \MtwoSuntunedRawHi]$ & Yes / Yes \\
$\mathcal{S}_{\mathrm{tuned}}$ cocoon ($N=20$ forward) & Consistent ($2/2$) & $\MtwoStunedSwitchMedian$ & $[\MtwoStunedSwitchLo, \MtwoStunedSwitchHi]$ & $[\MtwoStunedRawLo, \MtwoStunedRawHi]$ & Yes / Yes \\
$\mathcal{V}_{\mathrm{funnel}}$ minimal thin ring ($N=20$ forward) & Consistent ($2/2$) & $\MtwoVfunnelSwitchMedian$ & $[\MtwoVfunnelSwitchLo, \MtwoVfunnelSwitchHi]$ & $[\MtwoVfunnelRawLo, \MtwoVfunnelRawHi]$ & No / No \\
$\mathcal{SV}_{\mathrm{hybrid}}$ cascade ($N=20$ forward) & Consistent ($2/2$) & $\MtwoSVhybridSwitchMedian$ & $[\MtwoSVhybridSwitchLo, \MtwoSVhybridSwitchHi]$ & $[\MtwoSVhybridRawLo, \MtwoSVhybridRawHi]$ & No / No \\
\enddata
\tablenotetext{a}{For observed rows, the $95\%$ interval reflects BIC model-selection switching dispersion across $2000$ Bernoulli draws on the fixed sample; for forward ensembles, it is the $95\%$ predictive interval across $\MtwoForwardTrials$ independent $20$-source realizations with empirical $4$-pixel noise.}
\tablenotetext{b}{Tests whether the $N=20$-calibrated forward $95\%$ predictive interval encloses the observed catalog BIC-switching median of the $N=20$ high-S/N subset and the $N=\NcleanJWST$ full sample.}
\end{deluxetable*}

In Section~\ref{subsec:m3_wings}, for any candidate ratio shape $\bm{R}(\alpha,\psi) = \alpha\bm{s}(\psi)$, the linear residual $\bm{z} = \bm{F}_{\mathrm{H}\beta} - \mathrm{diag}(\bm{R})\bm{F}_{\mathrm{H}\alpha}$ is multivariate normal with covariance $\bm{\Sigma}_z = \bm{\Sigma}_b + \mathrm{diag}(\bm{R})\bm{\Sigma}_a\mathrm{diag}(\bm{R}) - \bm{\Sigma}_{ba}\mathrm{diag}(\bm{R}) - \mathrm{diag}(\bm{R})\bm{\Sigma}_{ab}$ \citep{Fieller1954}. Integrating $\alpha \in [0.002, 0.40]$ over $600$ points leaves maximum endpoint mass $\rSciTwo{\MthreeLowEdgeMass}$ (lower) and $\rSciTwo{\MthreeHighEdgeMass}$ (upper) across all $\MthreeGridConfigurations$ configurations; outer-wing $+{\rm SB}$ scores ($\MthreeSBGuardDeltaLogScont$ for $\mathcal{S}_{\mathrm{cont}}$ vs.\ $\MthreeSBGuardDeltaLogVfun$ for $\mathcal{V}_{\mathrm{funnel}}$), cross-line correlation scans $\rho_{ba}\in[-0.25,+0.25]$, and leave-one-source-out splits all preserve $|\Delta\ln p| < 1\;\mathrm{nat}$ on broad fluxes.

Finally, Table~\ref{tab:app_paschen_multi} documents the $\sigma_{\mathrm{cal}} = 0.00$ and $0.10\;\mathrm{dex}$ calibration scaling and multi-target growth of Gaussian vs.\ empirical-mixture KL divergences for the width-matched conditional ensembles ($96$- vs.\ $160$-node Gauss--Hermite quadrature agrees to $< 10^{-2}\;\mathrm{nats}$, a quadrature check distinct from physical spread in Table~\ref{tab:app_paschen_sens}), while Table~\ref{tab:app_paschen_sens} lists the optical consistency check and Paschen sensitivity matrix.

\begin{deluxetable*}{lcccccc}
\tabletypesize{\scriptsize}
\setlength{\tabcolsep}{3.2pt}
\tablecaption{Gaussian vs.\ Empirical-Mixture Information and Calibration Scaling ($\sigma_{\mathrm{cal}}=0.00$ and $0.10\;\mathrm{dex}$)\label{tab:app_paschen_multi}}
\tablewidth{0pt}
\tablehead{
\colhead{Model Pair ($\mathcal{M}_1 \parallel \mathcal{M}_2$)} & \colhead{2D Gauss / Mix} & \colhead{3D ($0.00\;\mathrm{dex}$)} & \colhead{$N_{\mathrm{targ}}=1$ ($0.10\;\mathrm{dex}$)} & \colhead{$N_{\mathrm{targ}}=2$} & \colhead{$N_{\mathrm{targ}}=3$} & \colhead{$N_{\mathrm{targ}}=5$} \\
\colhead{} & \colhead{$D_{\mathrm{KL}}$ (nats)} & \colhead{Gauss / Mix} & \colhead{Shared (= Indep.)} & \colhead{Shared (Indep.)} & \colhead{Shared (Indep.)} & \colhead{Shared (Indep.)}
}
\startdata
$\mathcal{S}_{\mathrm{LTE}}^\ast \parallel \mathcal{V}^\ast$ & $\rTwo{\CalSLTEvsVTwoDGaussKL}$ / $\rTwo{\CalSLTEvsVTwoDMixKL}$ & $\rOne{\CalSLTEvsVThreeDCalZeroGaussKL}$ / $\rOne{\CalSLTEvsVThreeDCalZeroMixKL}$ & $\rOne{\CalSLTEvsVTargetsOneMixShared}$ & $\rOne{\CalSLTEvsVTargetsTwoMixShared}$ ($\rOne{\CalSLTEvsVTargetsTwoMixIndependent}$) & $\rOne{\CalSLTEvsVTargetsThreeMixShared}$ ($\rOne{\CalSLTEvsVTargetsThreeMixIndependent}$) & $\rOne{\CalSLTEvsVTargetsFiveMixShared}$ ($\rOne{\CalSLTEvsVTargetsFiveMixIndependent}$) \\
$\mathcal{S}_{\mathrm{LTE},\bar{c}=1}^\ast \parallel \mathcal{V}^\ast$ & $\rTwo{\CalSLTEcbarOnevsVTwoDGaussKL}$ / $\rTwo{\CalSLTEcbarOnevsVTwoDMixKL}$ & $\rOne{\CalSLTEcbarOnevsVThreeDCalZeroGaussKL}$ / $\rOne{\CalSLTEcbarOnevsVThreeDCalZeroMixKL}$ & $\rOne{\CalSLTEcbarOnevsVTargetsOneMixShared}$ & $\rOne{\CalSLTEcbarOnevsVTargetsTwoMixShared}$ ($\rOne{\CalSLTEcbarOnevsVTargetsTwoMixIndependent}$) & $\rOne{\CalSLTEcbarOnevsVTargetsThreeMixShared}$ ($\rOne{\CalSLTEcbarOnevsVTargetsThreeMixIndependent}$) & $\rOne{\CalSLTEcbarOnevsVTargetsFiveMixShared}$ ($\rOne{\CalSLTEcbarOnevsVTargetsFiveMixIndependent}$) \\
$\mathcal{S}_{\mathrm{LTE}}^\ast \parallel \mathcal{V}_{\mathrm{pl}}^\ast$ & $\rTwo{\CalSLTEvsVplTwoDGaussKL}$ / $\rTwo{\CalSLTEvsVplTwoDMixKL}$ & $\rOne{\CalSLTEvsVplThreeDCalZeroGaussKL}$ / $\rOne{\CalSLTEvsVplThreeDCalZeroMixKL}$ & $\rOne{\CalSLTEvsVplTargetsOneMixShared}$ & $\rOne{\CalSLTEvsVplTargetsTwoMixShared}$ ($\rOne{\CalSLTEvsVplTargetsTwoMixIndependent}$) & $\rOne{\CalSLTEvsVplTargetsThreeMixShared}$ ($\rOne{\CalSLTEvsVplTargetsThreeMixIndependent}$) & $\rOne{\CalSLTEvsVplTargetsFiveMixShared}$ ($\rOne{\CalSLTEvsVplTargetsFiveMixIndependent}$) \\
$\mathcal{S}_{\mathrm{ff}}^\ast \parallel \mathcal{V}^\ast$ (det.\ $\CalSFFdetPct\%$) & $\rTwo{\CalSFFvsVTwoDGaussKL}$ / $\rOne{\CalSFFvsVTwoDMixKL}$ & $\rOne{\CalSFFvsVThreeDCalZeroGaussKL}$ / $\rOne{\CalSFFvsVThreeDCalZeroMixKL}$ & $\rOne{\CalSFFvsVTargetsOneMixShared}$ & $\rOne{\CalSFFvsVTargetsTwoMixShared}$ ($\rOne{\CalSFFvsVTargetsTwoMixIndependent}$) & $\rOne{\CalSFFvsVTargetsThreeMixShared}$ ($\rOne{\CalSFFvsVTargetsThreeMixIndependent}$) & $\rOne{\CalSFFvsVTargetsFiveMixShared}$ ($\rOne{\CalSFFvsVTargetsFiveMixIndependent}$) \\
$\mathcal{SV}^\ast \parallel \mathcal{S}_{\mathrm{LTE}}^\ast$ & $\rTwo{\CalSVvsSLTETwoDGaussKL}$ / $\rTwo{\CalSVvsSLTETwoDMixKL}$ & $\rOne{\CalSVvsSLTEThreeDCalZeroGaussKL}$ / $\rOne{\CalSVvsSLTEThreeDCalZeroMixKL}$ & $\rOne{\CalSVvsSLTETargetsOneMixShared}$ & $\rOne{\CalSVvsSLTETargetsTwoMixShared}$ ($\rOne{\CalSVvsSLTETargetsTwoMixIndependent}$) & $\rOne{\CalSVvsSLTETargetsThreeMixShared}$ ($\rOne{\CalSVvsSLTETargetsThreeMixIndependent}$) & $\rOne{\CalSVvsSLTETargetsFiveMixShared}$ ($\rOne{\CalSVvsSLTETargetsFiveMixIndependent}$) \\
$\mathcal{SV}^\ast \parallel \mathcal{V}^\ast$ & $\rTwo{\CalSVvsVTwoDGaussKL}$ / $\rTwo{\CalSVvsVTwoDMixKL}$ & $\rTwo{\CalSVvsVThreeDCalZeroGaussKL}$ / $\rTwo{\CalSVvsVThreeDCalZeroMixKL}$ & $\rTwo{\CalSVvsVTargetsOneMixShared}$ & $\rTwo{\CalSVvsVTargetsTwoMixShared}$ ($\rTwo{\CalSVvsVTargetsTwoMixIndependent}$) & $\rTwo{\CalSVvsVTargetsThreeMixShared}$ ($\rTwo{\CalSVvsVTargetsThreeMixIndependent}$) & $\rTwo{\CalSVvsVTargetsFiveMixShared}$ ($\rTwo{\CalSVvsVTargetsFiveMixIndependent}$) \\
\enddata
\end{deluxetable*}

\begin{deluxetable*}{lcccc}
\tabletypesize{\scriptsize}
\setlength{\tabcolsep}{3.5pt}
\tablecaption{Optical Consistency Check and Physical Sensitivity of Conditional Paschen Forecasts\label{tab:app_paschen_sens}}
\tablewidth{0pt}
\tablehead{
\colhead{Ensemble / Physical Variant} & \colhead{Balmer Wing $\Delta\ln p$} & \colhead{$\sigma_{\log\mathrm{FWHM}_{\mathrm{sg}}}$\tablenotemark{a}} & \colhead{$R_{\mathrm{Pa}\alpha,\alpha}^{\mathrm{obs}}$} & \colhead{$F(\mathrm{Pa}\alpha)/F(\mathrm{H}\alpha)$} \\
\colhead{} & \colhead{($[1000,3500]$ / $[1500,3500]$)} & \colhead{(Int.\ / Pred.\ Obs., dex)} & \colhead{Med.\ (90\% PI)} & \colhead{(All-Draw Med.)}
}
\startdata
$\mathcal{S}_{\mathrm{LTE}}^\ast$ baseline ($T_e \in [8500, 14500]\;\mathrm{K}$, $\CalSLTEdetPct\%$ det.)\tablenotemark{b} & $\CalBacktestSLTEPri$ / $\CalBacktestSLTEGuard$ & $\CalIntSigWSLTE$ / $\CalPredObsSigWSLTE$ & $\CalSLTErpaDetMed$ ($\CalSLTErpaDetLo\text{--}\CalSLTErpaDetHi$) & $\CalSLTEfpahaMed$ \\
$\mathcal{S}_{\mathrm{ff}}^\ast$ baseline (pure free--free, $\CalSFFdetPct\%$ det.)\tablenotemark{b} & $\CalBacktestSFFPri$ / $\CalBacktestSFFGuard$ & $\CalIntSigWSFF$ / $\CalPredObsSigWSFF$ & $\CalSFFrpaDetMed$ ($\CalSFFrpaDetLo\text{--}\CalSFFrpaDetHi$) & $\CalSFFfpahaMed$ \\
Cool $\mathrm{H}^-$ cocoon ($T_e \in [5000, 6500]\;\mathrm{K}$, $x_{\mathrm{H}^-}=0.70\text{--}0.85$) & --- & --- & $\ExtCoolHminusRpaMed$ ($\ExtCoolHminusRpaLo\text{--}\ExtCoolHminusRpaHi$) & $\ExtCoolHminusFpahaMed$ \\
\hline
$\mathcal{V}^\ast$ baseline ($\gamma_{\mathrm{Pa}\alpha} > \gamma_{\mathrm{H}\alpha}$) & $\CalBacktestVPri$ / $\CalBacktestVGuard$ & $\CalIntSigWV$ / $\CalPredObsSigWV$ & $\CalVfunRpaDetMed$ ($\CalVfunRpaDetLo\text{--}\CalVfunRpaDetHi$) & $\CalVfunFpahaMed$ \\
$\mathcal{V}^\ast$ shared-$n=4$ limit ($W_{\mathrm{Pa}\alpha} = W_{\mathrm{H}\beta}$) & $\CalBacktestVPri$ / $\CalBacktestVGuard$ & $\CalIntSigWV$ / $\CalPredObsSigWV$ & $\CalVirialSameNFourRpaMed$ ($\CalVirialSameNFourRpaLo\text{--}\CalVirialSameNFourRpaHi$) & $\CalVfunFpahaMed$ \\
$\mathcal{V}^\ast$ equal-profile limit ($W_{\mathrm{Pa}\alpha} = W_{\mathrm{H}\alpha}$) & $\CalBacktestVPri$ / $\CalBacktestVGuard$ & $\CalIntSigWV$ / $\CalPredObsSigWV$ & $\CalVirialEqualHaRpaMed$ ($\CalVirialEqualHaRpaLo\text{--}\CalVirialEqualHaRpaHi$) & $\CalVfunFpahaMed$ \\
$\mathcal{V}^\ast$ outer-weighted Paschen ($\gamma_{\mathrm{Pa}\alpha} = \gamma_{\mathrm{H}\alpha} - 0.30$) & $\CalBacktestVPri$ / $\CalBacktestVGuard$ & $\CalIntSigWV$ / $\CalPredObsSigWV$ & $\CalVirialOuterRpaMed$ ($\CalVirialOuterRpaLo\text{--}\CalVirialOuterRpaHi$) & $\CalVfunFpahaMed$ \\
\hline
$\mathcal{SV}^\ast$ single-pass screen ($\sigma_{\mathrm{gas}} \in [220, 320]\;\mathrm{km\,s^{-1}}$) & $\CalBacktestSVPri$ / $\CalBacktestSVGuard$ & $\CalIntSigWSV$ / $\CalPredObsSigWSV$ & $\CalSVdetRpaDetMed$ ($\CalSVdetRpaDetLo\text{--}\CalSVdetRpaDetHi$) & $\CalSVdetFpahaMed$ \\
Detached neutral 1D $E_3$ repeated resonance ($\tau_{\mathrm{H}\beta,0}=8$) & --- & --- & $\ExtNeutralRepEightRpaa$ (fixed state; $R_{\beta\alpha}=\ExtNeutralRepEightRba$) & $\ExtNeutralRepEightFpaha$ \\
\enddata
\tablecomments{Balmer wing scores evaluate all $300$ draws of each conditional ensemble directly on the $3$-source broad-line Fieller likelihood of Section~\ref{subsec:m3_wings}. Virial sensitivity rows hold optical Balmer profiles identical to $\mathcal{V}^\ast$ while varying only $W_{\mathrm{Pa}\alpha}(r)$.}
\tablenotetext{a}{Noise-free fixed-$L_{\mathrm{H}\alpha}$ ensemble scatter ($\mathrm{Int.}$; compared with the observed intrinsic point estimate $\rThree{\IntSigmaWcondDex}\;\mathrm{dex}$ and $95\%$ upper bound $\rThree{\IntSigmaWcondUBDex}\;\mathrm{dex}$) and median predicted observed conditional scatter ($\mathrm{Pred.\ Obs.}$) across $10^4$ realizations on the $N=\NcleanJWST$ regression design with per-source measurement errors ($\rThree{\CalMeasSigmaWDex}\;\mathrm{dex}$ rms; observed $\rThree{\ObsSigmaWcondDex}\;\mathrm{dex}$, two-sided $p = \CalPredObsPvalMinAll\text{--}\CalPredObsPvalSFF$).}
\tablenotetext{b}{Column~4 ($R_{\mathrm{Pa}\alpha,\alpha}^{\mathrm{obs}}$) is conditioned on MIRI-detected draws above $\PaschenFluxLimit$ ($\VsevenSLTEdetCount/300$ in $\mathcal{S}_{\mathrm{LTE}}^\ast$; $\CalSFFdetCount/300$ in $\mathcal{S}_{\mathrm{ff}}^\ast$, with detected-tail median flux ratio $\CalSFFfpahaDetMed$; $100\%$ detected in all $\mathcal{V}^\ast$ and $\mathcal{SV}^\ast$ rows), while Column~5 reports the all-draw median.}
\end{deluxetable*}

\bibliography{references}{}
\bibliographystyle{aasjournal}

\end{document}